\documentclass[12pt,letterpaper]{article}
\newcommand\version{December 22, 2026}

\usepackage[letterpaper,hmargin=1.07in,top=1.03in,bottom=1.03in,headheight=15pt,headsep=16pt]{geometry}
\usepackage[T1]{fontenc}
\usepackage{amsmath,amsthm,mathtools}
\usepackage{txfonts}
\usepackage[pdftitle={The sharp Lieb-Thirring inequality in two dimensions at small exponents},
  pdfauthor={Rupert L. Frank and Paata Ivanisvili},
  pdfborder={0 0 0},linkbordercolor={1 0 0},citebordercolor={0 1 0},
  urlbordercolor={1 1 1}]{hyperref}
\ifdefined\pdfinfoomitdate\pdfinfoomitdate=1\fi
\usepackage{microtype}
\usepackage{fancyhdr}
\allowdisplaybreaks[1]
\newcommand{\step}[1]{\par\medskip\noindent\textit{#1.}\enspace}
\numberwithin{equation}{section}

\newtheorem{theorem}{Theorem}[section]
\newtheorem{proposition}[theorem]{Proposition}
\newtheorem{lemma}[theorem]{Lemma}

\theoremstyle{definition}
\newtheorem{definition}[theorem]{Definition}
\theoremstyle{plain}
\newcommand{\R}{\mathbb R}
\newcommand{\ind}{\mathbf 1}
\newcommand{\D}{\mathcal D}
\newcommand{\HH}{\mathcal H}
\newcommand{\B}{\mathcal B}
\newcommand{\dd}{\,d}
\newcommand{\nn}{n_+}
\newcommand{\eps}{\varepsilon}
\newcommand{\supp}{\operatorname{supp}}
\newcommand{\logp}{\log_+}
\newcommand{\tr}{\operatorname{Tr}}
\newcommand{\diag}{\operatorname{diag}}
\newcommand{\dist}{\operatorname{dist}}
\newcommand{\osc}{\operatorname{osc}}
\newcommand{\ii}{\mathrm i}
\DeclareMathOperator{\re}{Re}
\DeclareMathOperator{\im}{Im}

\newcommand{\wt}{\widetilde}

\title{\bfseries\fontsize{22}{26}\selectfont
 The sharp Lieb--Thirring inequality\\ in two dimensions at small exponents}
\author{\Large Rupert L. Frank\thanks{%
  Mathematisches Institut, Ludwig-Maximilians-Universit\"at M\"unchen,
  Theresienstr.\ 39, 80333 M\"unchen, Germany,
  Munich Center for Quantum Science and Technology, Schellingstr.\ 4,
  80799 M\"unchen, Germany. Email \href{mailto:r.frank@lmu.de}{\texttt{r.frank@lmu.de}}.}
  \hspace{1.5em}\Large Paata Ivanisvili\thanks{%
  Department of Mathematics, University of California, Irvine,
  510C Rowland Hall, Irvine, CA 92697-3875, USA.
  Email \href{mailto:pivanisv@uci.edu}{\texttt{pivanisv@uci.edu}}.}}
\date{\version}

\makeatletter
\renewcommand{\@maketitle}{%
  \newpage\null\vskip -.1em%
  \begin{center}
    \let\footnote\thanks
    {\LARGE\@title\par}
    \vskip 1.13em
    {\large\lineskip .5em\begin{tabular}[t]{c}\@author\end{tabular}\par}
    \vskip .55em
    {\normalsize\@date\par}
  \end{center}
  \par\vskip .15em}
\renewcommand{\section}{\@startsection{section}{1}{\z@}%
  {-3.5ex \@plus -1ex \@minus -.2ex}%
  {2.3ex \@plus .2ex}%
  {\normalfont\fontsize{16}{19}\selectfont\bfseries}}
\renewcommand{\@part}[2][]{%
  \refstepcounter{part}%
  \def\@currentlabelname{#2}%
  \addcontentsline{toc}{part}{\partname~\thepart\texorpdfstring{\quad}{\space}#2}%
  {\parindent\z@\raggedright\normalfont\interlinepenalty\@M
   {\large\scshape\partname~\thepart\par}\nobreak
   \vskip .4ex
   {\fontsize{19}{22}\selectfont\bfseries #2\par}}%
  \nobreak\vskip 2ex\@afterheading}
\renewcommand*\l@part[2]{%
  \addpenalty{-\@highpenalty}\addvspace{.6em}%
  \noindent{\bfseries #1\hfill #2\par}\nobreak}
\renewcommand*\l@section{\@dottedtocline{1}{1.2em}{2.0em}}
\makeatother
\renewenvironment{abstract}{%
  \begin{center}\bfseries\abstractname\end{center}\vspace{-.35em}\par\noindent
}{\par}

\begin{document}
\setlength{\skip\footins}{18pt plus 3pt minus 2pt}
\maketitle\thispagestyle{plain}

\begin{abstract}
We prove that, in dimension two and for all sufficiently small
positive exponents, the optimal constant in the Lieb--Thirring inequality
is given by the one-particle constant, as conjectured by Lieb and Thirring. We characterize the cases of equality and give a quantitative decomposition of almost optimizers.
\end{abstract}


\begingroup
\footnotesize
\parindent=0pt
\medskip
\begin{center}\large\bfseries Contents\end{center}
\vspace{-.7em}
\makeatletter
\@starttoc{toc}
\makeatother
\endgroup

\clearpage
\part{The main result and the strategy of the proof}\label{part:main}

\section{Introduction}\label{sec:intro}

The Lieb--Thirring inequalities bound sums of powers of eigenvalues of a Schr\"odinger operator in terms of an integral of the potential. For sums of eigenvalues in the three-dimensional case, this was the main ingredient in the Lieb--Thirring proof of stability of matter \cite{LT75}. In their subsequent paper \cite{LT}, they extended the inequality to general dimensions and general eigenvalue moments and made a conjecture about the optimal constants in these inequalities. We will review the progress on this conjecture later in this introduction.

The main result of this paper is a proof of the Lieb--Thirring conjecture in the two-dimensional case for small exponents. To state this result more precisely, let $\gamma>0$. For $0\le V\in L^{\gamma+1}(\R^2)$, the Schr\"odinger operator $-\Delta-V$ can be defined as a self-adjoint operator in $L^2(\R^2)$, whose negative spectrum consists of eigenvalues of finite multiplicity. We denote them, in increasing order and
repeated according to multiplicity, by $-k_j(V)^2$, and set $k_j(V):=0$
if there are fewer than $j$ negative eigenvalues. We always assume $k_j(V)\geq 0$.

The two-dimensional Lieb--Thirring inequality \cite{LT} asserts that for any $\gamma>0$ there is a constant $L_{\gamma,2}$ such that for every $0\leq V\in L^{\gamma+1}(\R^2)$, one has
\begin{equation}\label{eq:lt}
\sum_{j=1}^\infty k_j(V)^{2\gamma}
\le L_{\gamma,2}\int_{\R^2} V(x)^{\gamma+1}\,dx .
\end{equation}
In what follows, we let $L_{\gamma,2}$ denote the optimal (that is, smallest possible) constant in this inequality. 

Earlier, Keller \cite{Keller} had raised the simpler question of minimizing the lowest eigenvalue $-k_1(V)^2$ for a given $L^p$-norm of the potential $V$. Lieb and Thirring \cite{LT} observed that this problem is equivalent to finding the optimal constant in a Sobolev interpolation inequality. The corresponding Keller--Lieb--Thirring constant (also known as the ``one-particle constant'') is
\begin{equation}\label{eq:defl1}
L_{\gamma,2}^{(1)} := \sup_{\substack{0\le V\in L^{\gamma+1}(\R^2)\\V\not\equiv0}}
\frac{k_1(V)^{2\gamma}}{\displaystyle\int_{\R^2}V(x)^{\gamma+1}\,dx}.
\end{equation}
Thus, $L_{\gamma,2}^{(1)}$ is the best constant to estimate only a single term in the sum in \eqref{eq:lt}, while $L_{\gamma,2}$ is the best constant to estimate the full sum. Clearly, one has $L_{\gamma,2} \geq L_{\gamma,2}^{(1)}$. Lieb and Thirring conjectured that one should have equality in this inequality for all sufficiently small $\gamma>0$. This is what we prove in this paper.

\begin{theorem}\label{main}
There is a $\gamma_0>0$ such that for $0<\gamma\leq\gamma_0$ and all $0\leq V \in L^{\gamma+1}(\R^2)$, one has
\begin{equation}\label{eq:ltmain}
	\sum_{j=1}^\infty k_j(V)^{2\gamma}
	\le L_{\gamma,2}^{(1)} \int_{\R^2} V(x)^{\gamma+1}\,dx .
\end{equation}
Equality holds for a nonzero
$V$ if and only if $V$ is an optimizer for the one-particle
problem \eqref{eq:defl1}.
\end{theorem}

Our proof gives, in principle, an explicit value of $\gamma_0$ by keeping track of the numerical constants in the estimates. This value would probably be rather far from the optimal value and, in fact, as far as we know, there is no prediction of what the optimal value of $\gamma_0$ should be. Originally, Lieb and Thirring \cite{LT} conjectured the bound for all $0<\gamma \leq \gamma_{1\cap{\rm sc}}(2)$ with $\gamma_{1\cap{\rm sc}}(2)\approx 1.1654$, but in \cite{FGL1} it was shown that \eqref{eq:ltmain} cannot hold for $\gamma>1$.

We will describe the strategy of our proof in detail in Section~\ref{sec:reductionmain}. Here we only briefly mention the key difficulty. In order to prove the conjectured equality \(L_{\gamma,2}=L_{\gamma,2}^{(1)}\), we need to understand the interaction between widely separated wells, each of which is essentially an optimizer for the one-particle problem \eqref{eq:defl1}. Indeed, for such potentials \(V\), the negative eigenvalues of the operator \(-\Delta-V\) will be approximately the union of the negative eigenvalues of the individual wells, while the integral of \(V^{\gamma+1}\) will be roughly the sum of the integrals of the \((\gamma+1)\)-powers of the individual wells. Thus, to leading order, we have equality in \eqref{eq:ltmain}, and it is the interaction between the wells that determines whether the inequality holds. (And, of course, before doing all this, we need to identify the wells.)

What helps us in solving this problem is that $L_{\gamma,2}^{(1)}\to\infty$ as $\gamma\to 0$. This gives us an asymptotic parameter in terms of which we can measure relevant quantities. Our proof uses the leading-order asymptotics
\[
L_{\gamma,2}^{(1)}\sim\frac{1}{4\pi e\gamma}
\qquad\text{as }\gamma\downarrow0.
\]
Here and below, $A\sim B$ means that $A/B\to1$ in the limit under
consideration. We give a short, self-contained proof of these asymptotics
in Lemma~\ref{prelim}. See also \cite[Section~4.5]{Frank}. The considerably more precise asymptotics obtained by Baur~\cite{Baur}
are not needed in our argument.

\subsection{Background on Lieb--Thirring inequalities}

What follows is a very brief summary of work on the topic of Lieb--Thirring inequalities, and we refer to the textbook \cite{FLW} and the reviews \cite{Frank,FrankICM} for further details and references.

The Lieb--Thirring inequality in arbitrary dimension $d\geq 1$ reads
\begin{equation}\label{eq:ltd}
	\sum_{j=1}^\infty k_j(V)^{2\gamma}
	\le L_{\gamma,d}\int_{\R^d} V(x)^{\gamma+d/2}\,dx ,
\end{equation}
where again $L_{\gamma,d}$ denotes the optimal constant. For $\gamma=0$, the sum counts the strictly negative eigenvalues, with multiplicity. The inequality holds for all $\gamma \geq 1/2$ if $d=1$, $\gamma>0$ if $d=2$ and $\gamma\geq 0$ if $d\geq 3$. It was proved by Lieb and Thirring \cite{LT} in the non-endpoint cases. The endpoint cases were settled by Cwikel \cite{Cwikel}, Lieb \cite{Lieb76,Lieb80} and Rozenblum \cite{Rozenblum72,Rozenblum76} ($\gamma=0$ in $d\geq 3$) and by Weidl \cite{Weidl} ($\gamma=1/2$ in $d=1$).

The Keller--Lieb--Thirring constant $L_{\gamma,d}^{(1)}$ is defined analogously to \eqref{eq:defl1}. We need one further constant, coming from the semiclassical asymptotics
\[
\sum_{j=1}^\infty k_j(\lambda V)^{2\gamma}
\sim \iint_{\R^d\times\R^d} (|\xi|^2 - \lambda V(x))_-^\gamma \, \frac{dx\,d\xi}{(2\pi)^d}
=: L_{\gamma,d}^{\rm sc} \int_{\R^d} (\lambda V(x))^{\gamma+d/2}\,dx 
\quad \text{as}\ \lambda\to\infty.
\]
Here $t_-^0:=\ind_{\{t<0\}}$. The equality defines the constant $L_{\gamma,d}^{\rm sc}$. As a consequence, we obtain the inequality
\[
L_{\gamma,d} \geq \max\{ L_{\gamma,d}^{(1)}, L_{\gamma,d}^{\rm sc} \} ,
\]
and Lieb and Thirring \cite{LT} conjectured that equality holds.

The Lieb--Thirring conjecture is true in dimension $d=1$. The bound with the semiclassical constant is due to Gardner, Greene, Kruskal and Miura \cite{GGKM} and Lieb and Thirring \cite{LT} ($\gamma=3/2$) and Aizenman and Lieb \cite{AL} ($\gamma>3/2$). The bound with the one-particle constant is due to Hundertmark--Lieb--Thomas \cite{HLT} ($\gamma=1/2$), Read--Schulz \cite{RS} ($\gamma=1$) and OpenAI \cite{OAI} ($1/2<\gamma<3/2$).

In dimensions $d\geq 2$, only partial results are known. Laptev and Weidl \cite{LW} have proved the conjectured bound with the semiclassical constant for $\gamma\geq 3/2$. Counterexamples to the Lieb--Thirring conjecture were provided by Glaser, Grosse and Martin \cite{GGM}, Helffer and Robert \cite{HR} and Frank, Gontier and Lewin \cite{FGL1,FGL2}. As far as we know, the result in the present paper is the first one that establishes the Lieb--Thirring inequality with the one-particle constant in a higher dimension.


\section{Decomposition of almost optimizers and strategy of the proof}\label{sec:reductionmain}

We write
\[
 \mathcal S_\infty(V):=\sum_{j=1}^{\infty}k_j(V)^{2\gamma}
 \qquad\text{and}\qquad
 \mathcal I(V):=L_{\gamma,2}^{(1)}\int_{\R^2}V^{\gamma+1}.
\]
By definition, we have $k_1(V)^{2\gamma}\le\mathcal I(V)$ for all $\gamma>0$, and our goal is to show that $\mathcal S_\infty(V)\le\mathcal I(V)$ for all sufficiently small $\gamma>0$.

We now state a structure theorem that describes functions $V$ for which $\mathcal S_\infty(V)\ge(1-\eps)\mathcal I(V)$ with $\eps>0$ small. This is, in fact, the main result of this paper and the sharp Lieb--Thirring inequality \eqref{eq:ltmain} together with the characterization of its equality cases will be a rather easy consequence of it.

\begin{theorem}[Decomposition of almost optimizers]\label{almostdecomp}
There is a $\gamma_0>0$ such that for every $0<\gamma\le\gamma_0$ there are constants
$C_\gamma>0$ and $0<\eps_0(\gamma)<1$ with the following property.
Let $0<\eps\le\eps_0(\gamma)$ and let $0\le V\in L^{\gamma+1}(\R^2)$
be nonzero and satisfy
\[
 \mathcal S_\infty(V)\ge(1-\eps)\mathcal I(V).
\]
There is a decomposition $V=U_1+\cdots+U_m+R_\eps$, $m\ge1$, into
nonnegative functions such that, for almost every \(x\in\mathbb R^2\), at most one of these functions is nonzero at \(x\). Each operator $-\Delta-U_i$, $1\le i\le m$, has exactly one negative eigenvalue, and
\begin{gather}
 \mathcal I(R_\eps)+\sum_{i=1}^m
 \big(\mathcal I(U_i)-k_1(U_i)^{2\gamma}\big)
 \le C_\gamma\sqrt\eps\,\mathcal I(V),\label{almostmass}\\
 \mathcal I(U_i)\le(1+C_\gamma\sqrt\eps) \, k_1(U_i)^{2\gamma}
 \qquad(1\le i\le m).\label{almostpiece}
\end{gather}
For every pair of distinct indices $i,j$ we have
\begin{equation}\label{almostdist}
 \min\{k_1(U_i),k_1(U_j)\} \, \dist(\supp U_i,\supp U_j)
 \ge \tfrac1{24}\log(1/\eps).
\end{equation}
Ordering the functions $U_i$ so that $k_1(U_1)\ge\cdots\ge k_1(U_m)$
and putting $U_j:=0$ for $j>m$, we have
\begin{equation}\label{almostmoments}
 \sum_{j=1}^\infty\big|k_j(V)^{2\gamma}-k_1(U_j)^{2\gamma}\big|
 \le C_\gamma\sqrt\eps\,\mathcal I(V).
\end{equation}
\end{theorem}

Of the four estimates in Theorem~\ref{almostdecomp} we will need
only \eqref{almostmass} and \eqref{almostdist} to prove
Theorem~\ref{main}, including the characterization of equality.

\begin{proof}[Proof of Theorem~\ref{main} assuming Theorem \ref{almostdecomp}]
We fix $0<\gamma\le\gamma_0$ and suppose that $V\not\equiv0$ and
$\mathcal S_\infty(V)\ge\mathcal I(V)$. We can then apply
Theorem~\ref{almostdecomp} for every $0<\eps\le\eps_0(\gamma)$.
We fix a disk $B\subset\R^2$ with $\mathcal I(V\ind_B)>0$. Since
$k_1(U_i)\le k_1(V)$, by \eqref{almostdist} at most one of the
supports meets $B$ for all sufficiently small $\eps>0$. By
\eqref{almostmass} and the one-particle inequality,
$\mathcal I(R_\eps)\to0$ as $\eps\to 0$, so one of the supports must meet $B$.
For the corresponding function $U_i$ we have
\[
 \mathcal I(V-U_i)\le\mathcal I(R_\eps)+\mathcal I(V\ind_{B^c}).
\]
Exhausting the plane by disks and choosing $\eps$ small enough for
each disk, we obtain a sequence of such functions converging to $V$ in
$L^{\gamma+1}(\R^2)$. Each gives rise to just one negative eigenvalue.
By the lower semicontinuity of \(k_2\) with respect to convergence in \(L^{\gamma+1}(\mathbb R^2)\) (which follows immediately from the min--max principle), we therefore have \(k_2(V)=0\). Consequently
\[
 \mathcal I(V)\le\mathcal S_\infty(V)=k_1(V)^{2\gamma}\le\mathcal I(V).
\]
This proves \eqref{eq:ltmain} and shows that equality for nonzero $V$
implies optimality in \eqref{eq:defl1}.
\end{proof}


\subsection{The wells}

In the remainder of this section, we state two propositions and show how Theorem \ref{almostdecomp} follows from them. The proofs of these two propositions will occupy the rest of the paper.

We begin by making precise what we mean by a (potential) well. The positive numbers $k_j(V)$ have the physical dimension of an inverse length, and we shall sometimes refer to them as the \emph{inverse lengths} of the corresponding bound states of $V$.

We fix two small constants $b,\nu>0$. A \emph{well} with center $x_i\in\R^2$ and
inverse length $t_i>0$ is a function $0\le Y_i\in L^{\gamma+1}(\R^2)$
with $k_1(Y_i)=t_i>0$ such that
\begin{equation}\label{well}
 \begin{gathered}
 \supp Y_i\subseteq\overline{B}(x_i,e^{-b/\gamma}/t_i),\qquad
 \left|\frac{\int Y_i}{4\pi \gamma}-1\right|\le\nu,\qquad
 \mathcal I(Y_i)\le2t_i^{2\gamma},\\
 \inf_{a\in\mathbb C}\int Y_i|u-a|^2\le\nu\int|\nabla u|^2
 \qquad\text{for all }u\in H^1(\R^2).
 \end{gathered}
\end{equation}

The last condition is a weighted Poincar\'e inequality. In particular,
if $\int Y_i u=0$, then $\int Y_i|u|^2\le\nu\int|\nabla u|^2$.
Since $\nu<1$, the quadratic form of $-\Delta-Y_i$ is nonnegative
on this subspace of codimension one. Thus $-t_i^2$ is the only
negative eigenvalue.

For a (large) parameter $J>0$ we put $\epsilon_J:=e^{-J/20}$.
We say that a well $Y_i$ is \emph{isolated in $R$} if $Y_i\le R$,
$x_i\in\supp Y_i$ and
\begin{equation}\label{isolated}
	\mathcal I\big(R\ind_{B(x_i,4J/(10^5t_i))}\big)
	\le (1+\epsilon_J) \, t_i^{2\gamma}.
\end{equation}

Since $Y_i$ is supported in $B(x_i,4J/(10^5t_i))$ and
$t_i^{2\gamma}\le\mathcal I(Y_i)$, this condition has two consequences.
The well $Y_i$ is nearly optimal for the one-particle inequality,
and the contribution of the rest of $R$ to the integral over
$B(x_i,4J/(10^5t_i))$ is small.

We will write
\[
\D(V,W):=L_{\gamma,2}^{(1)}\int_{\R^2}|V^{\gamma+1}-W^{\gamma+1}|.
\]


\subsection{The two key propositions and their use}

We are now ready to state the two propositions. The first proposition concerns the location of wells. The second gives a decomposition of $V$ into pieces with one bound state and a
remainder to which we will apply the first proposition.

\begin{proposition}[Location of isolated wells]\label{locateprop}
There are constants $b,\nu,\gamma_0>0$ with $\nu\le1/4$ such that,
for every $0<\gamma\le\gamma_0$, there are parameters $J>0$ and
$\rho>0$ for which the following assertion holds.

Let $0\le R\le X\in L^{\gamma+1}(\R^2)$ and suppose that
\begin{equation}\label{near}
 \big(\mathcal I(X)-\mathcal S_\infty(X)\big)+\D(X,R)<\rho\,\mathcal I(R).
\end{equation}
Then there are finitely many wells $Y_i$ isolated in $R$ such that
\begin{equation}\label{locatedmass}
 \sum_i t_i^{2\gamma}>(1-\epsilon_J) \, \mathcal I(R),\qquad
 |x_i-x_j|\ge\frac{J}{2000} \, \max\{1/t_i,1/t_j\}\quad(i\ne j).
\end{equation}
\end{proposition}

To understand the content of this proposition, it is useful to first consider the case \(X=R\). In this case, the assumption \eqref{near} simply means that $\mathcal S_\infty(R)>(1-\rho)\,\mathcal I(R)$. Thus, in this case the proposition says that, for a function that is nearly optimal for the conjectured inequality, we can account for almost all of the integral of \(R^{\gamma+1}\) by isolated wells. Moreover, any two of these wells are separated by a distance that is large compared with both of their lengths $1/t_i$ and $1/t_j$. In particular the disks $B(x_i,J/(10^5t_i))$ are pairwise disjoint. 

The reason for allowing \(X\ge R\) will become clear in the proof of Theorem~\ref{almostdecomp} below.

\begin{proposition}[Decomposition into pieces with one bound state]\label{extend}
The constants $b,\nu,\gamma_0$ in Proposition~\ref{locateprop} can be
chosen so that the following assertion also holds for every
$0<\gamma\le\gamma_0$, with the same $J$ and $\rho$ as in that proposition.

There are constants $C_\gamma>0$ and $0<\eps_0(\gamma)<1$ such that
every $0\le V\in L^\infty(\R^2)$ of compact support has a decomposition into
nonnegative functions
\[
 V=V^{(1)}+\cdots+V^{(m)}+R,\qquad m\ge0,
\]
such that, for almost every $x\in\R^2$, at most one of these
functions is nonzero at $x$. Moreover, the following properties
hold.
\begin{enumerate}
\item For every $i\in\{1,\ldots,m\}$ the operator $-\Delta-V^{(i)}$ has exactly one negative eigenvalue.
\item For every finite collection of wells $Y_i$ isolated in $R$ with pairwise disjoint
disks $B(x_i,J/(10^5t_i))$, we have
\begin{equation}\label{filled}
 \sum_i t_i^{2\gamma}\le(1-4\epsilon_J)\mathcal I(R).
\end{equation}
\item For some $X\ge R$ in $L^{\gamma+1}(\R^2)$,
\begin{equation}\label{deficit}
 \begin{aligned}
 2\big(\mathcal I(V)-\mathcal S_\infty(V)\big)
 &\ge\sum_{i=1}^m\big(\mathcal I(V^{(i)})-\mathcal S_\infty(V^{(i)})\big)\\
 &\quad+\big(\mathcal I(X)-\mathcal S_\infty(X)\big)
 +\D(X,R)-\tfrac\rho2\mathcal I(R).
 \end{aligned}
\end{equation}
The inequality is strict if $m\ge2$.
\item Let $0<\eps\le\eps_0(\gamma)$ and suppose
that the two sides of \eqref{deficit} differ by at most
$4\eps\mathcal I(V)$. Then we can discard some of the functions $V^{(i)}$
and restrict each remaining function to a measurable set so that the
resulting functions $U_i$ each give rise to exactly one negative
eigenvalue and satisfy \eqref{almostpiece}, \eqref{almostdist} and
\begin{equation}\label{commonmoments}
 \mathcal I(V-R)-\sum_{j=1}^\infty
 \min\{k_j(V-R)^{2\gamma},k_1(U_j)^{2\gamma}\}
 \le C_\gamma\sqrt\eps\,\mathcal I(V).
\end{equation}
Here we order the functions $U_i$ so that $k_1(U_1)\ge k_1(U_2)\ge\ldots$ and extend the possibly empty list by zeros.
\end{enumerate}
\end{proposition}

The idea of this proposition is to decompose \(V\) into functions \(V^{(i)}\), each of which gives rise to exactly one negative eigenvalue, and a remainder \(R\). Thus, for each of the functions \(V^{(i)}\), the conjectured inequality follows immediately from the one-particle inequality. By (ii) and Proposition~\ref{locateprop}, the remainder $R$ cannot be nearly optimal for the conjectured inequality. (In fact, \eqref{near} cannot hold for any $X\ge R$, and in particular for the function $X$ appearing in (iii).) Thus, if \(V\) itself is nearly optimal, we deduce from (iii) that the contribution of the remainder to the integral of \(V^{\gamma+1}\) must be small. Moreover, most of the functions \(V^{(i)}\), in the sense of their contribution to this integral, must be nearly optimal for the one-particle inequality. Assertion (iv) allows us to obtain, in addition, the separation and the approximation of the eigenvalue moments in Theorem~\ref{almostdecomp}.

\begin{proof}[Proof of Theorem~\ref{almostdecomp} assuming Propositions~\ref{locateprop} and~\ref{extend}]
We fix $0<\gamma\le\gamma_0$. We first consider an arbitrary bounded
$V\ge0$ of compact support. We take $V^{(i)}$, $R$ and $X$ from
Proposition~\ref{extend}. By (ii), the wells in \eqref{locatedmass}
cannot exist in $R$.
Thus Proposition~\ref{locateprop} gives
\[
 \big(\mathcal I(X)-\mathcal S_\infty(X)\big)+\D(X,R)\ge\rho\mathcal I(R).
\]
Inserting this into \eqref{deficit} and using (i), we obtain
\begin{equation}\label{sumdeficit}
 2\big(\mathcal I(V)-\mathcal S_\infty(V)\big)\ge
 \sum_{i=1}^m\Big(\mathcal I(V^{(i)})-k_1(V^{(i)})^{2\gamma}\Big)
       +\frac\rho2\mathcal I(R)\ge0 .
\end{equation}
Here the last inequality follows by applying the one-particle inequality
to each $V^{(i)}$. In particular, the right side of \eqref{deficit}
is nonnegative.

Now let $V$ be as in Theorem~\ref{almostdecomp}. We put
$V_n:=V\ind_{B(0,n)\cap\{V\le n\}}$. By the min--max principle
$k_j(V_n)\uparrow k_j(V)$ for every $j$, since the quadratic forms
converge uniformly on the unit sphere of any fixed finite-dimensional
subspace of $H^1(\R^2)$. Thus $\mathcal S_\infty(V_n)\uparrow
\mathcal S_\infty(V)$ and $\mathcal I(V_n)\uparrow\mathcal I(V)$.
In particular, \eqref{sumdeficit} applied to $V_n$ implies
$\mathcal S_\infty(V)\le\mathcal I(V)$.

We choose $n$ so large that
\[
 \mathcal I(V_n)\ge(1-\eps)\mathcal I(V),\qquad
 \mathcal S_\infty(V_n)\ge(1-2\eps)\mathcal I(V_n).
\]
For the decomposition of $V_n$ in Proposition~\ref{extend},
\eqref{sumdeficit} gives $\mathcal I(R)\le8\rho^{-1}\eps\mathcal I(V_n)$.
Moreover, the two sides of \eqref{deficit} differ by at most
$2(\mathcal I(V_n)-\mathcal S_\infty(V_n))\le4\eps\mathcal I(V_n)$.
We can therefore apply (iv) with $\eps$. Since $V_n-R\le V$, the
min--max principle and \eqref{commonmoments} give
\[
 \begin{aligned}
 \sum_{j=1}^\infty\min\{k_j(V)^{2\gamma},k_1(U_j)^{2\gamma}\}
 &\ge\mathcal I(V_n)-\mathcal I(R)-C_\gamma\sqrt\eps\,\mathcal I(V_n)\\
 &\ge(1-C_\gamma\sqrt\eps) \, \mathcal I(V).
 \end{aligned}
\]
Here and below $C_\gamma$ may change from line to line. Decreasing
$\eps_0(\gamma)$ if necessary, we see that at least one piece remains.
The $U_i$ are disjoint restrictions of $V$, so with
$R_\eps:=V-\sum_i U_i$ this gives \eqref{almostmass}. Finally, since
both $\mathcal S_\infty(V)$ and $\sum_i k_1(U_i)^{2\gamma}$ are at
most $\mathcal I(V)$, the identity $|a-b|=a+b-2\min\{a,b\}$ gives
\eqref{almostmoments}.
\end{proof}


\hypersetup{bookmarksdepth=2}
\subsection{Organization of the proof}
\hypersetup{bookmarksdepth=1}

We are aware that the proof of Theorem~\ref{main} is somewhat technical,
but we hope that its division into three parts makes its structure clear.
Parts~\ref{part:variation} and~\ref{part:spectral} can be read
largely independently of one another.

On a first reading, we suggest going directly to
Part~\ref{part:combine} after familiarizing oneself with the
statements of the main results of Parts~\ref{part:variation}
and~\ref{part:spectral}.

In Part~\ref{part:variation} we use mainly variational arguments.
The main results of this part are Propositions~\ref{locatel},
\ref{almost} and~\ref{exteriorlemma}. A central role in the proof
of Proposition~\ref{locatel} is played by the notion of an
$\eps$-approximate optimizer, introduced in Definition~\ref{variational}.

In Part~\ref{part:spectral} we use mainly spectral theoretic arguments.
The main results of this part are Propositions~\ref{spectral}
and~\ref{pure}, which we state at the beginning of this part.

In Part~\ref{part:combine} we combine the results from
Parts~\ref{part:variation} and~\ref{part:spectral} and prove
Propositions~\ref{locateprop} and~\ref{extend} in
Sections~\ref{sec:improve} and~\ref{sec:selection}, respectively.

Before entering into the details of the proof, we would like
to illustrate one of its central ideas in a simple model.
To this end, in Section~\ref{sec:interaction} we introduce
the interaction matrix and prove a Lieb--Thirring inequality
for this matrix.

\step{Conventions}
The positive constants $c$ and $C$ may change from line to line.
Unless stated otherwise, the estimates for small $\gamma>0$ are
uniform in the number of eigenvalues and in the number of wells.


\section{The interaction matrix}\label{sec:interaction}

In this section we consider a toy model for the interaction of wells, which lies at the heart of our proof. Each well is described by its center $x_i\in\R^2$ and its lowest eigenvalue $-p_i^2$. We will show that, under a condition on the distances between the centers, the interaction \emph{decreases} the sum of the eigenvalue moments. This captures one of the essential features of the Lieb--Thirring problem.

We will use a quantitative version of this result in Part~\ref{part:variation} and return to the model in Part~\ref{part:spectral}.

\subsection{A Lieb--Thirring inequality for the interaction matrix}
Let $x_1,\ldots,x_m$ be distinct points in $\R^2$ and let
$p_1,\ldots,p_m>0$. For $m\ge2$ we put
\[
v:=\min_{i\ne j}p_i|x_i-x_j|.
\]
For $k>0$ we define the \emph{interaction matrix} by
\begin{equation}\label{interactionmatrix}
 M(k)_{ij}:=
 \begin{cases}
  \log(p_i/k) & \text{if }i=j,\\
  K_0(k|x_i-x_j|) & \text{if }i\ne j.
 \end{cases}
\end{equation}
Here $K_0$ is the modified Bessel function of the second kind of order
zero. The integral kernel of $2\pi(-\Delta+k^2)^{-1}$ is $K_0(k|x-y|)$.
Thus the off-diagonal entries are the values of this kernel at the
centers. To interpret the diagonal entries, we recall that
\[
 K_0(t)=\log(2e^{-\gamma_E}/t)+O(t^2(1+|\log t|))\quad\text{as }t\downarrow0,
\]
where $\gamma_E$ is Euler's constant. Thus we have
\[
 \log(p_i/k)=\lim_{r\downarrow0}\big(K_0(kr)-K_0(p_i r)\big).
\]

The matrix $M(k)$ is strictly decreasing in $k$ in the sense of
quadratic forms. Indeed, differentiating the integral representation
$K_0(r)=\tfrac12\int_0^\infty e^{-t-r^2/(4t)}\,dt/t$ and making the
substitution $t\mapsto r^2/(4t)$, we obtain
\[
 -rK_0'(r)=rK_1(r)=\int_0^\infty e^{-t-r^2/(4t)}\,dt\le1
 \qquad(r>0).
\]
Thus for all $i,j$, including $i=j$, we have
\[
 -kM'(k)_{ij}=\int_0^\infty e^{-t-k^2|x_i-x_j|^2/(4t)}\,dt.
\]
For each $t>0$ the matrix in the integrand is positive definite
by the Fourier transform of a Gaussian and the distinctness of
the $x_i$.

We denote the positive solutions of the equation $\det M(k)=0$ by
$\kappa_1,\ldots,\kappa_\ell$, each repeated according to
the dimension of the kernel of $M(k)$. Since $M(k)$ is negative definite for large $k$,
we have $\ell\le m$ and
\[
 n_+(M(k))=\#\{j:\kappa_j>k\},
\]
where $n_+$ denotes the number of strictly positive eigenvalues, counted
with multiplicity.

If we omit the off-diagonal entries, the solutions
are precisely $p_1,\ldots,p_m$. 

\begin{theorem}[Lieb--Thirring inequality for the interaction matrix]\label{matrixLT}
There is an absolute constant $C_*>0$ such that, if $m\ge2$,
$\gamma>0$ and $2\gamma\log(1+C_*/v)<1$, then
\[
 \sum_{j=1}^\ell\kappa_j^{2\gamma}<\sum_{i=1}^m p_i^{2\gamma}.
\]
\end{theorem}

For fixed $v>0$ this holds for all sufficiently small $\gamma>0$,
uniformly in $m$. For fixed $\gamma>0$ it holds for all sufficiently
large $v$. Some condition on $v$ is necessary. For instance,
if $m=2$, $p_1=p_2=1$ and $|x_1-x_2|\to0$, then the larger eigenvalue
of $M(k)$ tends to infinity for every fixed $k>0$, so the largest
solution tends to infinity as well.

To estimate the difference between the two sums in Theorem \ref{matrixLT} we put
\[
 H(z):=\tr\big(M(e^z)_+\big)-\sum_i(\log p_i-z)_+ .
\]
Here and below $B_\pm:=(|B|\pm B)/2$ for a self-adjoint
matrix $B$. We note that $(B_+)_{ii}\ge (B_{ii})_+$
since $B_+\ge B$ and $B_+\ge0$. Applying this inequality
to $M(e^z)$ and summing over $i$, we see that $H(z)\ge0$
for all $z\in\R$.

The following estimate relates $H$ to the difference between
the eigenvalue counts of the interaction matrix and its
diagonal part. It is independent of $\gamma$.

\begin{proposition}[The excess of the positive trace]\label{trace}
	For $m\ge2$ and almost every $z\in\R$ we have
	\[
	H'(z)+\frac{H(z)}{\log(1+C_*/v)}
	\le\#\{i:p_i>e^z\}-\nn(M(e^z)) .
	\]
\end{proposition}

\begin{proof}[Proof of Theorem~\ref{matrixLT} assuming
	Proposition~\ref{trace}]
	The function $H$ is locally Lipschitz, vanishes for large $z$
	and is $O(1+|z|)$ as $z\to-\infty$. We multiply the inequality
	in Proposition~\ref{trace} by $2\gamma e^{2\gamma z}$ and
	integrate over $\R$. Integrating by parts on the left side
	and recalling that $\nn(M(e^z))=\#\{j:\kappa_j>e^z\}$, we obtain
	\begin{equation}
		\label{matrixLTquant}
			\sum_j\kappa_j^{2\gamma}
		+2\gamma\left(\frac1{\log(1+C_*/v)}-2\gamma\right)
		\int_{\R}e^{2\gamma z}H(z)\,dz
		\le\sum_i p_i^{2\gamma}.
	\end{equation}
	Since the coefficient of the integral is positive and $H$ is
	continuous and nonnegative, it suffices to show that $H$ is
	strictly positive at one point.

	We choose $i$ so that $p_i=\max_j p_j$. Then all diagonal entries
	of $M(p_i)$ are nonpositive and the $i$th one is zero. For any
	$j\ne i$ the principal submatrix of $M(p_i)$ corresponding to $i$
	and $j$ has negative determinant. Thus $M(p_i)$ has a positive
	eigenvalue and hence $H(\log p_i)>0$.
\end{proof}

\subsection{Proof of Proposition~\ref{trace}}
We fix $z\in\R$ such that $e^z$ differs from all the $p_i$ and
$\kappa_j$. We first separate the effect of varying the diagonal
entries of the interaction matrix from that of varying the
off-diagonal entries. To this end we put
\[
 B(t):=M(e^{z+t})+t\,\mathrm{Id},\qquad
 E(t):=\tr\big(B(t)_+\big)-\sum_i(\log p_i-z)_+ .
\]
As $t$ varies, the diagonal entries $b_i:=\log p_i-z$ of $B(t)$
remain fixed and the off-diagonal entries are $K_0(e^{z+t}|x_i-x_j|)$.
Thus $E(0)=H(z)$ and, by the same argument as for $H$, we have
$E(t)\ge0$ for all $t\in\R$.

Since $M(e^z)$ is invertible, for $|t|$ small the matrices $B(t)$
and $M(e^{z+t})=B(t)-t\,\mathrm{Id}$ have the same number of positive
eigenvalues as $M(e^z)$. Thus subtracting $t\,\mathrm{Id}$ from $B(t)$
changes the trace of the positive part by $-t\,\nn(M(e^z))$.
Similarly, the sum of the positive parts of the diagonal entries
changes by $-t\,\#\{i:p_i>e^z\}$. Differentiating at $t=0$, we obtain
\[
 H'(z)=E'(0)-\nn(M(e^z))+\#\{i:p_i>e^z\}.
\]
It therefore suffices to prove that
\begin{equation}\label{excessderivative}
 -E'(0)\ge\frac{E(0)}{\log(1+C_*/v)} .
\end{equation}

We will first show that $E$ is convex. This will allow us to estimate
$-E'(0)$ from below by estimating the decrease of $E$ between two
positive values of $t$. We do this in Step~4 using the bounds from
Steps~2 and~3.

\step{Step 1. Convexity of $E$}
For $y\in\R^2$ we put $U(y):=\diag(e^{\ii y\cdot x_j})$.
By the Bessel equation we have
\[
  (\partial_t^2+e^{2(z+t)}\Delta_y)\big(U(y)B(t)U(y)^*\big)=0 .
\]
Indeed, for $i\ne j$ we have $B''(t)_{ij}=e^{2(z+t)}|x_i-x_j|^2 B(t)_{ij}$,
while $\Delta_y$ multiplies the factor $e^{\ii y\cdot(x_i-x_j)}$ by
$-|x_i-x_j|^2$. The diagonal entries are constant.

On a closed bounded interval let $l$ be the affine function that
agrees with $E$ at the endpoints. We claim that, for any $\eps>0$,
the function $E(t)+\eps t^2-l(t)$ cannot attain its maximum in the
interior of the interval. Letting $\eps\downarrow0$, we then obtain
$E\le l$ on the interval, which proves convexity.

To prove the claim, suppose that the maximum is attained at an interior point
$t_0$ and let $P$ be the positive spectral projection of $B(t_0)$.
By the variational principle we have
$\tr(PU(y)B(t)U(y)^*)\le\tr(B(t)_+)$ with equality at $(t_0,0)$.
Since the diagonal entries of $B(t)$ are constant, the function
\[
 \tr\big(PU(y)B(t)U(y)^*\big)+\eps t^2-l(t)
\]
has a local maximum at $(t_0,0)$. This is impossible since applying
the above differential operator to this function gives $2\eps>0$.

\step{Step 2. A lower bound on the Fourier measure}
For $r>1$ and $\lambda>0$ we put
\[
 u(r,\lambda):=\frac{K_0(r\sqrt\lambda)}{K_0(\sqrt\lambda)} .
\]
For fixed $r$ the function $u$ is completely monotone in $\lambda$.
Indeed, by the Bessel equation the functions
$u_n:=(-\partial_\lambda)^n u$ satisfy, for $n\ge1$,
\[
 (-\partial_r^2-r^{-1}\partial_r+\lambda)u_n=n u_{n-1},\qquad
 u_n(1,\lambda)=u_n(\infty,\lambda)=0 .
\]
The condition at infinity follows from the Bessel equation, $K_0'=-K_1$
and the fact that both $K_0(t)$ and $K_1(t)$ are comparable to
$e^{-t}/\sqrt t$ for $t\ge1$. Thus $u_n\ge0$ by induction and the
maximum principle.

By Bernstein's theorem \cite[Theorem~1.4]{SSV} and the Fourier
transform of a Gaussian, $u(r,|y|^2)$ is the Fourier transform of
a positive measure on $\R^2$. Its mass is one since $u(r,0+)=1$.
Integrating $U(e^{z+t}\xi)B(t)U(e^{z+t}\xi)^*$ against this measure
leaves the diagonal unchanged and multiplies each off-diagonal entry
by $u(r,e^{2(z+t)}|x_i-x_j|^2)$. Thus we obtain $B(t+\log r)$.

To estimate the measure from below, we observe that
\[
 f(r,\lambda):=\sqrt r\,u(r,\lambda)-e^{-(r-1)\sqrt\lambda}
\]
satisfies
\[
 (-\partial_r^2+\lambda)f=\frac{u}{4r^{3/2}},\qquad
 f(1,\lambda)=f(\infty,\lambda)=0 .
\]
Since the right side is completely monotone in $\lambda$, the same
induction proves complete monotonicity of $f$.

For $0<s\le1$ we apply Bernstein's theorem to
$f(1+s,\lambda)/\sqrt{1+s}$ and obtain a positive measure with
Fourier transform
\[
 u(1+s,|y|^2)-\frac1{\sqrt{1+s}}e^{-s|y|}.
\]
Since $e^{-s|y|}$ is the Fourier transform of the Poisson kernel,
the measure with Fourier transform $u(1+s,|y|^2)$ dominates
\[
 \frac1{\sqrt{1+s}}\frac{s\,d\xi}{2\pi(s^2+|\xi|^2)^{3/2}}.
\]
In particular, it dominates $s^{-2}g(\xi/s)\,d\xi$ for a fixed nonnegative Schwartz
function $g$ of mass $\beta>0$ whose Fourier transform vanishes for
$|y|>1$. We can take a small multiple of the squared modulus of the
Fourier transform of a nonzero smooth function supported in $B(0,1/2)$.

\step{Step 3. A lower bound on the interaction matrix}
With $D_i:=\min_{j\ne i}|x_i-x_j|$ we claim that, for every $k>0$,
\begin{equation}\label{circlebound}
 M(k)\ge\diag\big(\log(p_i/k)-K_0(kD_i/4)\big).
\end{equation}
Indeed, we put $G_i(x):=K_0(k|x-x_i|)$ and
$u_i:=\min\{G_i,K_0(kD_i/4)\}$. The functions $u_i$ belong to $H^1$.
The distribution $(-\Delta+k^2)u_i$ is a measure supported on the
closed disk of radius $D_i/4$ about $x_i$, on which $u_i$ is constant.
Since these disks are disjoint, the positive semidefinite matrix
\[
 \frac1{2\pi}\left(\int_{\R^2}
       (\nabla u_i\cdot\nabla u_j+k^2u_i u_j)\right)_{ij}
\]
has the same off-diagonal entries as $M(k)$. In fact, for $i\ne j$
we may replace $u_i$ by $G_i$ when integrating against
$(-\Delta+k^2)u_j$ and use $(-\Delta+k^2)G_i=2\pi\delta_{x_i}$.
The diagonal entries are $K_0(kD_i/4)(k^2/(2\pi))\int u_i\le K_0(kD_i/4)$
since $k^2\int G_i=2\pi$. This proves \eqref{circlebound}.

\step{Step 4. The decrease of $E$}
We take a large absolute constant $A$ and put
\[
 t_0:=\log(1+A/v),\qquad s:=\frac A{A+v},\qquad
 J:=\{i:b_i\ge\log A\}.
\]
We will show that
\begin{equation}\label{matrixdecrease}
 E(t_0+\log(1+s))\le(1-\beta)E(t_0).
\end{equation}
Since $p_iD_i\ge v$, we have
\[
 e^{z+t_0}D_i\ge(v+A)e^{-b_i}=s^{-1}Ae^{-b_i}.
\]
For $i\in J$ we use $K_0(r)\le C+\log_+(1/r)$ to obtain
$K_0(e^{z+t_0}D_i/4)\le C+b_i-\log A\le b_i$. Thus by
\eqref{circlebound} the principal submatrix of $B(t_0)$ on $J$
is positive semidefinite.

By Step~2 we can write $B(t_0+\log(1+s))$ as an integral of
diagonal unitary conjugates of $B(t_0)$ against the measure with
Fourier transform $u(1+s,|y|^2)$. We split off the contribution of
$s^{-2}g(\xi/s)\,d\xi$. In this integral the principal submatrix on $J$
remains positive semidefinite. Since the Fourier transform of the
density vanishes for $|y|>1/s$ and $e^{z+t_0}D_i>1/s$ for $i\notin J$,
all other off-diagonal entries vanish. The diagonal entries are
$\beta b_i$, so the trace of the positive part of this integral is
$\beta\sum_i(b_i)_+$.

The remaining measure is positive and has mass $1-\beta$. Thus the
variational principle gives
\[
 \tr\big(B(t_0+\log(1+s))_+\big)
 \le\beta\sum_i(b_i)_++(1-\beta)\tr\big(B(t_0)_+\big),
\]
which proves \eqref{matrixdecrease}.

We can now use the convexity proved in Step~1. With $d:=-E'(0)$ we have
\[
 E(0)-E(t_0)\le t_0d,\qquad
 \beta E(t_0)\le E(t_0)-E(t_0+\log(1+s))\le d\log(1+s).
\]
Since $E(t_0)\ge0$, we have $d\ge0$. Combining the two estimates,
we obtain
\[
 E(0)\le\big(t_0+\beta^{-1}\log(1+s)\big)d.
\]
Since $(1+s)^{1/\beta}\le1+(2^{1/\beta}-1)s$ by convexity on $[0,1]$,
the choice of $t_0$ and $s$ gives
\[
 t_0+\beta^{-1}\log(1+s)\le\log(1+2^{1/\beta}A/v).
\]
This proves \eqref{excessderivative} with $C_*:=2^{1/\beta}A$ and
completes the proof of Proposition~\ref{trace}.\qed

\subsection{Two further estimates}

\step{An estimate with a lower limit of integration}
In Sections~\ref{sec:matrix} and~\ref{sec:separation} we will need a bound on
\[
 \sum_j(\kappa_j^{2\gamma}-e^{2\gamma a})_+
 =\int_{e^a}^\infty \nn(M(k))\,d(k^{2\gamma})
\]
for a given $a\in\R$. We proceed as in the proof of
\eqref{matrixLTquant}, integrating only over $(a,\infty)$.
For $\gamma>0$ and any $U>0$ such that
\begin{equation}\label{matrixrange}
 \log\left(1+\frac{C_*}{p_i|x_i-x_j|}\right)\le U
 \qquad(i\ne j),
\end{equation}
we obtain from Proposition~\ref{trace} and $H\ge0$
\begin{equation}\label{damp}
 \begin{aligned}
 &\int_{e^a}^\infty \nn(M(k))\,d(k^{2\gamma})
 +2\gamma\left(\frac1U-2\gamma\right)
       \int_a^\infty e^{2\gamma z}H(z)\,dz\\
 &\qquad\le\sum_i(p_i^{2\gamma}-e^{2\gamma a})_+
          +2\gamma e^{2\gamma a}H(a).
 \end{aligned}
\end{equation}
For $m=1$ this holds with equality since $H=0$.
If $a\le\min_i\log p_i$, then $H(a)=\tr\big(M(e^a)_-\big)$.

\step{Two wells of equal length}
For $m=2$ and $p_1=p_2=p$ we have
\[
 H(\log p+z)=\big(K_0(ve^z)-|z|\big)_+ .
\]
This is at least $K_0(v)/2$ for $-K_0(v)/2\le z\le0$. Thus for
large $v$ and $0<\gamma\le1$ we obtain from \eqref{matrixLTquant}
\[
 2p^{2\gamma}-\sum_j\kappa_j^{2\gamma}
 \ge c\gamma p^{2\gamma}vK_0(v)^2\ge c'\gamma p^{2\gamma}e^{-2v}.
\]
In the last inequality we used the bound on $K_0$ from Step~2
of the proof of Proposition~\ref{trace}. For two wells of equal length
satisfying the hypotheses of Proposition~\ref{pure}, we will obtain
the analogous lower bound $2p^{2\gamma}-\mathcal S_\infty(C_1+C_2)
\ge c\gamma p^{2\gamma}e^{-2v}$.


\clearpage
\part{The variational argument}\label{part:variation}

Our aim in this part is to prove the three variational results
that we will need in Part~\ref{part:combine}, namely
Propositions~\ref{locatel}, \ref{almost} and~\ref{exteriorlemma}.
Most of this part (Sections~\ref{sec:variation}--\ref{sec:applications})
is devoted to the proof of Proposition~\ref{locatel}.
A crucial role in this proof is played by the notion of an
$\eps$-approximate optimizer, introduced in Definition~\ref{variational}.

Suppose that $V$ is nearly optimal for the Lieb--Thirring
inequality. We would like to know how much of the integral
$\int_{\R^2} V^{\gamma+1}$ we can account for by disjoint
wells bounded above by $V$ that are nearly optimal for the
one-particle inequality. (We recall that the notion of a well was introduced in Section \ref{sec:reductionmain} in \eqref{well}.)

We are particularly interested in the case where we prescribe
a lower bound on the distance between the wells. Since two
wells may have very different lengths, we need to specify
in which units we measure this distance. Here we measure the
distance between their supports in units of the shorter of
their two lengths.

Given such a collection of wells, we would like the sum of
their individual eigenvalue moments to be as close as possible
to $\mathcal I(V)$. The difference between these two quantities,
which we call the loss, has two contributions. One comes from
the part of the integral left over and the other is the sum
of the deficits in the one-particle inequality for the
individual wells. In Proposition~\ref{locatel} we give an upper
bound on the infimum of the total loss for any prescribed
separation.

\step{Outline of the argument}
In Section~\ref{sec:variation} we truncate the eigenvalue sum at $n$
and consider an $\eps$-approximate optimizer $Z$ for
$\mathcal S_n/\mathcal I$. In Proposition~\ref{loc}
we find disks on which $Z$ is concentrated. We call the restrictions of $Z$
to these disks the ``cores'' of $Z$. 

In Section~\ref{sec:matrix} we use the interaction matrix of
Section~\ref{sec:interaction} to estimate how much the eigenvalue
sums can decrease when we remove cores near a given center and
slightly enlarge what remains (Proposition~\ref{saving}).
The natural quantity with which to compare this decrease is the
sum of the eigenvalue moments of the individual cores removed.

In Section~\ref{sec:separation} we use this estimate to find
a nonempty collection of cores to remove
(Proposition~\ref{incompat}). We obtain a saving for each
core with a close neighbor. The closer the nearest neighbor
is, in units of the core's own length, the larger the saving.

In Section~\ref{sec:applications} we choose $Z$ by taking the
prescribed separation into account in the variational problem.
If a core is too close to its nearest neighbor, we may have to
omit it from the collection of wells. The saving just described
compensates for this omission. 

Finally, in Section~\ref{sec:deficits} we prove the two
remaining propositions. In Proposition~\ref{almost} we show
that, if the total loss is small, we can discard wells whose
combined contribution is small and thereby ensure that each
remaining well is nearly optimal for the one-particle
inequality. In Proposition~\ref{exteriorlemma} we give
conditions under which a certain loss is unavoidable even
if we impose no separation condition.


\section{Concentration of approximate optimizers}\label{sec:variation}

We truncate the sum $\mathcal S_\infty(V)$ and put, for $n\in\mathbb N$,
\[
 \mathcal S_n(V):=\sum_{j=1}^n k_j(V)^{2\gamma}.
\]
Working with a finite sum has some technical advantages, but
we emphasize that the main goal is to obtain estimates that
are uniform in $n$, so that we can eventually pass to the
limit $n\to\infty$.

In this section we study the optimization problem for the
quotient $\mathcal S_n/\mathcal I$. In fact, it will be
necessary to consider a modified, but similar optimization
problem. Both problems can be treated conveniently in the
framework of $\eps$-approximate optimizers, which we introduce
now.

\begin{definition}[Approximate optimizers]\label{variational}
Let $\gamma>0$, $n\in\mathbb N$ and $\eps\ge0$. We call a function
$0\le Z\in L^{\gamma+1}(\R^2)$ an \emph{$\eps$-approximate optimizer}
for $\mathcal S_n/\mathcal I$ if $k_1(Z)=1$ and
\begin{equation}\label{vp}
 \mathcal S_n(Y)\le
 \frac{\mathcal S_n(Z)}{\mathcal I(Z)}\,\mathcal I(Y)+\eps\D(Z,Y)
 \qquad\text{for all }0\le Y\in L^{\gamma+1}(\R^2).
\end{equation}
\end{definition}

The normalization $k_1(Z)=1$ entails no loss of generality.
Indeed, under the dilation $V_t(y):=t^{-2}V(y/t)$, $t>0$,
each $k_j$ is divided by $t$ and each of $\mathcal S_n$,
$\mathcal I$ and $\D$ by $t^{2\gamma}$, with both arguments
of $\D$ dilated. Thus \eqref{vp} is invariant under simultaneous
dilation of $Z$ and $Y$, and we can achieve the normalization
by taking $t:=k_1(Z)$.

The particular form of the error term in \eqref{vp} will
be important when we remove part of $Z$. Indeed, if $Y$ is
obtained by setting $Z$ equal to zero on a disk $B$, then
$\D(Z,Y)=\mathcal I(Z\ind_B)$.

The following proposition is the main result of this section.

\begin{proposition}[Concentration near the lowest eigenvalue]\label{loc}
There are absolute constants $b_*,c,c_0>0$ such that for every
$0<\delta\le1/4$ there is a $\gamma_0>0$ with the following property.
Let $0<\gamma\le\gamma_0$, $n\in\mathbb N$, $0\le\eps\le c_0\delta^4$
and $1\le r\le\exp(\gamma^{-1/5})$.
For every $\eps$-approximate optimizer $Z$ there are between one and
$4n$ points $x_i\in\R^2$ at pairwise distance at least $c$ such that, with
\[
 C_i:=Z\ind_{B(x_i,e^{-b_*/\gamma})},\qquad R:=Z-\sum_i C_i,
\]
we have, for every $i$,
\begin{align}
 &|\mathcal I(C_i)-1|\le\delta,\qquad
 \left|\frac{\int C_i}{4\pi\gamma}-1\right|\le\delta,\qquad
 \gamma|\log k_1(C_i)|\le\delta,\label{core}\\
 &R\le e^{-2/\gamma}\ \text{on }\bigcup_i B(x_i,r),\qquad
 \|\sqrt R\,(-\Delta+r^{-2})^{-1}\sqrt R\|\le1-\sqrt{\gamma} . \label{diff}
\end{align}
Moreover, for every $i$ we have
\[
 \inf_{a\in\mathbb C}\int C_i|u-a|^2\le\delta\int|\nabla u|^2
 \qquad\text{for all }u\in H^1(\R^2).
\]
\end{proposition}

We call the restrictions $C_i$ of $Z$ to the disks
$B(x_i,e^{-b_*/\gamma})$ the \emph{cores} of $Z$.

By \eqref{diff}, the remainder $R$ is small within distance
$r$ of each center and, by the Birman--Schwinger principle,
$-\Delta-R$ has no eigenvalue below $-r^{-2}$.

The last assertion of Proposition~\ref{loc} is the weighted
Poincar\'e inequality in \eqref{well} with $\nu$ replaced by
$\delta$. We will find it convenient to express this inequality
in terms of the Birman--Schwinger operator.
For $0\le X\in L^1(\R^2)\cap L^{\gamma+1}(\R^2)$ we denote by $P$ the
orthogonal projection in $L^2(\R^2)$ onto the orthogonal complement of
$\sqrt X$. For $k>0$ we put $\|u\|_{(k)}^2:=\int(|\nabla u|^2+k^2|u|^2)$.
Then
\begin{equation}\label{weightedprojection}
 \sup_{\|u\|_{(k)}=1}\inf_{a\in\mathbb C}\int X|u-a|^2
 =\big\|P\sqrt X\,(-\Delta+k^2)^{-1}\sqrt X P\big\|.
\end{equation}
Indeed, the infimum is $\|P(\sqrt X u)\|_2^2$, so both sides
are the squared norm of $P\sqrt X\,(-\Delta+k^2)^{-1/2}$.

\subsection{The Birman--Schwinger principle and the one-particle constant}
Writing $N_V(k):=\#\{j:k_j(V)>k\}$, we have
\[
 \mathcal S_n(V)=\int_0^\infty \min\{n,N_V(k)\}\,d(k^{2\gamma}).
\]

By the Birman--Schwinger principle (see \cite[Section~1.2]{FLW}),
we have, for $k>0$,
\[
 N_V(k)=n_+\big(\sqrt V\,(-\Delta+k^2)^{-1}\sqrt V-I\big),
\]
where $n_+(A)$ denotes the number of strictly positive eigenvalues
of $A$, counted with multiplicity.

In view of the kernel formula in Section~\ref{sec:interaction},
we write the convolution kernel of $(-\Delta+k^2)^{-1}$ as
\[
 G_k(x):=(2\pi)^{-1}K_0(k|x|).
\]

\begin{lemma}[The one-particle bound]\label{prelim}
Let $0\le X\in L^{\gamma+1}(\R^2)$ and $k>0$. The first bound below
holds for all $\gamma>0$ and the second for small $\gamma$.
\begin{equation}\label{BS}
 \begin{gathered}
 \|\sqrt X\,(-\Delta+k^2)^{-1}\sqrt X\|
 \le(\mathcal I(X)/k^{2\gamma})^{1/(\gamma+1)},\\
 \max_{t\in\{\|G_1\|_{1+1/\gamma},(L_{\gamma,2}^{(1)})^{1/(\gamma+1)}\}}
 |4\pi e\gamma\,t-1|\le C\gamma\log(1/\gamma).
 \end{gathered}
\end{equation}
\end{lemma}

\begin{proof}
	For $X\ne0$ the lowest eigenvalue of $-\Delta-X/\|\sqrt X\,(-\Delta+k^2)^{-1}\sqrt X\|$ is $-k^2$. The first bound in \eqref{BS} now follows from the definition
	of $L_{\gamma,2}^{(1)}$ in \eqref{eq:defl1}. 
	
	To verify the second one, we use
\[
 \int_{\R^2}\log_+^{1+1/\gamma}(1/|x|)\,dx=\pi\,2^{-1-1/\gamma}\Gamma(2+1/\gamma).
\]
By the bounds at zero and at infinity in Section~\ref{sec:interaction},
the difference between $K_0(|x|)$ and $\log_+(1/|x|)$ has uniformly
bounded $L^{1+1/\gamma}$ norm. Stirling's formula gives the stated estimate for
the kernel norm. Schur's test with weight $\sqrt X$ and H\"older's
inequality give
\[
 \|\sqrt X\,(-\Delta+k^2)^{-1}\sqrt X\|\le\|X\|_{\gamma+1}\|G_k\|_{1+1/\gamma}
 =k^{-2\gamma/(\gamma+1)}\|X\|_{\gamma+1}\|G_1\|_{1+1/\gamma}.
\]
For $X\ne0$ we have $k_1(X)>0$. Indeed, testing on $\sqrt X\ind_B$
for any disk $B$ with $\int_B X>0$, we use
$\inf_{x,y\in B}G_k(x-y)\to\infty$ as $k\downarrow0$.
Taking $k:=k_1(X)$ and then the supremum over $X$ yields
$(L_{\gamma,2}^{(1)})^{1/(\gamma+1)}\le\|G_1\|_{1+1/\gamma}$. Conversely, we take
$X:=4\gamma\ind_{B(0,1)}$ and $k:=e^{-1/(2\gamma)-C}$. Then
\[
 \frac{\langle X,(-\Delta+k^2)^{-1}X\rangle}{\int X}
 =2\gamma\log(1/k)+O(\gamma)\ge1
\]
for $C$ large. Thus $k_1(X)\ge k$ by the Birman--Schwinger principle.
Hence
$L_{\gamma,2}^{(1)}\ge e^{-1-2\gamma C}/(\pi(4\gamma)^{\gamma+1})$, as needed.
\end{proof}

\subsection{Comparison of quadratic forms}
If $X=\sum_i X_i$ with $X_i\ge0$, we put
$T((f_i)_i):=(-\Delta+k^2)^{-1/2}\sum_i\sqrt{X_i}f_i$
on the direct sum of the spaces $L^2(\R^2)$.
Then $TT^*=(-\Delta+k^2)^{-1/2}X(-\Delta+k^2)^{-1/2}$ depends
linearly on $X$. Since the nonzero eigenvalues of $T^*T$ and $TT^*$
coincide, comparison with the case of one summand shows that the form
\[
 \langle g,(-\Delta+k^2)^{-1}g\rangle-\sum_i\|f_i\|_2^2,\qquad
 g:=\sum_i\sqrt{X_i}f_i,
\]
has exactly $N_X(k)$ positive eigenvalues, even when the supports overlap.

\begin{lemma}[Enlargement of the exterior]\label{increase}
Let $Y\ge0$ and $Y/(1-\theta)+U\in L^{\gamma+1}$. We add to the
quadratic form of $\sqrt Y\,(-\Delta+k^2)^{-1}\sqrt Y-I$ the terms
\begin{equation}\label{rule}
       \int\theta |f|^2+\int U|\psi|^2,\qquad
       \psi:=(-\Delta+k^2)^{-1}(\sqrt Y f),\quad 0\le\theta<1,\quad U\ge0.
\end{equation}
The self-adjoint operator associated with the enlarged quadratic form has at most
$N_{Y/(1-\theta)+U}(k)$ positive eigenvalues.
\end{lemma}
\begin{proof}
For $X_1:=Y/(1-\theta)$ and $X_2:=U$ we take $f_1:=\sqrt{1-\theta}f$
and $f_2:=\sqrt U\psi$. Then $g=\sqrt Y f+U\psi$, so the quadratic form on the direct sum
equals the original form for $Y$ plus \eqref{rule} and
$\langle U\psi,(-\Delta+k^2)^{-1}(U\psi)\rangle\ge0$. The map $f\mapsto(f_1,f_2)$
is injective. When integrating we choose $\theta,U$ independently of $k$.
\end{proof}

\begin{lemma}[A local gradient estimate]\label{distant}
Let $B_d$ be a disk of radius $d>0$, $k>0$,
$0\le Y\in L^{\gamma+1}(\R^2)$ and $f\in L^2(\R^2)$. We set
\[
 \psi:=(-\Delta+k^2)^{-1}(\sqrt Y f),\qquad
 \psi_{\rm far}:=(-\Delta+k^2)^{-1}\big(\ind_{\R^2\setminus B_d}\sqrt Y f\big).
\]
Then, with $B_{d/4}$ concentric with $B_d$,
\begin{equation}\label{far}
 \sup_{B_{d/4}}|\nabla\psi_{\rm far}|\le C d^{-2}\|\psi\|_{L^2(B_d)}
                      +C d^{-1}\int_{B_d}\sqrt Y|f| .
\end{equation}
\end{lemma}
\begin{proof}
If $(-\Delta+k^2)u=0$ in a neighborhood of $\overline{B(x,s)}$,
then
\[
 \frac{1}{2\pi s}\int_{\partial B(x,s)}u\,d\sigma=I_0(ks)u(x),
\]
where $d\sigma$ denotes arc length and $I_0$ is the modified Bessel
function of the first kind of order zero. Indeed, the left side,
as a function $v$ of $s$, satisfies $v''+s^{-1}v'=k^2v$ and
$v(s)\to u(x)$ as $s\downarrow0$.
The identity also holds for complex $k$ by the same argument.

For $x\in B_{d/4}$ we rescale a fixed nonnegative radial function of
integral one to obtain $\phi\in C_c^\infty(B(x,d/4))$, radial about
$x$, with $\int\phi=1$. Applying the identity to $\nabla\psi_{\rm far}$
and using $I_0(ks)\ge1$, we obtain
\[
 |\nabla\psi_{\rm far}(x)|
 \le\left|\int\phi\,\nabla\psi_{\rm far}\right|
 =\left|\int\nabla\phi\,\psi_{\rm far}\right|.
\]
We insert $\psi_{\rm far}=\psi-(-\Delta+k^2)^{-1}(\ind_{B_d}\sqrt Y f)$.
As $\int\nabla\phi=0$, we may subtract $(2\pi)^{-1}K_0(kd)$ from the
kernel. The resulting kernel has $L^2(B_d)$ norm $O(d)$ in one variable,
uniformly in the other. Indeed, the bound on $tK_0'(t)$ in
Section~\ref{sec:interaction} gives $|K_0(ka)-K_0(kd)|\le|\log(a/d)|$.
The assertion now follows from Cauchy--Schwarz and $\|\nabla\phi\|_2\le C d^{-2}$.
\end{proof}


\subsection{Local bounds and Euler--Lagrange inequalities}
For the rest of this section we assume that $\gamma>0$ is sufficiently
small and $0\le\eps\le1/4$. We fix $n\in\mathbb N$ and an
$\eps$-approximate optimizer $Z$ and put
\[
 \lambda_\pm:=\frac{\mathcal S_n(Z)}{\mathcal I(Z)}\pm\eps .
\]

We claim that $\lambda_+\ge1$. Indeed, applying \eqref{vp}
to the dilation $Y_t$ of $Y$, we obtain
\[
 k_1(Y)^{2\gamma}\le\mathcal S_n(Y)
 \le\lambda_+\mathcal I(Y)+\eps t^{2\gamma}\mathcal I(Z).
\]
Letting $t\downarrow0$ and using the optimality of the
one-particle constant, we obtain the claim. 

Consequently,
$\lambda_-\ge1-2\eps\ge1/2$ and $\lambda_+/\lambda_-\le2$.

Our first goal is a bound on $\mathcal I(Z\ind_{B_s})$ independent
of $n$. We remove the restriction $X$ of $Z$ to a concentric disk
$B_a$ with $s\le a\le2s$. A single linear condition will suffice to
bound the decrease in the counting function by one after a suitable
enlargement of $Z-X$.

\begin{lemma}[Integral on a disk]\label{disklemma}
Let $Z$ be an $\eps$-approximate optimizer and let $B_s$ be a disk of
radius $s$. Uniformly in the center of the disk, we have
\begin{equation}\label{disk}
 \mathcal I(Z\ind_{B_1})\le C,\qquad
 \lambda_-\mathcal I(Z\ind_{B_s})\le 1+C(\gamma+s^2)\qquad (0<s<c).
\end{equation}
Moreover, $\lambda_-\le1+C\gamma\log(1/\gamma)$.
\end{lemma}
\begin{proof}
\step{Deleting a disk}
We translate the center to the origin and write $B_s:=B(0,s)$.
For $d\ge\max(8s,\gamma)$ we put
\[
 w(y):=\min(1,s/|y|)\ind_{B_d}(y),\qquad
 q:=\int wZ,\qquad P:=L_{\gamma,2}^{(1)}\int wZ^{\gamma+1}.
\]
Let $X:=Z\ind_{B_a}$ for $s\le a\le2s$. Suppose that for all such
$a$, all $0<k\le1$ and all $h\in L^2(X\,dx)$ with $\int Xh=0$ we have
\begin{equation}\label{diskgap}
 \int X|h|^2-\langle g,(-\Delta+k^2)^{-1}g\rangle
 \ge \Lambda\|g\|_1^2,\qquad g:=Xh .
\end{equation}
We claim that if $\Lambda\ge1$ and $q/\Lambda$ is sufficiently small, then
\begin{equation}\label{diskcost}
 \mathcal I(Z\ind_{B_s})
 \le\lambda_-^{-1}+\frac C\Lambda\left(qP+\frac{s^2}{\gamma d^2}\right).
\end{equation}

Indeed, for $x\in B_a$ and $a<|y|<d$, the bound $|2\pi rG'_k(r)|\le1$ gives
\[
 |G_k(x-y)-G_k(y)|\le C\left(w(y)+\log_+\frac{s}{|y|-a}\right).
\]
We choose $a$ so that the integral of the squared logarithm against
$Z$ on $a<|y|<d$ is at most $Cq$. This follows by averaging over
$s\le a\le2s$, since the logarithm vanishes outside $B_{3s}$,
$w\ge1/3$ there and $\int_0^1\log^2 t\,dt=2$.

For $\psi:=(-\Delta+k^2)^{-1}(\sqrt{Z-X}\,f)$ we therefore have
\[
 |\langle g,\psi\rangle|
 \le C\|g\|_1\left(\left(q\int w|f|^2\right)^{1/2}
                        +s d^{-2}\|\psi\|_{L^2(B_d)}\right).
\]
Indeed, since $\int g=0$, we may subtract $\psi(0)$ from $\psi$.
For the contribution from $B_d$ we use the preceding kernel bound
and Cauchy--Schwarz, recalling that $w\ge1/3$ on $B_{3s}$. For the
contribution from the complement of $B_d$ we use \eqref{far} and
\[
 \frac{s}{d}\int_{B_d}\sqrt{Z-X}\,|f|
 \le\left(q\int w|f|^2\right)^{1/2},
\]
since $s/d\le w$ on $B_d$.

We now write the Birman--Schwinger form for $Z$ minus the identity
on the direct sum corresponding to $X$ and $Z-X$. We may take the
first component to be $\sqrt X h$, since its part on $\{X=0\}$ only
decreases the form. Denoting the second component by $f$ and imposing
$\int Xh=0$, we bound the terms involving $h$ from above by
\[
 -\Lambda\|g\|_1^2+2\re\langle g,\psi\rangle
\]
by \eqref{diskgap}. Completing the square in $\|g\|_1$, we bound
this expression by \eqref{rule} with
\[
 \theta:=Cqw/\Lambda\le1/2,\qquad U:=Cs^2\ind_{B_d}/(\Lambda d^4).
\]
The condition $\int g=0$ reduces the dimension of a positive subspace
by at most one. On the resulting subspace the projection onto $f$
is injective, since for $f=0$ the form is nonpositive.
Thus Lemma~\ref{increase} gives
\[
 N_Z(k)\le 1+N_Y(k),\qquad Y:=\frac{Z-X}{1-\theta}+U .
\]
Truncating at $n$ and integrating, we obtain
$\mathcal S_n(Z)-\mathcal S_n(Y)\le1$ since $k_1(Z)=1$.
By \eqref{vp} and $\D(Z,Y)\le\mathcal I(X)+\D(Y,Z-X)$ we conclude that
\[
 \lambda_-\mathcal I(X)\le1+\lambda_+\D(Y,Z-X).
\]
To estimate the last term we use $\theta\le1/2$ and obtain
\[
 \D(Y,Z-X)\le C L_{\gamma,2}^{(1)}
       \int\big(\theta Z^{\gamma+1}+U(Z+U)^\gamma\big)
 \le C\left(\frac{qP}\Lambda+\gamma^{-1}\int U\right).
\]
Indeed, testing $-\Delta-Z\ge-1$ on a cutoff at radius $d$ gives
$\int_{B_d}Z\le C(1+d^2)$. Since $d\ge\gamma$ and $U$ is constant
on $B_d$ with $U\le C/d^2$, H\"older's inequality gives
$\int_{B_d}(Z+U)^\gamma\le Cd^2$. This proves the second inequality
by \eqref{BS}. Now $\lambda_+/\lambda_-\le2$ and
$\mathcal I(Z\ind_{B_s})\le\mathcal I(X)$ give \eqref{diskcost}.

\step{Application to small disks}
Since $k_1(Z)=1$, testing the Birman--Schwinger operator at $k=1$ on
$\sqrt X|h|$ gives $\int X|h|^2\ge\langle |g|,(-\Delta+1)^{-1}|g|\rangle$.
For small $s$ the kernel $G_1$ is bounded below by
$\Lambda:=c\log(1/s)$ on $B_a\times B_a$. Since the kernel
$G_1-\Lambda$ is nonnegative there and $\int g=0$, we have
\[
 \langle |g|,(-\Delta+1)^{-1}|g|\rangle-\Lambda\|g\|_1^2
 \ge\langle g,(-\Delta+1)^{-1}g\rangle .
\]
This proves \eqref{diskgap} for $k=1$.
For $k<1$ the kernel difference $G_k-G_1$ on the disk is a constant
plus $O(s)$, so the estimate persists after decreasing the constant
$c$ in $\Lambda=c\log(1/s)$, if necessary.

We fix a small $s$ independently of $\gamma$ and put
\[
 q_0:=\sup_{x\in\R^2}\int_{B(x,s)}Z,\qquad
 P_0:=\sup_{x\in\R^2}\mathcal I(Z\ind_{B(x,s)}).
\]
Testing on the disk as above gives $q_0\le C/\log(1/s)$. Taking
$d:=s/\sqrt{q_0}\ge8s$, we cover dyadic annuli by disks of radius $s$
to get $q\le Cq_0d/s$ and $P\le CP_0d/s$. In particular $q/\Lambda$
is small and \eqref{diskcost} gives
\[
 P_0\le2+\frac C{\log(1/s)}(P_0+q_0/\gamma).
\]
Since $q_0/\gamma\le C(s^2+P_0)$ by
$Z/\gamma\le C(1+L_{\gamma,2}^{(1)}Z^{\gamma+1})$, absorption and
covering give the unit disk bound. For arbitrarily small $s$ we use this
bound with $d:=\gamma^{-1/2}$. Now $q/\gamma+P\le C(1+sd)$ by covering
with unit disks. Thus \eqref{diskcost} gives
$\mathcal I(Z\ind_{B_s})\le\lambda_-^{-1}+C(\gamma+s^2)$.

We put $L:=\log(1/\gamma)$. By H\"older's inequality each unit
disk has $Z$-integral $O(\gamma)$. Both $G_1(x)\ind_{\{|x|\ge\gamma\}}$
and the average of $G_1$ on $B(x,\gamma)$ are bounded by $CL e^{-c|x|}$ by the logarithmic singularity
and exponential decay. Their convolutions with $Z$ are therefore
$O(\gamma L)$. Inside $B(y,\gamma)$ we apply H\"older's inequality,
\eqref{BS} and the preceding estimate at $s=\gamma$. Since $k_1(Z)=1$,
Schur's test with weight $\sqrt Z$ gives
\[
 1\le\sup_y(G_1*Z)(y)
 \le C\gamma L+(1+C\gamma L)(\lambda_-^{-1}+C\gamma)^{1/(\gamma+1)}.
\]
Hence $\lambda_-\le1+C\gamma L\le2$, so multiplying the bound on
$\mathcal I(Z\ind_{B_s})$ by $\lambda_-$ gives \eqref{disk}.
\end{proof}

We now derive the analogue of the Euler--Lagrange equation for
$\eps$-approximate optimizers. Since the variational inequality
\eqref{vp} allows for an error, we obtain an upper and a lower bound
which coincide when $\eps=0$.

\begin{lemma}[Euler--Lagrange inequalities for approximate optimizers]\label{euler}
Let $Z$ be an $\eps$-approximate optimizer. For $1\le j\le n$
with $k_j(Z)>0$, let $u_j$ be real orthonormal eigenfunctions of
$-\Delta-Z$ corresponding to the eigenvalues $-k_j(Z)^2$. Then the function
\[
 F=\left(\sum_{\substack{1\le j\le n\\ k_j(Z)>0}}
              k_j(Z)^{2\gamma-2}u_j^2\right)^{1/2}
\]
satisfies
\begin{equation}\label{el}
 \begin{gathered}
 (\gamma+1)\lambda_- L_{\gamma,2}^{(1)} Z^\gamma
 \le \gamma F^2\le (\gamma+1)\lambda_+ L_{\gamma,2}^{(1)} Z^\gamma,\\
 -\Delta F\le ZF,\qquad \sup F\le C/\gamma .
 \end{gathered}
\end{equation}
\end{lemma}
\begin{proof}
We restrict the quadratic form of $-\Delta-Z-tW$ to the span of the $u_j$.
In this basis the corresponding matrix is
$-\diag(k_j(Z)^2)-t(\int u_iWu_j)_{ij}$.
At $t=0$ the derivative of the sum of
the $\gamma$-th powers of the absolute values of its negative eigenvalues
is $\gamma\int F^2W$. By the min--max principle this sum is bounded above
by $\mathcal S_n(Z+tW)$, with equality at $t=0$. For bounded nonnegative
$W$ of compact support, \eqref{vp} gives
\[
 \mathcal S_n(Z+tW)-\mathcal S_n(Z)
 \le\lambda_+\big(\mathcal I(Z+tW)-\mathcal I(Z)\big)\qquad(t>0).
\]
Dividing by $t$ and letting $t\downarrow0$ gives the upper bound on
$\gamma F^2$ in \eqref{el}. Taking $-W$ with $W$ supported where $Z$
is bounded away from zero replaces $\lambda_+$ by $\lambda_-$ and
gives the lower bound on $\gamma F^2$. This argument also
applies when the last eigenvalue is multiple. The differential inequality
follows from the eigenvalue equations by applying the chain rule to
$(F^2+\eta^2)^{1/2}$ and letting $\eta\downarrow0$.

For each fixed problem $F$ is continuous, bounded and vanishes at
infinity. This follows from the resolvent equation since $Zu_j\in L^a$
for some $a>1$ by Sobolev embedding. Averaging Green's formula for
$-\Delta F\le ZF$ over disks of radii $0<s<r$ with respect to
$2s\,ds/r^2$, we obtain
\[
 F(x)\le\frac1{\pi r^2}\int_{B(x,r)}F
 +\frac1{2\pi}\int_{B(x,r)}\log\frac r{|x-y|}\,Z(y)F(y)\,dy .
\]
We take $r=1$. Since $F\le C\gamma^{-1}Z^{\gamma/2}$ and
$\int_{B(x,1)}Z^{\gamma+1}\le C\gamma$ by \eqref{disk} and \eqref{BS},
we have $\int_{B(x,1)}F\le C/\gamma$ and, for $p:=(\gamma+1)/(1+\gamma/2)$,
\[
 \|ZF\|_{L^p(B(x,1))}\le C\gamma^{1/p-1}\le C .
\]
The assertion follows by H\"older's inequality since
$p'=2+2/\gamma$ and $\|\log_+(1/|\cdot|)\|_{p'}\le Cp'$.
\end{proof}

\begin{proof}[Proof of Proposition~\ref{loc}]
We put $\sigma:=c_0\delta^4$ with $c_0$ a small absolute constant
and take $\gamma$ sufficiently small depending on $\sigma$.
Since $\eps\le\sigma$, the proof of Lemma~\ref{disklemma} gives
$1\le\sup(G_1*Z)\le1+C\sigma$ and the contribution from distances
larger than $\gamma$ is at most $\sigma$. Thus
\[
 \mathcal K:=\{y:(G_1*Z)(y)\ge1-\sigma\}
\]
is nonempty and compact since $G_1*Z$ is continuous and vanishes at infinity.

We first show that near each point of $\mathcal K$ the function $Z$
is concentrated on a very small disk. We then use the Euler--Lagrange
inequalities to find all the disks needed to obtain \eqref{diff}.

\step{Step 1. Concentration on a disk}
We first record what happens whenever $X:=Z\ind_{B(y,\gamma)}$ and
\[
 [(-\Delta+1)^{-1}X](y)\ge1-h,\qquad
 2\sigma\le h\le h_0
\]
for a small absolute constant $h_0>0$.
We translate $y$ to the origin. H\"older and \eqref{BS} give
$\mathcal I(X)\ge1-O(h)$. We put
\[
 d\nu:=\frac{X\,dx}{4\pi\gamma},\qquad
 S_z(x):=2\gamma\log_+(1/|x-z|),\qquad S:=S_0 .
\]
Then $\int S\,d\nu\ge1-O(h)$ by the expansion of $G_1$ and,
uniformly in $z$,
\[
 \int e^{(1-2\gamma)\max(S,S_z)-1}\,d\nu\le1+C\sigma.
\]
Indeed, by \eqref{disk} we have $\mathcal I(X)\le1+C\sigma$.
Thus \eqref{BS} gives $\|X\|_{\gamma+1}\le4\pi e\gamma(1+C\sigma)$.
The integral over $B(0,\gamma)$ of the $(1+1/\gamma)$-th power of
$e^{(1-2\gamma)\max(S,S_z)}$ is at most $C/\gamma$, since
$2(\gamma+1)(1-2\gamma)\le2-2\gamma$. Hence the bound on the
exponential integral follows by H\"older's inequality, using
$(C/\gamma)^{\gamma/(\gamma+1)}\le1+C\sigma$.
Applying the inequality $e^{\max(a,b)-1}-a\ge c((a-1)^2+(b-1)_+^2)$
for $a,b\ge0$ with $a:=(1-2\gamma)S$ and $b:=(1-2\gamma)S_z$, we obtain
\[
 \int\big((S-1)^2+(S_z-1)_+^2\big)\,d\nu\le Ch,\qquad
 \int d\nu=1+O(\sqrt h).
\]
Here $\int d\nu\le C$ by the bound on unit disks, and $\int S\,d\nu\le1+Ch$
by the exponential bound. Since
$S_z(x)\ge\min(S(x),S(z))-2\gamma\log 2$, we obtain
\begin{equation}\label{var}
 \iint (S_z(x)-1)^2\,d\nu(x)d\nu(z)\le Ch,\qquad
 \int X\,|1-(-\Delta+1)^{-1}X|\le C\gamma\sqrt h .
\end{equation}
For the second estimate we used
$[(-\Delta+1)^{-1}X](z)=\int S_z\,d\nu+O(\gamma)$ on $B(0,\gamma)$
and Cauchy--Schwarz.

In fact, for the much smaller disk $B:=B(0,e^{-1/(4\gamma)})$ we have
\[
 \mathcal I(Z\ind_B)=1+O(h),\qquad \int_B Z=4\pi\gamma(1+O(\sqrt h)).
\]
Indeed, its complement in $B(0,\gamma)$ has $S\le1/2$ and hence
$\nu$-measure at most $Ch$. This leaves $\int S\,d\nu\ge1-Ch$ on
the smaller disk, and we use H\"older's inequality and \eqref{disk} as above.

\step{Step 2. Disks away from $\mathcal K$}
We put $B_*:=1/\sigma$ and $R_*:=\exp(\gamma^{-1/4})$. We claim that
\begin{equation}\label{empty}
 0<t\le R_*,\quad B(x,5B_*t)\cap\mathcal K=\varnothing
 \quad\Longrightarrow\quad \mathcal I(Z\ind_{B(x,t)})\le\tfrac32 .
\end{equation}
In particular, such a disk cannot contain two disjoint disks as
in Step~1, each with normalized integral close to one.

For $t\le\gamma$ the claim follows from \eqref{disk}. For
$\gamma<t\le R_*$ we proceed by doubling. We cover $B(x,B_*t)$
by $O(B_*^2)$ disks of radius $t/2$ centered there. For each such
center $y$ we have $B(y,5B_*t/2)\subset B(x,5B_*t)$, so the induction
hypothesis applies. By H\"older's inequality, \eqref{BS} and
$R_*^{2\gamma}\le2$, the integral of $Z$ on each disk is at most
$C\gamma$. Thus with $s=t$, $d=B_*t$ in \eqref{diskcost}
we have $q\le C\gamma B_*^2$ and $P\le CB_*^2$.

For $X:=Z\ind_{B(x,a)}$, $t\le a\le2t$, we have $\int X\le C\gamma$
by covering $B(x,a)$ with a bounded number of these disks. For $g=Xh$ with
$\int g=0$ we have
\[
 \langle g,(-\Delta+k^2)^{-1}g\rangle
 \le \langle g,(-\Delta+t^{-2})^{-1}g\rangle+C\|g\|_1^2
 \le (1-\sigma+C\gamma\log R_*)\int X|h|^2 .
\]
Indeed, we use monotonicity for $k\ge1/t$ and otherwise $G_k-G_{1/t}$
is a constant plus $O(1)$ on the disk. For the second bound we use
Schur's test, since the disk misses $\mathcal K$ and
$G_{1/t}\le G_1+(2\pi)^{-1}\log_+ t$. Now
$C\gamma\log R_*\le\sigma/2$ for small $\gamma$ and
$\|g\|_1^2\le C\gamma\int X|h|^2$ by Cauchy--Schwarz.
This proves \eqref{diskgap} with $\Lambda=c\sigma/\gamma$.
Since $q/\Lambda\le C\gamma^2/\sigma^3$, we may apply
\eqref{diskcost}. The error is at most $C(\gamma^2 B_*^4+B_*^{-2})/\sigma\le C\sigma$,
which proves \eqref{empty} since $\lambda_-\ge1-2\sigma$.

\step{Step 3. An estimate on disks of radius $\gamma$}
Let $F$ be as in Lemma~\ref{euler}. We put $F_*:=\sup F$ and
\[
 d_0(x):=\dist(x,\mathcal K),\qquad
 u(x):=\frac{1}{\pi\gamma^2 F_*}\int_{B(x,\gamma)}F(y)\,dy .
\]
We will show that
\begin{equation}\label{avg}
 \sup_{d_0\le32B_*r}u\le C\sqrt\sigma .
\end{equation}
With the same indices as in the definition of $F$ we put
$f:=(k_j(Z)^{\gamma-1}u_j)_j$. Then $|f|=F$ and
\[
 f=\psi+(-\Delta+1)^{-1}(Zf),\qquad
 \psi_j:=(-\Delta+1)^{-1}\big((1-k_j(Z)^2)f_j\big).
\]
Since $k_j(Z)\le1$ and $\nabla G_1\in L^1$, we have $|\nabla\psi|\le CF_*$.
For $y\in\mathcal K$, Step 1 applies to $X:=Z\ind_{B(y,\gamma)}$ with
$h:=2\sigma$. Integrating the identity for $f$ against $X$ and using the symmetry of the resolvent kernel gives
\[
 \left|\int X\psi\right|
 \le F_*\left(\int X|1-(-\Delta+1)^{-1}X|
                  +\int X(-\Delta+1)^{-1}(Z-X)\right)
 \le C\gamma\sqrt\sigma\,F_*
\]
by \eqref{var} and the bound $(-\Delta+1)^{-1}Z\le1+C\sigma$.
Since $\int X\ge c\gamma$, the bound on $\nabla\psi$ gives
$|\psi(y)|\le C\sqrt\sigma\,F_*$. The average of $G_1*Z$ on
each disk of radius $\gamma$ is at most $\sigma$ by the proof of
Lemma~\ref{disklemma}. Thus $u\le C\sqrt\sigma$ for $d_0\le4\gamma$.

To extend this estimate to larger distances, we compare $u$ with a
function which is small up to distance $32B_*r$ and at least one
beyond distance $R_*$. For $\gamma\le d_0\le2R_*$ we put
\[
 b:=3z-z^2,\qquad z:=\frac{\log(d_0/\gamma)}{S_*},
 \qquad S_*:=\log(2R_*/\gamma).
\]
For $D:=d_0(x)$ with $4\gamma<D<R_*$ we denote the average
over $\partial B(x,D/4)$ by $\mathcal M_x$.
By \eqref{el}, $-\Delta u$ is bounded above by the average of $Z$
on disks of radius $\gamma$. Green's formula gives
\[
 u(x)-\mathcal M_x u\le CS_*\int_{B(x,D/2)}Z\le C\gamma B_*^2 S_* .
\]
Indeed, the average of $\log_+(D/(4|x-\cdot|))$ on any such disk
is at most $CS_*$. We cover $B(x,D/2)$ by $O(B_*^2)$ disks of
radius $D/(20B_*)$ centered there and use \eqref{empty} and
H\"older's inequality.

For $y\in\mathcal K$ with $|x-y|=D$, replacing $d_0$ by $|\cdot-y|$
in $b$ gives a function $b_y\ge b$ on $B(x,D/4)$ with equality at $x$,
since both distances lie in $[\gamma,2R_*]$ and $3z-z^2$ is increasing on $[0,1]$.
As $-\Delta b_y=2/(S_*^2|\cdot-y|^2)$, Green's formula gives
\[
 b(x)-\mathcal M_x b\ge b_y(x)-\mathcal M_x b_y\ge c/S_*^2
 > C\gamma B_*^2S_*
\]
for small $\gamma$ since $S_*=O(\gamma^{-1/4})$ and $B_*$ is fixed.
Thus $(u-b)(x)<\mathcal M_x(u-b)$ whenever $4\gamma<d_0(x)<R_*$.
Consequently the maximum of $u-b$ on $\{\gamma\le d_0\le2R_*\}$
is attained where either $d_0\le4\gamma$, in which case $u\le C\sqrt\sigma$,
or $d_0\ge R_*$, in which case $u\le1\le b$.
Finally, since $\log r\le\gamma^{-1/5}$, we have $32B_*r<R_*$ and
\[
 b\le\frac{3\log(32B_*r/\gamma)}{S_*}
 \le C\gamma^{1/20}\le\sqrt\sigma
 \qquad(\gamma\le d_0\le32B_*r).
\]
This proves \eqref{avg}.

\step{Step 4. Choosing the disks}
For almost every $x$ with $d_0(x)\le30B_*r$ and
$Z(x)\ge e^{-2/\gamma}$, \eqref{el} gives $F(x)\ge c/\gamma$.
We choose $y$ maximizing $F(y)e^{-|x-y|/\sqrt\gamma}$. Then
$|x-y|\le C\sqrt\gamma$ and $F\le e^{\sqrt\gamma}F(y)$ on
$B(y,\gamma)$. Since $d_0(y)\le32B_*r$, we have
$F_*u(y)\le C\sqrt\sigma\,F(y)$ by \eqref{avg} and \eqref{el}.
By the averaged Green inequality in Lemma~\ref{euler} and
$\log(\gamma/s)\le K_0(s)$ for $0<s\le\gamma$, we obtain
\[
 F(y)\le F_*u(y)+e^{\sqrt\gamma}F(y)
       [(-\Delta+1)^{-1}(Z\ind_{B(y,\gamma)})](y).
\]
Thus Step~1 applies with $h:=C\sqrt\sigma$.

We choose a maximal disjoint collection of these disks. It is nonempty
since the disks about points of $\mathcal K$ contain points with
$Z\ge e^{-2/\gamma}$ by Step 1. There are at most $4n$ disks since
$\lambda_-\mathcal I(Z)\le n$ and each disk has normalized integral at
least $1-Ch$. By \eqref{disk} two such disks cannot lie in a disk of
small fixed radius, so their centers have fixed positive separation.

By maximality each $x$ under consideration lies within $C\sqrt\gamma$
of a chosen center $x_i$. We claim that $|x-x_i|<e^{-b_*/\gamma}$
for a small absolute $0<b_*<1/4$. Suppose otherwise and apply the
averaged Green inequality at $x$ with radius $\gamma$. Every point of
$B(x_i,e^{-1/(4\gamma)})$ is at distance at least
$\tfrac12 e^{-b_*/\gamma}$ from $x$. Thus the logarithm in the integral
is at most $Cb_*/\gamma$ on this disk, and its contribution is at most
$Cb_*F_*$ by the mass bound. By Step~1 and \eqref{disk}, the rest
of $B(x,\gamma)$ outside this smaller disk has normalized integral
$O(h)$, since both disks lie in a disk of radius $C\sqrt\gamma$.
Thus by H\"older's inequality and \eqref{BS} we have
$F(x)\le F_*(u(x)+Cb_*+Ch^{1/(\gamma+1)})$, contradicting
$F(x)\ge c/\gamma$ for small $b_*,c_0$.

For $C_i:=Z\ind_{B(x_i,e^{-b_*/\gamma})}$, Step 1 gives
$\mathcal I(C_i)=1+O(h)\ge7/8$ and $\int C_i=4\pi\gamma(1+O(\sqrt h))$.
We now use a single rank-one approximation to obtain
both the weighted Poincar\'e inequality and the estimate on $k_1(C_i)$.
With $r_0:=e^{-1/(2\gamma)}$ we have, uniformly for $k>0$,
\[
 \iint C_i(x)\big|G_k(x-z)-G_k(r_0)\big|^2 C_i(z)\,dx\,dz\le Ch .
\]
Indeed, $2\pi|G_k(s)-G_k(r_0)|\le|\log(s/r_0)|$, and
$2\gamma|\log(|x-z|/r_0)|=|S_z(x)-1|$ on the support of the
integrand. Thus the bound follows from \eqref{var}.

Replacing the kernel $G_k$ by $G_k(r_0)$ therefore changes the
Birman--Schwinger operator by at most $C\sqrt h$ in norm.
The resulting rank-one operator vanishes on the orthogonal complement
of $\sqrt{C_i}$. Hence \eqref{weightedprojection} with $X=C_i$
and passage to the limit $k\downarrow0$ give the weighted Poincar\'e
inequality with constant $C\sqrt h$. On the other hand,
at $k=k_1(C_i)\le1$ the Birman--Schwinger operator has norm one. Thus
\[
 1+O(\sqrt h)=G_k(r_0)\int C_i
 =(1-2\gamma\log k+O(\gamma))(1+O(\sqrt h)).
\]
Hence all errors in \eqref{core} and the weighted Poincar\'e constant
are at most $C\sigma^{1/4}\le\delta$ for small $c_0$.

\step{Step 5. Estimating the remainder}
We retain precisely the centers $x_i$ with $d_0(x_i)\le20B_*r$.
There is at least one such center by Step 4 applied near $\mathcal K$.
For any omitted center $y$, \eqref{empty} with $t:=4r$ gives
$\mathcal I(Z\ind_{B(y,4r)})\le3/2$. Thus no other center lies within
$3r$ of $y$, since otherwise this disk would contain two disjoint cores
of combined normalized integral at least $7/4$.

We put $R:=Z-\sum_i C_i$, summing over the retained centers. Then
$R\le e^{-2/\gamma}$ almost everywhere within distance $r$ of any
retained center and throughout $\{d_0\le(10B_*+2)r\}$. Indeed, in both
regions $d_0\le30B_*r$, so almost every point where $Z\ge e^{-2/\gamma}$
lies within $e^{-b_*/\gamma}$ of a chosen center by Step 4. In the
first region this center is retained by the separation just proved,
and in the second by the triangle inequality.

Each disk of radius $r$ has $R$-integral at most $C\gamma$, by
\eqref{empty} and H\"older's inequality if its center has distance
greater than $5B_*r$ from $\mathcal K$, and by the pointwise bound
otherwise, since $r^2e^{-2/\gamma}\le\gamma$. Thus
\[
 G_{1/r}*R\le G_1*R+C\gamma(1+\log r).
\]
Indeed, the kernel increment up to distance $r$ is at most
$(2\pi)^{-1}\log r$, and farther away we cover by disks of radius $r$
and use exponential decay. Off $\mathcal K$ we have
$G_1*R\le G_1*Z<1-\sigma$. On $\mathcal K$ the pointwise bound within
distance $r$ gives $G_1*R\le e^{-2/\gamma}+C\gamma$. 
Since $\sigma$ is fixed and $\gamma\log r\le\gamma^{4/5}$, we have
$G_{1/r}*R\le1-\sqrt\gamma$ for small $\gamma$. Schur's test
with weight $\sqrt R$ now gives \eqref{diff}.
\end{proof}


\section{A local estimate for the removal of cores}\label{sec:matrix}
We now estimate the loss in the eigenvalue sum when we remove the cores
in a disk and slightly enlarge what is left. For $k_1(Z)=1$ we have,
simultaneously for all $n$,
\begin{equation}\label{positivecost}
 \mathcal S_n(Z)-\mathcal S_n(Y)
 \le\int_0^1\big(N_Z(k)-N_Y(k)\big)_+\,d(k^{2\gamma}) .
\end{equation}
Indeed, $N_Z(k)=0$ for $k\ge1$ and truncation at $n$ cannot increase
a positive difference of counts. In Proposition~\ref{saving} we compare
the right side of \eqref{positivecost}, plus twice the cost of the
enlargement, with the sum of the individual contributions of the
removed cores.

\step{Assumptions on the cores and the remainder}
For $0<\gamma\le\gamma_0$ we take $r>1$ with
\begin{equation}\label{deletionparameters}
 L:=\tfrac1{100}\log r,\qquad
 L\ge100\log(1/\gamma),\qquad \gamma L^7\le1 .
\end{equation}
Let $0\le Z\in L^{\gamma+1}(\R^2)$ with $k_1(Z)=1$. As in
Proposition~\ref{loc}, we take a finite nonempty set of centers $x_i$
at pairwise distances at least $c>0$ and put
\[
 C_i:=Z\ind_{B(x_i,e^{-b_*/\gamma})} .
\]
We take $\gamma_0$ small in terms of $b_*,c$ so that these disks are
disjoint. We assume that the remainder $Z-\sum_i C_i$ satisfies
\eqref{diff} at radius $r$ and that, for some $0\le\alpha\le1/4$
and every $i$, we have
\begin{equation}\label{corespectral}
 \left|\frac{\int C_i}{4\pi\gamma}-1\right|\le\alpha,\quad
 \gamma|\log k_1(C_i)|\le\alpha,\quad
 \inf_{a\in\mathbb C}\int C_i|u-a|^2\le\alpha\int|\nabla u|^2
 \quad(u\in H^1(\R^2)).
\end{equation}
We put
\[
 p_i:=k_1(C_i),\quad \sigma_i:=\log p_i,\quad
 D_{ij}:=|x_i-x_j|,\quad D_i:=\min_{j\ne i}D_{ij},\quad
 v_i:=p_i\min(D_i,r),
\]
with $\min\varnothing=\infty$. We always compute $D_i$ using all
the centers. Since $p_i\le k_1(Z)=1$, we have
$0\le1-p_i^{2\gamma}\le1-e^{-2\alpha}\le2\alpha$.

\step{The two contributions to the gain}
We consider the interaction matrix \eqref{interactionmatrix} for the
centers $x_i$ and the inverse lengths $p_i$ of the cores. For each
fixed configuration we have, as $k\downarrow0$,
\[
 M(k)=-(\log k)\,\mathbf 1\mathbf 1^t+A+o(1),\qquad
 A_{ii}:=\sigma_i,\qquad A_{ij}:=\log(c_B/D_{ij})\quad(i\ne j),
\]
where $\mathbf 1$ is the vector with all entries equal to one and
$c_B:=2e^{-\gamma_E}$.
By monotonicity, $M(k)\le A$ on $\mathbf 1^\perp$ for all $k>0$.
We will obtain a gain from the negative directions of this restricted
form for small $k$ and from the excess of the positive trace in
Section~\ref{sec:interaction} for larger $k$.

We fix a center $x_{i_0}$ and write
$J(u):=\{i:|x_i-x_{i_0}|\le u\}$, or $J_{i_0}(u)$ to specify the center.
We use subscripts on matrices for principal submatrices.
We denote by $D(u)$ the number of eigenvalues below $-e^{-.02L}$
of the quadratic form of $A_{J(u)}$ restricted to vectors of sum zero.
For radii $R$ we put
\[
 F_R:=D(4R)+\frac{\gamma}{L^4}\sum_{i\in J(4R)}e^{-2v_i} .
\]
The following proposition is the main result of this section.

\begin{proposition}[Local removal of cores]\label{saving}
Let $x_{i_0}$ be any center and let $1\le R'<R\le e^L$ with
$d':=\log(R/R')\ge40$. There are $t\in[1,2]$ and
$Y'\in L^{\gamma+1}(\R^2)$ such that, with
\[
 I:=J(tR),\qquad Y:=Z-\sum_{i\in I} C_i,
\]
we have $Y'\ge Y$, $\D(Y',Y)\le Ce^{-L/2}$ and
\begin{equation}\label{localremoval}
\begin{aligned}
 &\int_0^1\big(N_Z(k)-N_{Y'}(k)\big)_+\,d(k^{2\gamma})+2\D(Y',Y)\\
 &\quad\le\sum_{i\in I}p_i^{2\gamma}-cF_{R'}
      +C(L/d')\ind_{\{d'<.90L\}}
      +C\big(\alpha+\sqrt{\gamma L^7}\big)(1+F_R).
\end{aligned}
\end{equation}
The constants $c,C$ are independent of the center and the radii.
\end{proposition}

In \eqref{localremoval} the gain involves $F_{R'}$ on the smaller
disk and the error involves $F_R$ on the larger disk. When
$d'\ge .90L$, the term involving $L/d'$ disappears. We will
use this fact in the last step of the iteration in Section~\ref{sec:separation}.

\subsection{The contribution of nearest neighbors}
We estimate the two terms in $F_R$ using the counts below and above
$k_0:=e^{-25L}$, respectively. For each negative direction that
allows us to lower the bound on $N_Z(k)-N_{Y'}(k)$ by one throughout
$(0,k_0)$, we gain $k_0^{2\gamma}\ge1/2$ after integration.
Above $k_0$ we want to use \eqref{damp}. To ensure that $U$ in
\eqref{matrixrange} is not too large, we replace $\sigma_i$ by
$\bar s_i:=\max(\sigma_i,-20L)$ in $M(k)$. By the fixed separation
of the centers we can then take $U=30L$. We denote the resulting
matrix by $\bar M(k)$ and put
\[
 \bar H_I(z):=\tr\big(\bar M_I(e^z)_+\big)
                  -\sum_{i\in I}(\bar s_i-z)_+ .
\]

\begin{lemma}[Nearest neighbors and the positive trace]\label{neighbor}
For $1\le u\le 2e^L$ we have
\begin{equation}\label{pairs}
 \sum_{i\in J(u/2)}e^{-2v_i}
 \le C\left(1+L^3\int_{\log k_0}^\infty
                         e^{2\gamma z}\bar H_{J(u)}(z)\,dz\right).
\end{equation}
\end{lemma}
\begin{proof}
We first give an estimate for a single pair, which we will use again
in Section~\ref{sec:separation}. For a symmetric $2\times2$ matrix with
diagonal entries $s_i-z,s_j-z$ and off-diagonal entry at least $h>0$,
we put $\Delta:=|s_i-s_j|$. By the quadratic formula the excess of the
positive trace over $(s_i-z)_++(s_j-z)_+$ is at least
\[
 \big(H_*-\dist(z,[\min(s_i,s_j),\max(s_i,s_j)])\big)_+,\qquad
 H_*:=\tfrac12(\sqrt{\Delta^2+4h^2}-\Delta).
\]
Thus on an interval of length $b$ starting at $s_i$ in either direction
the integral of the excess is at least $cH_*\min(b,H_*)$. If we integrate
towards $s_j$, continuing past it if necessary, the lower bound is
$cH_*\min(b,\Delta+H_*)$.

By packing, at most $C$ indices in $J(u/2)$ have $D_i>u/2$.
Those with $v_i>10L$ contribute at most $Ce^{2L}e^{-20L}$ to
the sum in \eqref{pairs}. For each remaining $i$ we choose a nearest
neighbor $x_j$. Then $j\in J(u)$, $v_i=p_iD_i$ and
\[
 0\le e^{\bar s_i}D_i-v_i\le e^{-20L}D_i\le e^{-19L}.
\]
We use the second bound with $s_i=\bar s_i$, $s_j=\bar s_j$ and
$b=(1+v_i)^{-1}$, choosing either direction at a tie. On this interval
$z\ge\log k_0$, $e^{2\gamma z}\ge1/2$ and $e^zD_i\le v_i+C$, so
$K_0(e^zD_i)\ge h:=c\sqrt b\,e^{-v_i}$. The weighted integral for
this pair is therefore bounded below by
\[
 cH_*\min(b,\Delta+H_*)=ch^2\min\{1,b/(\Delta+H_*)\}
 \ge c'L^{-3}e^{-2v_i},
\]
since $\Delta+H_*\le CL$ and $b\ge c/L$.

At most six points can have the same nearest neighbor, since the
angles between the corresponding rays are at least $\pi/3$. Thus we
can divide the pairs into a bounded number of groups of disjoint
pairs. In each group we test on the positive spectral subspaces of
the pairs and the positive diagonal directions of the unpaired
indices. By the variational principle the sum of the excesses in
this group is at most $\bar H_{J(u)}(z)$. This proves \eqref{pairs}.
\end{proof}

\step{Two error bounds}
For every $1\le R\le e^L$ and every $I\subset J(2R)$ we claim that
\begin{align}
 \tr\bar M_I(k_0)_-&\le CL(1+F_R),\label{negtrace}\\
 \#\{i\in I:\sigma_i<-3L\}&\le C(1+F_R).\label{badnumber}
\end{align}
Both bounds are immediate for $|I|\le1$. Otherwise $k_0D_{ij}\le4e^{-24L}$
for distinct indices in $I$. Thus \eqref{circlebound} and the expansion
of $K_0$ at zero give
\[
 \bar M_I(k_0)\ge\diag(\bar s_i+\log D_i-C)_{i\in I}
              \ge\diag(\log v_i-C)_{i\in I}.
\]
The first bound gives $\bar M_I(k_0)\ge-CL\,\mathrm{Id}$ by the
fixed separation. By the second, the number of negative eigenvalues
is at most $\#\{i\in I:v_i\le e^C\}\le C'\sum_{i\in I}e^{-2v_i}$.
Thus the eigenvalues in $[-2e^{-.02L},0)$ contribute at most $CF_R$
to the trace of the negative part, since $e^{-.02L}\le\gamma/L^4$.
On vectors of sum zero the expansion at zero gives
$\bar M_I(k_0)\ge A_I-Ce^{-40L}\mathrm{Id}$ since $|I|\le Ce^{2L}$.
Thus at most $1+D(4R)$ eigenvalues lie below $-2e^{-.02L}$, which
proves \eqref{negtrace}.

To prove \eqref{badnumber} we group the indices with $\sigma_i<-3L$
into disjoint pairs, leaving at most one unpaired. For each such
pair the diagonal entries of $\bar M_I(k_0)$ are at most $22L$ and
the off-diagonal entry is at least $24L-C$. Testing its negative part
on $(e_i-e_j)/\sqrt2$ therefore gives at least $L$ per pair, and
\eqref{badnumber} follows from \eqref{negtrace}.

\subsection{Reduction to the interaction matrix}
In this and the next section $J$ denotes a set of indices. We call $J$
\emph{local} if the centers $x_i$, $i\in J$, lie in a disk of radius
$e^{2L}$. Then $|J|\le Ce^{4L}\le e^{5L}$ by packing.

For a local set $J$ we will compare the decrease in the Birman--Schwinger
count caused by imposing one condition on each $C_i$, $i\in J$, with
the decrease in $\nn M(k)$ caused by deleting those rows and columns.

\step{The interaction matrix for complex $k$}
For $k=e^z$, $z=x+\ii y$ with $|y|\le c_0$ small, we put
$\Psi_a:=\sum_i a_i K_0(k|\cdot-x_i|)$. We have
\begin{equation}\label{imidentity}
 -a^*(\im M(k))a=(2\pi)^{-1}\im(k^2)\|\Psi_a\|_2^2 .
\end{equation}
Indeed, we apply the resolvent identity to $G_k-G_{\bar k}$ at
$x_i-x_j$. On the diagonal the singularities cancel, leaving the
imaginary part $-\arg k$ of the regular part of $K_0$.

For $|k|\le4$, testing $(-\Delta+k^2)\Psi_a=2\pi\sum_i a_i\delta_{x_i}$
on translates of a fixed smooth function equal to one at the origin
and supported on disjoint disks gives $\|\Psi_a\|_2\ge c\|a\|$.
Thus for $k_0\le e^x\le1$ and $0<y\le c_0$ we obtain from
\eqref{imidentity}, first dividing by $y$ and then letting $y\downarrow0$,
\begin{equation}\label{matrixim}
 -y^{-1}\im M(e^{x+\ii y})\ge c e^{-61L}\mathrm{Id},\qquad
 -\frac{d}{dx}M(e^x)\ge c e^{-61L}\mathrm{Id}.
\end{equation}

\step{One scalar per disk}
For each core $C_i$, we denote by $\zeta_i$ the top eigenvector of $\sqrt{C_i}\,(-\Delta+p_i^2)^{-1}\sqrt{C_i}$,
normalized by $\int\sqrt{C_i}\zeta_i=\sqrt{4\pi\gamma}$.
We write the test function for $C_i$ as $f_i:=a_i\zeta_i+w_i$, where
$\int\sqrt{C_i}w_i=0$. Thus $\int\sqrt{C_i}f_i=\sqrt{4\pi\gamma}\,a_i$.
We write $a:=(a_i)_i$ and $w:=(w_i)_i$.

\begin{lemma}[Approximation by the interaction matrix]\label{pointlem}
For any collection of at most $e^{5L}$ disks and $0<k\le4$, the
quadratic form of the Birman--Schwinger operator for the sum of the
corresponding cores, minus the identity, evaluated on $(f_i)_i$, is
\begin{equation}\label{point}
 2\gamma a^* M(k)a
 -\sum_i\langle w_i,\big(I-\sqrt{C_i}\,(-\Delta+p_i^2)^{-1}\sqrt{C_i}\big)w_i\rangle
 +O(e^{-c/\gamma})(\|a\|^2+\|w\|^2).
\end{equation}
The same approximation holds for the collection of all the cores if $e^{-27L}\le k\le4$.
The estimates extend into a fixed small sector, with $|k|$ in the
specified ranges. For real $k$ in these ranges the upper estimate on the subspace
$\sum_i a_i=0$ holds also with $A$ in place of $M(k)$.
\end{lemma}
\begin{proof}
By \eqref{corespectral} and \eqref{weightedprojection}, the
Birman--Schwinger form for $C_i$ is bounded by $\alpha\|f\|_2^2$
when $\int\sqrt{C_i}f=0$, uniformly in $k>0$. At $k=p_i$ the
Birman--Schwinger operator dominates the projection onto $\zeta_i$.
Thus the projection of $\zeta_i/\|\zeta_i\|_2$ onto the orthogonal
complement of $\sqrt{C_i}$ has norm at most $\sqrt\alpha$. Hence
$(1-\alpha)\|\zeta_i\|_2^2\le4\pi\gamma/\int C_i\le(1-\alpha)^{-1}$.

On each diagonal block we subtract the kernel at $p_i$, leaving
$(2\pi)^{-1}\log(p_i/k)+O(e^{-b_*/\gamma})$ by the expansion at zero.
The subtracted form minus the identity annihilates $\zeta_i$. On
different disks we replace the kernel by its value at the centers.
The normalization gives the factor $4\pi\gamma/(2\pi)=2\gamma$
in front of $M(k)$. By the fixed separation the kernel errors for
$i\ne j$ are bounded by $Ce^{-b_*/\gamma}(1+|k|D_{ij})e^{-|k|D_{ij}/2}$.
The row sums of the last two factors are at most $Ce^{5L}$ in the
first case and $C|k|^{-2}\le Ce^{54L}$ in the second, by packing.
Together with $\int C_i\le C\gamma$ and $L\le\gamma^{-1/7}$, these
bounds give the error in \eqref{point}. The argument holds in a fixed
small sector about the positive axis with $|k|$ in the indicated ranges.
Indeed, the expansion of $K_0$ at zero in Section~\ref{sec:interaction}
holds in this sector, with $|tK_1(t)|\le C$ for $0<|t|\le1$ and
$|K_0(t)|+|K_1(t)|\le C e^{-\re t}/\sqrt{|t|}$ for $|t|\ge1$.
The last assertion follows by monotonicity as proved above.
\end{proof}

\begin{lemma}[Cost of imposing $\int\sqrt{C_i}f_i=0$]\label{dropcount}
For a local index set $J$, we denote by $\xi_J(k)$ the decrease in the
number of eigenvalues greater than one of
$\sqrt Z\,(-\Delta+k^2)^{-1}\sqrt Z$ when its form is restricted by
$\int\sqrt{C_i}f_i=0$ for $i\in J$, that is, $a_i=0$ for $i\in J$.
We put $Y:=Z-\sum_J C_i$. There is a single $Y'\ge Y$
with $\D(Y',Y)\le Ce^{-c/\gamma}$ for which
\begin{equation}\label{countrestriction}
 \big(N_Z(k)-N_{Y'}(k)\big)_+\le\xi_J(k)\qquad(0<k\le1).
\end{equation}
Moreover, $0\le\xi_J(k)\le |J|$ for every $k>0$.
\end{lemma}
\begin{proof}
For $J=\varnothing$ we can take $Y'=Z$ and $\xi_J=0$. Otherwise
interlacing gives $0\le\xi_J\le|J|$. For $i\in J$ we have
$f_i=w_i$ and $\int\sqrt{C_i}w_i=0$. We denote by $f$ the test function for
$Y$ and set $\psi:=(-\Delta+k^2)^{-1}(\sqrt Y f)$. We choose pairwise disjoint disks of the same small fixed radius
about the centers $x_i$ with $i\in J$, so that $Y\le e^{-2/\gamma}$ on each disk.
We fix $i\in J$ and denote this disk about $x_i$ by $B$. On the smaller
disk supporting $C_i$ we have
\[
 \osc_{B(x_i,e^{-b_*/\gamma})}\psi
 \le Ce^{-1/\gamma}\|f\|_{L^2(B)}+Ce^{-b_*/\gamma}\|\psi\|_{L^2(B)} .
\]
Indeed, for $(-\Delta+k^2)^{-1}(\ind_B\sqrt Y f)$ we use square integrability of the
logarithm after subtracting a constant from the kernel. For
$(-\Delta+k^2)^{-1}(\ind_{B^c}\sqrt Y f)$ we apply \eqref{far} on $B$.
In $\langle\sqrt{C_i}w_i,\psi\rangle$ we may subtract $\psi(x_i)$
from $\psi$. Completing squares in the $w_i$ using \eqref{point}
therefore gives \eqref{rule} with $\theta,U\le e^{-c/\gamma}$ on
these disks and zero elsewhere. Their combined cost in $\D$ is at
most $Ce^{-c'/\gamma}$ by \eqref{BS} and $Y\le e^{-2/\gamma}$ there,
since $|J|\le e^{5L}$ and $L\le\gamma^{-1/7}$. By Lemma~\ref{increase}
we may take
$Y':=Y/(1-\theta)+U$, with the same $\theta,U$ for all $0<k\le1$.
Thus $N_Z(k)-\xi_J(k)\le N_{Y'}(k)$. This gives
\eqref{countrestriction} since $\xi_J(k)\ge0$.
\end{proof}

\subsection{Deleting rows and columns of the interaction matrix}
We first compare the effect of imposing the conditions on the cores
with that of deleting the corresponding rows and columns. After
integration we will obtain an error independent of the number of
cores outside $J$.

\begin{lemma}[Integrated comparison after a deletion]\label{matrixcount}
We have $\max_i p_i\ge c$ for a constant $c>0$ depending
only on the fixed separation of the centers. For every local index set
$J$ and every interval $I\subset[k_0,1]$,
\begin{equation}\label{compare}
 \int_I\xi_J\,d(k^{2\gamma})=
 \int_I(\nn M-\nn M_{J^c})\,d(k^{2\gamma})+O(e^{-c/\gamma}).
\end{equation}
Put $M_d:=M_J\oplus M_{J^c}$. If $\|M(k)-M_d(k)\|\le\vartheta$
for $|k|\in I$, $0\le\arg k\le c_0$, then
\begin{equation}\label{cross}
 \left|\int_I(\nn M-\nn M_d)\,d(k^{2\gamma})\right|
 \le C\gamma |J|e^{CL}\sqrt\vartheta .
\end{equation}
\end{lemma}
\begin{proof}
In the form for $Z$, we take the Schur complement to eliminate
all $w_i$ and the test function for the remainder, and divide by $2\gamma$.
The resulting matrix $S$ satisfies $S=M+O(e^{-c/\gamma})$
in norm on a fixed neighborhood of the rectangle
$\log k_0\le x\le0$, $0\le y\le c_0$.
Indeed, the norm of the block of the remainder before subtracting the identity
is at most $1-\sqrt\gamma$ by domination at $\re k$
and \eqref{diff}, since $\re k\ge e^{-100L}$ throughout this neighborhood.
For the mixed blocks we split the plane into unit squares. The row and
column sums of the Hilbert--Schmidt norms of the blocks coupling
the cores to these squares are bounded by
$Ce^{CL}(e^{-1/\gamma}+e^{-ce^{73L}})\le Ce^{-c'/\gamma}$.
Indeed, within distance $r/2$ of a center, \eqref{diff} and
$\|K_0(k|\cdot|)\|_2\le C/|k|$ bound each such norm by
$C\sqrt\gamma\,e^{-1/\gamma}/|k|$. By packing there are at most
$Cr^2$ such squares for each center and at most $Cr^2$ such centers
for each square. Beyond this distance
we sum the exponential decay using $|k|r\ge e^{73L}$ and
$\int_{B(x,1)}Z\le C$, which follows by testing $-\Delta-Z\ge-1$
on translates of a fixed cutoff equal to one on the unit disk.
Thus by \eqref{point} and the
bound $\alpha\le1/4$ on the Birman--Schwinger form on each $w_i$,
the eliminated block has inverse of norm at most $C/\sqrt\gamma$.
Its couplings to the scalars are bounded by $Ce^{-c/\gamma}$,
proving the approximation of $S$. Since the change of variables
$f_i=a_i\zeta_i+w_i$ is independent of $k$, all the blocks are
holomorphic in $z$ and hence so is their Schur complement.

For real $k$ the eliminated block is strictly negative. Imposing
$a_i=0$ for $i\in J$ replaces $S$ by $S_{J^c}$. Thus
$\xi_J=\nn S-\nn S_{J^c}$. At $k=1$ the largest eigenvalue of $S$
is zero since $k_1(Z)=1$. The off-diagonal row sums of $M(1)$
are bounded by packing. Thus $0\le\max_i\log p_i+C$, proving
the first assertion.

\step{Deleting one index}
We can delete the indices in $J$ one at a time. Let $A$ stand for
$S,M,M_d$ or any of their principal submatrices. For $0<y\le c_0$ we have
$-\im A\ge h\,\mathrm{Id}$ with $h:=cy e^{-61L}$ by \eqref{matrixim},
since $\im(S-M)=O(ye^{-c/\gamma})$ by reflection and Cauchy's estimate.
For an index $i$ of $A$ we put $g_A:=(A^{-1})_{ii}$. Then
\[
 \im g_A\ge h\|A^{-1}e_i\|^2,\qquad
 \im g_A\ge h\|(A^*)^{-1}e_i\|^2
\]
by writing the difference of the two inverses in either order. Thus
we can take $\log g_A$ with imaginary part in $(0,\pi)$. On the real
axis $1/g_A$ is the scalar Schur complement of $A_{i^c}$ in $A$, so
\[
 \nn A-\nn A_{i^c}=1-\pi^{-1}\arg g_A
\]
almost everywhere, with the argument taken as a limit from above.
Indeed, the count decreases by one precisely when $1/g_A>0$.

For two such matrices with $\|A-B\|\le\vartheta$ the resolvent identity
and the preceding bounds give
\[
 |g_A-g_B|\le\vartheta\|(A^*)^{-1}e_i\|\|B^{-1}e_i\|
 \le(\vartheta/h)\sqrt{|g_A|\,|g_B|}.
\]
Writing $\log g_A-\log g_B=u+\ii v$, we have $|v|<\pi$ and hence
\[
 c(u^4+v^4)\le 2(\cosh u-\cos v)
 =\frac{|g_A-g_B|^2}{|g_A|\,|g_B|}\le(\vartheta/h)^2 .
\]
Thus $|\log g_A-\log g_B|\le C\sqrt{\vartheta/h}$.

We integrate $e^{2\gamma z}(\log g_A-\log g_B)$ over $\log I$ and
shift to height $c_0/2$. The singularities on the real axis are at
most logarithmic, $y^{-1/2}$ is integrable on the vertical sides and
$|\log I|\le25L$. Taking imaginary parts and multiplying by $2\gamma/\pi$
therefore bounds the difference of the two integrated decreases by
$C\gamma e^{CL}\sqrt\vartheta$. We sum over the successive deletions
in $J$. Taking $A=S,B=M$ gives \eqref{compare}, since $|J|\le e^{5L}$.
Taking $A=M,B=M_d$ gives \eqref{cross}, since $M$ and $M_d$ agree on $J^c$.
\end{proof}

\begin{lemma}[Removing one disk]\label{single}
For a fixed index $i$ we put $s:=\sigma_i$ and $v:=p_iD_i$.
Suppose that $s\ge-20L$ and $v\ge4$. Then
\begin{equation}\label{strip}
 k_0^{2\gamma}+\int_{k_0}^1(\nn M-\nn M_{i^c})\,d(k^{2\gamma})
 \le p_i^{2\gamma}+C\gamma(1+v)e^{-2v}.
\end{equation}
For $v=\infty$ the error is understood to be zero. The bound holds
after deleting any other rows and the corresponding columns of $M$
if we keep the original distance $D_i$. For $s\ge-20L$ and $v<4$ the same inequality holds with
error $C\gamma L$.
\end{lemma}
\begin{proof}
For $v<4$ we use the fact that the left side is at most one and that
$1-p_i^{2\gamma}\le40\gamma L$. If only $i$ remains, the left side
equals $p_i^{2\gamma}$. We may therefore assume that $v\ge4$ and
at least one other index remains.

We put $N:=M_{i^c}$ and denote by $b$ column $i$ of $M$ with its
diagonal entry removed. We compare the scalar Schur complement with
the diagonal entry $s-z$ by considering
\[
 f(z):=\log(s-z-b^tN^{-1}b)-\log(s-z).
\]
For $0<y\le c_0$ we take both logarithms with imaginary parts in
$(-\pi,0)$. As in the proof of Lemma~\ref{matrixcount}, we have
almost everywhere on the real axis
\[
 \pi^{-1}\im f=\nn M-\nn N-\ind_{\{x<s\}} .
\]
Since $k_0\le p_i\le1$, the integral of this expression against
$d(e^{2\gamma x})$ on $[\log k_0,0]$ equals the left side of
\eqref{strip} minus $p_i^{2\gamma}$.

\step{A bound away from the real axis}
We put $\delta:=.01/(1+v)$ and claim that
\[
 |f(z)|\le Cy^{-2} e^{-2(\re k)D_i}\qquad
 (x\ge s-\delta,\ 0<y\le c_0).
\]
For any vector $u$, the function
$\Psi_u:=\sum_{j\ne i}u_j K_0(k|\cdot-x_j|)$ solves
$(-\Delta+k^2)\Psi_u=0$ on $B(x_i,D_i)$. By the circle identity
in the proof of Lemma~\ref{distant} and Cauchy--Schwarz,
\[
 \|\Psi_u\|_2^2\ge
 2\pi|\Psi_u(x_i)|^2\int_{D_i-1/|k|}^{D_i}|I_0(k\rho)|^2\rho\,d\rho
 \ge c|\Psi_u(x_i)|^2|k|^{-2}e^{2(\re k)D_i}.
\]
Here $|k|D_i\ge3$ and $|I_0(t)|\ge c e^{\re t}/\sqrt{|t|}$ for $|t|\ge1$
in a small sector by the standard asymptotics and positivity on the real axis.
Thus
\[
 |b^tu|=|\Psi_u(x_i)|\le C|k|e^{-(\re k)D_i}\|\Psi_u\|_2 .
\]
For $u:=N^{-1}b$, \eqref{imidentity} gives
$cy|k|^2\|\Psi_u\|_2^2\le |b^t\bar u|$. We apply the preceding bound
to $\bar u$ and use $\|\Psi_{\bar u}\|_2=\|\Psi_u\|_2$ by Fourier
transformation. Applying the same bound to $u$ then gives
$|b^tN^{-1}b|\le Cy^{-1}e^{-2(\re k)D_i}$.

The two numbers whose logarithms we take have imaginary parts at most
$-cy$. Indeed, for the Schur complement we apply \eqref{imidentity}
to the vector $(1,-u)$, with $i$ listed first. Testing the equation for
$K_0(k|\cdot-x_i|)-\Psi_u$ with a smooth function supported on
$B(x_i,1/(3|k|))$ and equal to one at $x_i$ gives an $L^2$ norm
of at least $c/|k|$ by scaling. Integrating the derivative of the
logarithm along the segment joining the two numbers proves the claim.

\step{Integration}
By interlacing the boundary value of $\im f$ is nonpositive to the
left of $s$ and nonnegative to the right. Thus for an upper bound
we may integrate on $[s-\delta,\infty)$ with the extra factor
\[
 W(z):=(1+(z-s)/\delta)^2 .
\]
Indeed, $0\le W\le1$ on $[s-\delta,s]$ and $W\ge1$ on $[s,\infty)$.

We shift the integral of $e^{2\gamma z}W(z)f(z)$ to height $c_0\delta/2$.
The double zero of $W$ cancels $y^{-2}$ on the left vertical segment,
and the right segment contributes zero in the limit since
$N=-z\,\mathrm{Id}+O(1)$ and $b$ decays faster than exponentially.
On the shifted line $(\re k)D_i=v e^{t-\delta}\cos(c_0\delta/2)
\ge v-C+cvt$ for $t=x-s+\delta\ge0$. Thus the two integrals together
are bounded in absolute value by
\[
 C e^{-2v}\delta^{-2}\Big(\delta+\int_0^\infty(1+t/\delta)^2
                  e^{-cvt}\,dt\Big)\le C\delta^{-1}e^{-2v}.
\]
Taking imaginary parts and multiplying by $2\gamma/\pi$ gives \eqref{strip}.
\end{proof}

\subsection{The cost of removing the cores in a disk}
\begin{proof}[Proof of Proposition~\ref{saving}]
\step{Comparison on both sides of the cutoff}
For each $1\le t\le2$ we take $I$ and $Y$ as in the statement and put
\[
 h:=\sqrt\gamma\,L^{-3/2},\qquad
 I_-:=J((t-h)R),\qquad S_0:=I\setminus I_-,\qquad q:=D(4R').
\]
We choose the width $h$ to balance two errors after integration.
By \eqref{deletionparameters} we have $e^{-L}\le h\le L^{-5}$.
We claim that a single $Y'\ge Y$ with $\D(Y',Y)\le Ce^{-L/2}$ gives
\begin{equation}\label{jointcounts}
\begin{aligned}
 &\big(N_Z(k)-N_{Y'}(k)\big)_+\\
 &\quad\le\begin{cases}
 |I|-q+C(L/d')\ind_{\{d'<.90L\}} & (0<k<k_0),\\
 \xi_{S_0}(k)+n_+(M_{I_-}(k)+e^{-120L}\mathrm{Id})
 +CL/h & (k_0\le k\le1).
 \end{cases}
\end{aligned}
\end{equation}
For $k<k_0$, we restrict the scalars in $I$ to the $q$-dimensional
subspace of vectors of sum zero supported on $J(4R')$ corresponding to
the eigenvalues counted by $D(4R')$. For $k\ge k_0$, we first set
$a_i=0$ on $S_0$, decreasing the unrestricted count by $\xi_{S_0}(k)$.
We then restrict the scalars in $I_-$ to the nonpositive spectral
subspace of $M_{I_-}(k)+e^{-120L}\mathrm{Id}$. In both cases
\eqref{point} and \eqref{corespectral} bound the form for the cores
in $I$, including the terms in $w_i$, by
\[
 -\gamma\eta\|a\|^2-\tfrac12\|w\|^2
\]
with $\eta:=e^{-.02L}$ for $k<k_0$ and $\eta:=e^{-120L}$ for $k\ge k_0$.
Here we used $A$ in place of $M(k)$ below $k_0$. Although some
scalars remain free, we can complete the squares in $w_i$ exactly
as in the proof of Lemma~\ref{dropcount} with $J:=I$. We denote
the resulting functions in \eqref{rule} by $\theta_{\rm loc}$ and
$U_{\rm loc}$, the same in both ranges of $k$.

To estimate the mixed term between the coefficients $a_i$ and the test function for $Y$, we put $g:=\sum_I a_i\sqrt{C_i}\zeta_i$,
$\psi:=(-\Delta+k^2)^{-1}(\sqrt Y f)$, where $f$ is the test function
for $Y$, and $B:=B(0,(t-h/2)R)$ in coordinates centered at the
chosen point. We have $\|g\|_1\le C\sqrt{\gamma |I|}\|a\|$.
Also $Y\le e^{-2/\gamma}$ on $B$ by \eqref{diff}. Indeed,
$2R\le r$ and the core disks with indices outside $I$ do not meet
$B$, since $e^{-b_*/\gamma}< hR/8$. We write
\[
 \psi_{\rm near}:=(-\Delta+k^2)^{-1}(\ind_B\sqrt Y f),\qquad
 \psi_{\rm far}:=\psi-\psi_{\rm near}.
\]
Subtracting $(2\pi)^{-1}K_0(kR)$ from the kernel gives
$\osc_B\psi_{\rm near}\le CRe^{-1/\gamma}\|f\|_{L^2(B)}$.
For $k\ge k_0$ even $\|\psi_{\rm near}\|_\infty$ is bounded by
$e^{-c/\gamma}\|f\|_{L^2(B)}$ since $\|G_k\|_2\le C/k_0$.
Below $k_0$ only the oscillation is needed since $\int g=0$.

For $k<k_0$ and $d'\ge .90L$, $\supp g\subset B(0,5R')$ and
\eqref{far} yields
\[
 |\langle g,\psi\rangle|
 \le \|g\|_1\left(e^{-c/\gamma}\|f\|_{L^2(B)}
                  +Ce^{-.5L}R^{-1}\|\psi\|_{L^2(B)}\right).
\]
Here we may replace $|I|$ in the bound on $\|g\|_1$ by
$|J(4R')|\le Ce^{.2L}$.

In all other cases we set the angular Fourier coefficients of
$\psi_{\rm far}$ of orders $|j|\le m$ equal to zero, with
$m:=\lceil C_{\rm ang}L/d'\rceil$ below $k_0$ and
$m:=\lceil C_{\rm ang}L/h\rceil$ at and above $k_0$.
This imposes at most $2m+1$ linear conditions, since each regular
coefficient is a multiple of $I_{|j|}(k\rho)$ as a function of the
radius $\rho$, by the radial equation.
We obtain the same estimate for $|\langle g,\psi\rangle|$ with
$e^{-200L}$ in place of $e^{-.5L}$. Indeed on some circle with
radius in $[(t-3h/4)R,(t-h/2)R]$ the nonconstant Fourier
coefficients have $\ell^2$ norm at most
\[
 Ch^{-1/2}\big(R^{-1}\|\psi\|_{L^2(B)}+\osc_B\psi_{\rm near}\big)
\]
as we see by integrating the sum of their squared moduli with
respect to $\rho\,d\rho$ over this interval. The ratio of any radius in $\supp g$ to that circle's
radius is at most $6e^{-d'}$ below $k_0$ and $1-c h$ above it.
The power series of $I_{|j|}$ shows that
$\rho^{-|j|}I_{|j|}(k\rho)$ is increasing. Thus each coefficient decays
inwards by at least the radius ratio to the power $|j|$. Summing
by Cauchy--Schwarz introduces another factor at most $Ch^{-1/2}$
from the geometric series. Since $h^{-1}\le e^L$, increasing
the absolute constant $C_{\rm ang}$ gives the asserted bound.

In both ranges, completing squares in the scalars against
$-\gamma\eta\|a\|^2$ allows us to take in \eqref{rule}
\[
 \theta:=\theta_{\rm loc}+e^{-c/\gamma}\ind_B,\qquad
 U:=U_{\rm loc}+e^{-.6L}R^{-2}\ind_B .
\]
Indeed, the additional coefficient of $R^{-2}\|\psi\|_{L^2(B)}^2$
is at most $C|J(4R')|e^{-.98L}$ in the case without angular
conditions and $C|I|e^{-280L}$ otherwise, with $|I|\le Ce^{2L}$.
By Lemma~\ref{increase} we obtain a common enlargement $Y'$ with
$\D(Y',Y)\le Ce^{-c/\gamma}+C\gamma^{-1}e^{-.6L}\le Ce^{-L/2}$.
Indeed, $Y\le e^{-2/\gamma}$ on $B$ and $|B|\le CR^2$, so convexity
and \eqref{BS} bound the contribution of the added function by
$C\gamma^{-1}e^{-.6(\gamma+1)L}R^{-2\gamma}$. The remaining terms
are bounded as in Lemma~\ref{dropcount}.
The positive subspace after restriction projects injectively into the
space of test functions for $Y$. Counting the linear conditions gives \eqref{jointcounts}, since
both upper bounds are nonnegative by $q\le |I|$.

\step{Integration}
By \eqref{matrixim} each eigenvalue of $M_{I_-}(e^x)$ spends
at most $Ce^{-59L}$ in $[-e^{-120L},0]$ for $x\in[\log k_0,0]$.
As $|I_-|\le Ce^{2L}$, the shift in \eqref{jointcounts} costs at
most $C\gamma e^{-57L}$ after integration. The angular conditions
above $k_0$ cost at most $C\gamma L^2/h$, since
$1-k_0^{2\gamma}\le50\gamma L$. The cost of the enlargement satisfies
the same bound since $e^{-L/2}\le\gamma^{50}$. Below $k_0$ we gain
$qk_0^{2\gamma}$ up to the displayed error in \eqref{jointcounts}.
We distribute the term $|I|k_0^{2\gamma}$ among the two counts above
$k_0$, adding $k_0^{2\gamma}$ for each index in $S_0$ and in $I_-$.

\step{The annulus}
We apply \eqref{compare} to $S_0$ and remove its points one at a time
in the matrix count. For $\sigma_i<-20L$ or $D_i>R$ the trivial bound
one exceeds $p_i^{2\gamma}$ by at most $2\alpha$. There are at most
$C(1+F_R)$ such indices by \eqref{badnumber} and packing.
For the other indices we use Lemma~\ref{single}, with $D_i$ computed
before any deletion. The errors for $p_iD_i>10L$ sum to at most
$C\gamma Le^{-18L}$ by packing. For $p_iD_i\le10L$ the error is at
most $C\gamma L e^{-2p_iD_i}$, including the case $p_iD_i<4$.
Here $p_iD_i=v_i$ since $D_i\le R\le r$.
For each $i$, the set of $t\in[1,2]$ for which $i\in S_0$ is
contained in an interval of length $h$. Indeed, we have
\[
 i\in S_0\quad\Longleftrightarrow\quad
 \frac{|x_i-x_{i_0}|}{R}\le t<\frac{|x_i-x_{i_0}|}{R}+h .
\]
Thus, integrating the error for these indices with respect to $t$
over $[1,2]$, we obtain the bound
\[
 C\gamma hL\sum_{i\in J(2R)}e^{-2v_i}\le ChL^5 F_R .
\]
This explains the choice of $h$, for which
$\gamma L^2/h=hL^5=\sqrt{\gamma L^7}$.

\step{The interior of the disk}
We have $\nn M_{I_-}\le\nn\bar M_{I_-}$. We apply \eqref{damp} to
$\bar M_{I_-}$ with $a=\log k_0$ and $U=30L$. Since
$a\le\min_i\bar s_i$, $24\gamma U\le720/L^6\le1$ and
$(t-h)R\ge8R'$, we obtain
\[
 \begin{aligned}
 &|I_-|k_0^{2\gamma}+\int_{k_0}^1\nn M_{I_-}(k)\,d(k^{2\gamma})\\
 &\quad\le\sum_{i\in I_-}e^{2\gamma\bar s_i}
    +2\gamma k_0^{2\gamma}\tr\big(\bar M_{I_-}(k_0)_-\big)
    -\frac{c\gamma}{L}\int_{\log k_0}^\infty
                 e^{2\gamma z}\bar H_{I_-}(z)\,dz\\
 &\quad\le\sum_{i\in I_-}p_i^{2\gamma}
    -\frac{c'\gamma}{L^4}\sum_{i\in J(4R')} e^{-2v_i}
    +C(\alpha+\gamma L)(1+F_R).
 \end{aligned}
\]
Indeed, raising $\sigma_i$ to $\bar s_i$ costs at most $2\alpha$
per index with $\sigma_i<-20L$. We used \eqref{badnumber} and
\eqref{negtrace} to bound this cost and the trace of the negative part,
and \eqref{pairs} with $u=(t-h)R$ to estimate the integral from below.

Together with $qk_0^{2\gamma}\ge D(4R')/2$ this gives a gain of at
least $cF_{R'}$. Since $[1,2]$ has length one, we can choose $t$ so
that the error on the annulus does not exceed its integral over
$[1,2]$. Using $\gamma L\le\sqrt{\gamma L^7}$, we obtain
\eqref{localremoval}.
\end{proof}

\section{Choosing the cores to remove}\label{sec:separation}

In estimating the cost of removal we now obtain a saving for each
core with a close neighbor, up to a small allowance per core.

\begin{proposition}[Removal of cores]\label{incompat}
There are positive constants $M,C_0,c_0,\alpha_0,\gamma_0$ such that
the following holds for $0<\gamma\le\gamma_0$ and
\[
 H\ge M\log(1/\gamma),\qquad L\ge C_0 H^2,\qquad
 \gamma L^7\le c_0,\qquad 0\le\alpha\le\alpha_0 .
\]
Let $Z$ and its cores satisfy the assumptions of
Section~\ref{sec:matrix}, in particular \eqref{corespectral} and
\eqref{diff} at radius $r:=e^{100L}$. We put $v_i:=p_i\min(D_i,r)$,
where $D_i$ is computed using all the centers.
There are a nonempty index set $I$ and a function
$Y\in L^{\gamma+1}(\R^2)$ with $Y\ge Z-\sum_{i\in I}C_i$ such that
\begin{equation}\label{cheapdeletion}
 \begin{aligned}
 &\int_0^1\big(N_Z(k)-N_Y(k)\big)_+\,d(k^{2\gamma})
       +2\D\Big(Y,Z-\sum_{i\in I}C_i\Big)\\
 &\qquad <\sum_{i\in I}\big(p_i^{2\gamma}+e^{-3H}-\gamma^2 e^{-6v_i}\big).
 \end{aligned}
\end{equation}
\end{proposition}

\subsection{Consequences of the failure of the removal estimate}
For the rest of this section we suppose that \eqref{cheapdeletion}
fails for the given $Z$. Thus the reverse, nonstrict inequality holds
for every admissible choice of indices and enlargement.
For a nonempty local set $J$ we use the enlargement in
Lemma~\ref{dropcount}. Integrating \eqref{countrestriction} and
using the cost bound in that lemma gives
\begin{equation}\label{drop}
 \sum_{i\in J}\big(p_i^{2\gamma}+e^{-3H}-\gamma^2 e^{-6v_i}\big)
 \le\int_0^1\xi_J(k)\,d(k^{2\gamma})+Ce^{-c/\gamma}.
\end{equation}

\step{An inequality for two radii}
For any center $x_{i_0}$ we put $Q_R:=F_R+e^{-3H}|J(4R)|$.
For $1\le R'<R\le e^L$ with $d':=\log(R/R')\ge40$ we claim that
\begin{equation}\label{iteration}
 Q_{R'}\le C(L/d')\ind_{\{d'<.90L\}}+\vartheta(1+Q_R),
 \qquad \vartheta:=C\big(\alpha+\sqrt{\gamma L^7}\big).
\end{equation}
Indeed, we compare the reverse of \eqref{cheapdeletion} with \eqref{localremoval} for
$I=J(tR)$ and the enlargement in Proposition~\ref{saving}.
Since $J(4R')\subset I\subset J(4R)$ and $F_R\le Q_R$, it suffices
to observe that
\[
 \gamma^2\sum_{i\in I}e^{-6v_i}
 \le\gamma L^4 F_R\le\sqrt{\gamma L^7}\,Q_R .
\]

\begin{lemma}[Two local bounds]\label{direction}
Suppose that \eqref{cheapdeletion} fails and put $S:=L/1000$.
Then for every center $x_{i_0}$ we have
\begin{align}
 A[v]&\ge-e^{-20S}\|v\|^2
 \quad\text{for all vectors of sum zero supported in }J(e^S),\label{static}\\
 |J(e^S)|&\le e^{3H}.\label{hlocal}
\end{align}
\end{lemma}
\begin{proof}
We put $R_0:=e^{.94L}$ and $R_{j+1}:=R_j\exp(40+.01L\,2^{-j})$
for $0\le j<n_*:=\lceil10^{-4}L\rceil$. All radii are below $e^L$,
so $Q_{R_{n_*}}\le e^{10L}$ since $Q_R\le3|J(4R)|\le Ce^{2L}$ by packing.
We take $\alpha_0,c_0$ small enough that $\vartheta\le e^{-10^5}$,
so $\vartheta^{n_*}e^{10L}\le1$.
Since $L/\log(R_{j+1}/R_j)\le100\cdot 2^j$, iteration of \eqref{iteration} gives
\[
 Q_{R_0}\le C\sum_{j\ge0}(2\vartheta)^j+\vartheta^{n_*}e^{10L}\le C'
\]
uniformly in $\vartheta$. As $\log(R_0/e^S)\ge.90L$, one more step
gives $Q_{e^S}\le\vartheta(1+C')<1/2$ after decreasing $\alpha_0,c_0$
if necessary. Thus $D(4e^S)=0$ and $|J(4e^S)|\le e^{3H}$, as required
since $.02L=20S$.
\end{proof}

\subsection{Deleting the disks above a threshold}
For $I\subset J(e^S)$ let $H_I$ be the excess of the positive trace
from Section~\ref{sec:interaction} for the matrix $M_I$. We put
\[
 I_a:=\{i\in I:\sigma_i\ge a\},\qquad
 G(a):=\int_a^\infty e^{2\gamma z}H_I(z)\,dz .
\]
We assume $-2S\le a\le0$, $I_a\ne\varnothing$ and $e^aD_{ij}\ge e^H$
for $i\in I$, $j\notin I$. For every $0<U\le30L$ satisfying
\eqref{matrixrange} for all distinct $i,j\in I$ we claim that
\begin{equation}\label{thresholdineq}
 -G'(a)\ge\frac{G(a)}{24U}+\frac{e^{-3H}}{4\gamma}.
\end{equation}

In \eqref{drop} we bound $\xi_{I_a}$ by $|I_a|$ up to $e^a$ and by
$\xi_I$ above $e^a$ since $I_a\subset I$. For $e^a\le|k|\le1$ in the
sector of Lemma~\ref{matrixcount}, exponential decay and packing bound
the row and column sums of the mixed blocks of $M$ between $I$ and
$I^c$ by $C|k|^{-2}\exp(-ce^H)$. Since $|k|^{-2}\le e^{4S}$,
$L\le\gamma^{-1/7}\le e^{H/2}$ and $|I|\le e^{3H}$, using
\eqref{compare} and \eqref{cross} gives
\[
 \sum_{i\in I_a}\big(p_i^{2\gamma}+e^{-3H}-\gamma^2 e^{-6v_i}\big)
 \le |I_a|e^{2\gamma a}+\int_{e^a}^\infty \nn M_I(k)\,d(k^{2\gamma})
       +Ce^{-20H}.
\]
Replacing $M_I$ by its diagonal makes the first two terms on the right
equal to $\sum_{i\in I_a}p_i^{2\gamma}$. Since $24\gamma U\le720/L^6\le1$,
we have $1/U-2\gamma\ge1/(12U)$. Thus by \eqref{damp} and continuity
of $H_I$ we obtain
\[
 -G'(a)=e^{2\gamma a}H_I(a)\ge
 \frac{G(a)}{12U}+\frac1{2\gamma}\sum_{i\in I_a}
       (e^{-3H}-\gamma^2e^{-6v_i})-\frac C\gamma e^{-20H}.
\]

For $i\in I_a$ with $v_i\ge H$, we have $\gamma^2e^{-6v_i}\le e^{-3H}/4$.
For $i\in I_a$ with $v_i<H$, we have $p_i r\ge e^{100L-2S}>H$.
Thus $v_i=p_iD_i$ and a nearest neighbor $x_j$ has $j\in I$ since
$e^aD_{ij}\le p_iD_i<H$.
By \eqref{static} on $e_i-e_j$,
$\sigma_i+\sigma_j\ge2\log(c_B/D_{ij})-2e^{-20S}\ge-CS$,
so $|\sigma_i-\sigma_j|\le CS$ as both are nonpositive.

On $[\sigma_i,\sigma_i+.1]$ we have
$K_0(e^zD_{ij})\ge h:=c e^{-3v_i/2}$. We use the bound valid in
either direction in the proof of Lemma~\ref{neighbor} with $s_i:=\sigma_i$, $s_j:=\sigma_j$
and $b:=.1$. We integrate to the right of $\sigma_i$, since the
interval towards $\sigma_j$ could extend below $a$. As $H_*\ge ch^2/S$
and $e^{2\gamma z}\ge c$ on this interval, the weighted integral
of the excess for this pair is at least $ch^4/S^2$. Summing over groups of
disjoint pairs as in Lemma~\ref{neighbor} gives
\[
 \frac\gamma2\sum_{i\in I_a:v_i<H}e^{-6v_i}
 \le C\gamma S^2G(a)\le G(a)/(24U)
\]
by $\gamma L^7\le c_0$. This proves \eqref{thresholdineq} since
$I_a\ne\varnothing$ and $Ce^{-20H}\le e^{-3H}/8$.

\subsection{Separation on the scale of each well}
For distinct indices $i,j\in J(e^S)$, testing \eqref{static} on $e_i-e_j$ bounds
$p_ip_jD_{ij}^2$ from below.
To control $p_iD_{ij}$ even if $p_j$ is much larger than $p_i$, we
replace $e_j$ by a vector of sum one supported near $x_j$.

\begin{lemma}[Preliminary separation]\label{presep}
If \eqref{cheapdeletion} fails, every index $i$ satisfies
\begin{equation}\label{rough}
 D_i\le e^{.8S}/4\quad\Longrightarrow\quad
 \logp(1/(p_iD_i))\le500H+C .
\end{equation}
\end{lemma}
\begin{proof}
For each center $x_j$ and $0<t\le e^{.8S}$ we construct a real vector
$w$ supported on $J_j(2t)$ with
\begin{equation}\label{testvector}
 \sum_l w_l=1,\qquad \|w\|_1\le e^{14H},\qquad A[w]\le-\log t+400H .
\end{equation}
For $t\le e^{50H}$ we take $w:=e_j$. We put $B:=e^{100H}$ and proceed
by induction from radius $t/B^2$ to $t$ for $t>e^{50H}$.

If $t/B<D_{jl}<t$ for some $l$, we take vectors $u,u'$ at radius
$t/B^2$ about $x_j,x_l$, respectively, and put $w:=(u+u')/2$.
Their supports lie in $J_j(2t)$ and all distances between the two
supports differ from $D_{jl}$ by at most $4t/B^2$. By the sum and
norm bounds in \eqref{testvector},
\[
 u^\top A u'=\log(c_B/D_{jl})+O(e^{28H}/B)\le-\log t+100H+C .
\]
Since $A[u],A[u']\le-\log t+600H$, we get $A[w]\le-\log t+350H+C$.

Otherwise we put $I:=J_j(t/B)$ and $a:=50H-\log t$. If $\sigma_l<a$
for some $l\in I$ we take $w:=e_l$. If not, $I_a=I$ and
$e^aD_{il}\ge e^{50H}(1-1/B)$ for $i\in I$, $l\notin I$.
Since $\sigma_l\ge a\ge-.8S$ on $I$ and the centers have a fixed
minimum separation, \eqref{matrixrange} holds on $I$ with $U=30L$.
All diagonal entries of $M_I(e^a)$ are nonnegative, so by
\eqref{thresholdineq},
\[
 \tr(M_I(e^a)_-)=H_I(a)=-e^{-2\gamma a}G'(a)\ge e^{-3H}/(4\gamma).
\]
We take a real unit eigenvector $u$ of $M_I(e^a)$ with eigenvalue at most
$-e^{-3H}/(4\gamma|I|)$, choosing its sign so that $q:=\sum_l u_l\ge0$.
Since $e^aD_{il}\le2e^{-50H}$
for $i,l\in I$, the expansion of $K_0$ at zero and \eqref{hlocal} give
\[
 A[u]-a q^2=M_I(e^a)[u]+O(|I|H e^{-100H})\le-e^{-8H}.
\]
We put $w:=(u+e^{-12H}e_j)/(q+e^{-12H})$. Since
$|A_{il}|+|a|\le CS$ for $i,l\in I$, we have
\[
 A[u+e^{-12H}e_j]-a(q+e^{-12H})^2
 \le-e^{-8H}+CS e^{-12H}\sqrt{|I|}<0
\]
by \eqref{hlocal} and $S\le e^{H/2}$. Hence $A[w]\le a$ and
$\|w\|_1\le e^{12H}\sqrt{|I|}+1\le e^{14H}$, proving \eqref{testvector}.

For $D_i\le e^{.8S}/4$ we take $x_j$ nearest to $x_i$ and $t:=D_i/B$.
The vector $e_i-w$ has sum zero and is supported on $J_i(e^S)$.
Since $e_i^\top Aw=\log(c_B/D_i)+O(e^{14H}/B)$, \eqref{static} gives
\[
 -e^{-20S}(1+e^{14H})^2\le A[e_i-w]
 \le \sigma_i-\log(D_i/B)+400H-2\log(c_B/D_i)+C ,
\]
which proves \eqref{rough}.
\end{proof}

\begin{proof}[Conclusion of the proof of Proposition~\ref{incompat}]
We center $J(u)$ at $x_i$ with maximal $p_i$ and put $R:=e^{.6S}$,
$h:=e^{-.12S}$. By Lemma~\ref{direction} the set of $t\in[1,2]$ for
which the closed annulus of radii $(t-h)R,tR$ contains a center has
measure at most $he^{3H}<1$. We fix $t$ outside this set and put $I:=J(tR)$.

For $-.30S\le a\le-.10S$ we have $i\in I_a$ by Lemma~\ref{matrixcount}
and $e^aD_{jl}\ge e^ahR\ge e^H$ for $j\in I$, $l\notin I$. All distances
within $I$ are at most $4R\le e^{.8S}/4$. For distinct $j,l\in I$,
Lemma~\ref{presep} therefore gives
$\log(1+C_*/(p_jD_{jl}))\le500H+C$. Thus we may take $U=600H\le30L$
in \eqref{thresholdineq}, also when $I$ consists of a single index.

By packing $H_I(z)$ vanishes above a fixed value of $z$, and for
$z\ge-.30S$ we have $H_I(z)\le\sum_{j,l\in I,\,j\ne l}K_0(e^zD_{jl})\le CS|I|^2$.
Thus $G(-.30S)\le CS^2|I|^2\le e^{10H}$. Integrating \eqref{thresholdineq}
with factor $e^{a/(24U)}$ gives
\[
 \frac{6Ue^{-3H}}{\gamma}\big(e^{S/(120U)}-1\big)
 \le G(-.30S)\le e^{10H}
\]
since $G(-.10S)\ge0$. For large $C_0$, $L\ge C_0H^2$
implies $S/(120U)\ge15H$, a contradiction.
\end{proof}


\section{An estimate for the well deficit}\label{sec:applications}

We now pass from the removal of cores of an approximate optimizer to
an inequality for arbitrary functions.
For $0\le V\in L^{\gamma+1}(\R^2)$ and $s\ge0$ we put
\[
 \mathcal W_s(V):=\sup\sum_i t_i^{2\gamma},
\]
where the supremum is over finite collections of wells $Y_i$ as in
\eqref{well}, including the empty collection, with $\sum_iY_i\le V$
and $Y_iY_j=0$ almost everywhere for $i\ne j$. We require in addition that
\[
\max(t_i,t_j)\,\dist(\supp Y_i,\supp Y_j)
\ge s\qquad(i\ne j).
\]
Thus $\mathcal W_0$ imposes no separation condition. For $s>0$ the
distance between the supports must be at least $s$ times the shorter
of the two lengths $1/t_i$ and $1/t_j$.

For each such collection we have
\[
 \mathcal I(V)-\sum_i t_i^{2\gamma}
 =\D\Big(V,\sum_iY_i\Big)+\sum_i\big(\mathcal I(Y_i)-t_i^{2\gamma}\big).
\]
Both terms on the right are nonnegative by the definition of $\D$
and the one-particle inequality. Thus the well deficit
$\mathcal I(V)-\mathcal W_s(V)$ is the infimum of their sum.

\begin{proposition}[The well deficit]\label{locatel}
There is a constant $b_0>0$ such that for every $0<b\le b_0$ and
$0<\nu\le1/4$ there are $c,\gamma_0>0$ such that, for $0<\gamma\le\gamma_0$,
$s\ge0$ and $0\le R\le X\in L^{\gamma+1}(\R^2)$,
\begin{equation}\label{locate}
 \mathcal I(X)-\mathcal S_\infty(X)
 +\tfrac14\D(X,R)+e^{-c\gamma^{-1/14}}\mathcal I(R)
 \ge\gamma^3e^{-48s}\big(\mathcal I(R)-\mathcal W_s(R)\big).
\end{equation}
\end{proposition}

In the proof of Proposition~\ref{locateprop} we prescribe a large
separation $s$. In the proof of Proposition~\ref{extend} we take
$s=0$. In both cases the coefficient $1/4$ allows us to retain part
of the cost of passing from $R$ to $X$.

When we insert a core into a collection of wells, we may have to
decrease it slightly. The following lemma controls the resulting
change in the lowest eigenvalue uniformly as $\gamma\downarrow0$.

\begin{lemma}[Stability of the lowest eigenvalue]\label{loweststability}
Let $\gamma>0$ and $0\le X,Y\in L^{\gamma+1}(\R^2)$. Suppose that
$\mathcal I(X)\le C_0 k_1(X)^{2\gamma}$ for some constant $C_0\ge1$.
Then
\begin{equation}\label{polechange}
 \left|k_1(Y)^{2\gamma/(\gamma+1)}-k_1(X)^{2\gamma/(\gamma+1)}\right|
 \le 8\log(2C_0)\,\mathcal I(|X-Y|)^{1/(\gamma+1)} .
\end{equation}
\end{lemma}

\begin{proof}
We put $\alpha:=2\gamma/(\gamma+1)$, $A:=k_1(X)^\alpha$ and
$B:=k_1(Y)^\alpha$. For $A=0$ we have $X=0$ and the one-particle
inequality suffices. For $A>0$ we consider
\[
 b_V(k):=\|\sqrt V\,(-\Delta+k^2)^{-1}\sqrt V\|.
\]
As a function of $\log k$, $b_X(k)$ is decreasing and convex,
since we may use nonnegative test functions and
$(r\partial_r)^2K_0(r)=r^2K_0(r)$. It equals one at $k^\alpha=A$
and is at most $1/2$ at $k^\alpha=2C_0 A$ by \eqref{BS}.
Comparison with the chord between these two points, its extension
to the left and monotonicity to the right give
\[
 |b_X(k)-1|\ge
 \frac{\min\{|\log(k^\alpha/A)|,\log(2C_0)\}}{2\log(2C_0)} .
\]
We take $k^\alpha=(A+B)/2$. The numerator is at least
$|1-A/k^\alpha|/2=|B-A|/(4k^\alpha)$ since $k^\alpha/A\ge1/2$.
Since $k$ lies between $k_1(X)$ and $k_1(Y)$, the number one lies
between $b_X(k)$ and $b_Y(k)$. By the linearity observed before
Lemma~\ref{increase} and by \eqref{BS}, we therefore have
\[
 \frac{|B-A|}{8 k^\alpha\log(2C_0)}
 \le |b_X(k)-b_Y(k)|\le b_{|X-Y|}(k)
 \le k^{-\alpha}\mathcal I(|X-Y|)^{1/(\gamma+1)} .
\]
This proves \eqref{polechange}.
\end{proof}

\begin{proof}[Proof of Proposition~\ref{locatel}]
We take $b_0:=b_*/4$ with $b_*$ from Proposition~\ref{loc}.
We fix $0<b\le b_0$, $0<\nu\le1/4$, $s\ge0$ and $n\in\mathbb N$.
All estimates below will be uniform in $s$ and $n$.

\step{Choosing an approximate optimizer}
We would like to subtract $\omega\mathcal W_s(V)$ from the eigenvalue
sum before maximizing the quotient, where $\omega:=\gamma^3e^{-48s}$.
In order to control the change in this term when we vary $V$, we
replace it by
\[
 \Pi(V):=\inf_{0\le W\le V}\{\omega\mathcal W_s(W)+\gamma\D(V,W)\}.
\]
Allowing all $W\ge0$ gives the same infimum since replacing $W$
by $W\wedge V$ can only decrease both terms. The triangle inequality
for $\D$ now gives $|\Pi(V)-\Pi(Y)|\le\gamma\D(V,Y)$.
The separation condition is invariant under dilation, so $\Pi$
scales as $\mathcal I$.

We put
\[
 \Lambda:=\sup_{V\ge0,\,V\ne0}
       \frac{\mathcal S_n(V)-\Pi(V)}{\mathcal I(V)} .
\]
Our aim is to bound $\Lambda$ from above by $1-\omega$ up to an
exponentially small error. Indeed, we can then take $V=X$ and $W=R$
to obtain \eqref{locate} in the limit $n\to\infty$.
For now, since $0\le\Pi\le\omega\mathcal I$, the one-particle
inequality and optimality of its constant give $1-\omega\le\Lambda\le n$.

We apply Ekeland's variational principle \cite{Ekeland} to the
nonnegative functional $F:=\Lambda\mathcal I+\Pi-\mathcal S_n$.
The cone of nonnegative functions is complete for $\D$ by the map
$V\mapsto V^{\gamma+1}$ into $L^1$. Since $|V-W|^{\gamma+1}\le|V^{\gamma+1}-W^{\gamma+1}|$,
\eqref{BS} with $k=1$ gives convergence of the quadratic forms
uniformly on the unit ball of $H^1$. Thus $\mathcal S_n$ is
continuous by the min--max principle.

For $\zeta:=e^{-1/\gamma}$ we choose $V$ with $\mathcal I(V)=1$
and $F(V)<\zeta/2$ by the definition of $\Lambda$ and dilation.
Ekeland's principle gives a $Z$ with $\D(Z,V)\le1/2$ such that
\[
 F(Z)\le F(Y)+\zeta\D(Z,Y)\qquad\text{for all }Y\ge0 .
\]
In particular $\mathcal I(Z)\ge1/2$, so $k_1(Z)>0$ as observed
in the proof of Lemma~\ref{prelim}. By simultaneous dilation of
$Z$ and $Y$ we may assume that $k_1(Z)=1$. Thus
\begin{equation}\label{perturbed}
 \mathcal S_n(Z)-\mathcal S_n(Y)
 \ge \Lambda\big(\mathcal I(Z)-\mathcal I(Y)\big)+\Pi(Z)-\Pi(Y)
      -\zeta\D(Z,Y).
\end{equation}
Taking $Y=0$ and using the definition of $\Lambda$ gives
$\Lambda-\zeta\le\mathcal S_n(Z)/\mathcal I(Z)\le\Lambda+\omega$.
Since $|\mathcal I(Z)-\mathcal I(Y)|\le\D(Z,Y)$, replacing $\Lambda$
in \eqref{perturbed} by this quotient costs at most
$\max\{\omega,\zeta\}\D(Z,Y)$. Thus the Lipschitz bound on $\Pi$
gives \eqref{vp} with $\eps=2\gamma$, since
$\gamma+\zeta+\max\{\omega,\zeta\}\le2\gamma$ for small $\gamma$.
In particular, Lemma~\ref{disklemma} gives
$\Lambda+\gamma+\zeta\le1+C\gamma\log(1/\gamma)\le2$.

\step{Removing cores}
We fix $0<\delta\le\min\{\nu/2,\alpha_0\}$ with $\alpha_0$
from Proposition~\ref{incompat}. With $C_0$ from that proposition we take
\[
 H:=c'\gamma^{-1/14},\qquad L:=C_0H^2,\qquad r:=e^{100L}.
\]
Choosing $c'>0$ small makes $\gamma L^7=C_0^7(c')^{14}$ sufficiently
small. For small $\gamma$ we have $H\ge M\log(1/\gamma)$ and
$\log r\le\gamma^{-1/5}$, as well as $2\gamma\le c_0\delta^4$.
Thus the cores of $Z$ given by
Proposition~\ref{loc} satisfy the hypotheses of Proposition~\ref{incompat}
with $\alpha=\delta$. Moreover, writing $p_i:=k_1(C_i)$, we have
$1/2\le e^{-2\delta}\le p_i^{2\gamma}\le1$ and
$p_i^{2\gamma}\le\mathcal I(C_i)\le1+\delta$.

We take $I,Y$ from Proposition~\ref{incompat} and put
$Z':=Z-\sum_{i\in I} C_i$. Since $Y\ge Z'$, we have
\[
 \mathcal I(Z)-\mathcal I(Y)=\sum_{i\in I}\mathcal I(C_i)-\D(Y,Z'),
 \qquad
 \D(Z,Y)\le\sum_{i\in I}\mathcal I(C_i)+\D(Y,Z').
\]
Thus \eqref{perturbed} and the Lipschitz bound on $\Pi$ give
\begin{equation}\label{bothcosts}
 \begin{aligned}
 &(\Lambda-\zeta)\sum_{i\in I}\mathcal I(C_i)+\Pi(Z)-\Pi(Z')\\
 &\quad\le\mathcal S_n(Z)-\mathcal S_n(Y)+(\Lambda+\gamma+\zeta)\D(Y,Z')\\
 &\quad<\sum_{i\in I}\big(p_i^{2\gamma}+e^{-3H}-\gamma^2e^{-6v_i}\big).
 \end{aligned}
\end{equation}

The strict inequality follows from $\Lambda+\gamma+\zeta\le2$
and \eqref{positivecost}, \eqref{cheapdeletion}.

\step{Inserting cores}
We now estimate how much $\Pi$ decreases when we remove the cores.
The contribution we seek from each removed core is $\omega p_i^{2\gamma}$.
We may have to omit a core, however, if its nearest neighbor is too close. Recalling that $v_i=p_i\min(D_i,r)$, we will
show that
\begin{equation}\label{insertion}
 \Pi(Z)-\Pi(Z')
 \ge \sum_{i\in I}\big(\omega p_i^{2\gamma}
               -\gamma^3 e^{-6v_i}-Ce^{-c/\gamma}\big).
\end{equation}
For $0\le W\le Z$ and $i\in I$ we put
\[
 W_i:=W\ind_{B(x_i,e^{-b_*/\gamma})},\qquad
 l_i:=\mathcal I(C_i)-\mathcal I(W_i).
\]
Suppose first that $l_i\le\gamma^2$. Since $\mathcal I(C_i-W_i)\le l_i$
and $\mathcal I(C_i)\le 3p_i^{2\gamma}$, Lemma~\ref{loweststability} gives
\[
 k_1(W_i)^{2\gamma}\ge p_i^{2\gamma}-Cl_i^{1/(\gamma+1)} .
\]
As $p_i^{2\gamma}\ge e^{-2\delta}$ and $l_i^{1/(\gamma+1)}=o(\gamma)$,
we have $p_i/2\le k_1(W_i)\le p_i$ and
$\mathcal I(W_i)\le1+\delta\le2k_1(W_i)^{2\gamma}$.
H\"older's inequality and \eqref{BS} give
$\int(C_i-W_i)\le C\gamma l_i^{1/(\gamma+1)}$.
Thus $W_i$ is a well by \eqref{core}, since the support and
weighted Poincar\'e conditions follow from $W_i\le C_i$.

We will insert the wells $W_i$ into collections supported outside
\[
 E:=\bigcup_{i\in I} B(x_i,\min(D_i,r)/3).
\]
These disks are disjoint, contain their respective cores and meet
no other core. Thus $Z'\le e^{-2/\gamma}$ on $E$ by \eqref{diff} and
\[
 \D(Z',Z\ind_{E^c})=\mathcal I(Z'\ind_E)
 \le C\gamma^{-1}r^2 e^{-2/\gamma}|I|\le Ce^{-c/\gamma}|I|.
\]
To any collection for $\mathcal W_s(W\ind_{E^c})$ we add those
$W_i$ with $l_i\le\gamma^2$ and $v_i\ge8s$. The distance from
$\supp W_i$ to every other support is at least $\min(D_i,r)/4$.
Multiplying by $k_1(W_i)\ge p_i/2$ gives at least $v_i/8\ge s$.
Thus the resulting collection is admissible for $\mathcal W_s(W)$.

We estimate the loss relative to $\omega p_i^{2\gamma}$ for each $i$.
If $l_i>\gamma^2$, this loss is at most $\omega\le\gamma l_i$.
If $v_i<8s$, it is at most $\omega\le\gamma^3e^{-6v_i}$. For an
inserted well we have
\[
 \omega\big(p_i^{2\gamma}-k_1(W_i)^{2\gamma}\big)
 \le C\omega l_i^{1/(\gamma+1)}\le\gamma l_i+Ce^{-c/\gamma},
\]
since $l^{1/(\gamma+1)}\le 2l+2^{-1/\gamma}$.
The terms $\gamma l_i$ are accounted for by the second term in the
definition of $\Pi$, since
\[
 \D(Z,W)\ge\D(Z\ind_{E^c},W\ind_{E^c})+\sum_{i\in I}l_i .
\]
Taking the supremum over collections outside $E$, we therefore obtain
\[
 \omega\mathcal W_s(W)+\gamma\D(Z,W)\ge\Pi(Z\ind_{E^c})
  +\sum_{i\in I}\big(\omega p_i^{2\gamma}
                         -\gamma^3e^{-6v_i}-Ce^{-c/\gamma}\big).
\]
We take the infimum over $W$ and use the Lipschitz bound to pass
from $\Pi(Z\ind_{E^c})$ to $\Pi(Z')$. This proves \eqref{insertion}.

\step{The bound on the supremum}
The loss $\gamma^3e^{-6v_i}$ in \eqref{insertion} is smaller
than the gain $\gamma^2e^{-6v_i}$ in \eqref{bothcosts}. Combining
the two bounds and using $\Lambda>\zeta$ and
$\mathcal I(C_i)\ge p_i^{2\gamma}$, we obtain
\[
 (\Lambda+\omega-1)\sum_{i\in I}p_i^{2\gamma}
 <\big(e^{-3H}+\zeta+Ce^{-c/\gamma}\big)|I|\le 2e^{-3H}|I|.
\]
Since $I$ is nonempty and $p_i^{2\gamma}\ge1/2$, we have
$\Lambda<1-\omega+4e^{-3H}$. Applying this bound to $X$, letting
$n\to\infty$ and taking $W=R$ in the definition of $\Pi(X)$ gives
\[
 \mathcal S_\infty(X)
 \le(1-\omega+4e^{-3H})\mathcal I(X)
   +\omega\mathcal W_s(R)+\gamma\D(X,R).
\]
We use $\mathcal I(X)=\mathcal I(R)+\D(X,R)$ and, for small $\gamma$,
$\gamma+4e^{-3H}\le1/4$ and $4e^{-3H}\le e^{-H}$ to obtain
\eqref{locate} with $c=c'$.
\end{proof}

Taking $b=b_0$, $\nu=1/4$ and $R=X$ in \eqref{locate}, we obtain
for some absolute constants $c,\gamma_0>0$
\begin{equation}\label{fullsum}
 \mathcal S_\infty(X)\le\big(1+e^{-c\gamma^{-1/14}}\big)\mathcal I(X)
 \qquad(0<\gamma\le\gamma_0,\quad 0\le X\in L^{\gamma+1}(\R^2)).
\end{equation}

\section{Two properties of the well deficit}\label{sec:deficits}

We fix $b>0$, $0<\nu\le1/4$ in \eqref{well} and let $0<\gamma\le1$.
We first improve the separation when $\mathcal I(R)-\mathcal W_s(R)$
is small and then bound $\mathcal I(R)-\mathcal W_0(R)$ from below
when $R$ vanishes on a collection of disks.

\subsection{A first collection of wells}
The following counting lemma will also be useful in Part~\ref{part:spectral}.

\begin{lemma}[Counting centers at different scales]\label{packing}
Let $x_1,\ldots,x_m\in\R^2$ and $t_1,\ldots,t_m>0$ satisfy
$\max(t_i,t_j)|x_i-x_j|\ge1$ for $i\ne j$. For any $x\in\R^2$,
$L\ge1$ and $u>0$, there are at most $CL^2$ indices with
$u\le t_i<2u$ and $t_i|x_i-x|\le L$. Consequently
\begin{equation}\label{weights}
 \sum_{t_i\le u,\,t_i|x_i-x|\le L} t_i^{2\gamma}
       \le C\gamma^{-1}L^2 u^{2\gamma} .
\end{equation}
If a positive measure $\mu$ satisfies
$\mu(B(x_i,L_i/t_i))\ge h t_i^{2\gamma}$, $0<L_i\le L$, $h>0$, then
$\sum_i t_i^{2\gamma}\le C\gamma^{-1}L^2\mu(\R^2)/h$.
\end{lemma}
\begin{proof}
For the indices satisfying $u\le t_i<2u$ and $t_i|x_i-x|\le L$, the disks $B(x_i,1/(4u))$ are disjoint
and contained in $B(x,(L+1)/u)$. Comparison of areas gives the first
bound. We sum this bound over the dyadic ranges below $u$, using
$(1-2^{-2\gamma})^{-1}\le C/\gamma$. For the last assertion we consider
the disks $B(x_i,L_i/t_i)$ in order of decreasing $t_i$, keeping each disk disjoint
from those already kept. We assign each skipped disk with index $j$ to a retained disk with index
$i$ which it meets. Then $t_j\le t_i$ and $t_j|x_j-x_i|\le2L$.
We apply \eqref{weights} at each $x_i$ and use the disjointness of the retained disks.
\end{proof}
We will use the following consequence twice. For $L\ge1$ and $0<\eta\le1$,
the sum of $t_i^{2\gamma}$ over indices $i$ for which some $j\ne i$
satisfies $t_i^{2\gamma}\le\eta t_j^{2\gamma}$ and $t_i|x_i-x_j|\le L$
is at most $C\gamma^{-1}L^2\eta\sum_jt_j^{2\gamma}$. Indeed, we take
$x=x_j$ and $u=\eta^{1/(2\gamma)}t_j$ in \eqref{weights} and sum over $j$.
\begin{proposition}[A first collection of wells]\label{almost}
Let $s\ge1$, $0<\eps\le1$ and $0\le R\in L^{\gamma+1}(\R^2)$ with
\[
 \mathcal I(R)-\mathcal W_s(R)\le\eps^2\mathcal I(R).
\]
Then there is a finite collection of wells $Y_i$ with $\sum_iY_i\le R$
and inverse lengths $t_i:=k_1(Y_i)$ such that
\begin{equation}\label{first}
 \mathcal I(R)-\sum_i t_i^{2\gamma}\le C\eps\mathcal I(R),\qquad
 \mathcal I(Y_i)\le(1+\eps)t_i^{2\gamma}\quad\text{for every }i .
\end{equation}
Moreover, for distinct indices $i,j$ the distances
$l_{ij}:=\dist(\supp Y_i,\supp Y_j)$ satisfy
\begin{equation}\label{pack}
 \begin{aligned}
 \max(t_i,t_j)l_{ij}&\ge s,\\
 \min(t_i,t_j)l_{ij}&\ge s
   &&\text{if }\ \min(t_i,t_j)^{2\gamma}
      \le\gamma\eps\max(t_i,t_j)^{2\gamma}.
 \end{aligned}
\end{equation}
The constant $C$ is independent of $s,\eps$ and $\gamma$.
\end{proposition}

\begin{proof}
We choose a collection for $\mathcal W_s(R)$ with
$\mathcal I(R)-\sum_i t_i^{2\gamma}\le2\eps^2\mathcal I(R)$.
This bounds the sum of the one-particle deficits, so discarding
wells with $\mathcal I(Y_i)>(1+\eps)t_i^{2\gamma}$ costs at most
$2\eps\mathcal I(R)$.

We choose $y_i\in\supp Y_i$ for each remaining index. The first
bound in \eqref{pack} holds by construction, so Lemma~\ref{packing}
applies to $y_i$ with inverse lengths $t_i/s$. If the second bound
fails for $t_i\le t_j$, then $(t_i/s)|y_i-y_j|\le1+4/s\le5$ by
the support condition. We discard these indices $i$. By the consequence
of Lemma~\ref{packing} with $\eta=\gamma\eps$ and $L=5$, this costs
at most $C\eps\sum_jt_j^{2\gamma}$, as claimed.
\end{proof}

\subsection{The profile of the ground state}
We first give an estimate for the one-particle problem which we also
use in Section~\ref{sec:offsum}. Let $0<\gamma\le1$ and
$0\le Y\in L^{\gamma+1}(\R^2)$ with $k_1(Y)=1$. We normalize the
positive ground state $u$ by $L_{\gamma,2}^{(1)}\int Yu^2=1$ and put
$Q:=u^{2/\gamma}$. Then
\begin{equation}\label{youngdef}
 L_{\gamma,2}^{(1)}\int\left|Y^{(\gamma+1)/2}-Q^{(\gamma+1)/2}\right|^2
       +1-\mathcal I(Q)\le\frac{\mathcal I(Y)-1}{\gamma}.
\end{equation}
To see first that $\mathcal I(Q)\le1$, we use $Q^\gamma=u^2$
and apply \eqref{BS} with $X=Q$ and $k=1$. This gives
\[
 \mathcal I(Q)=L_{\gamma,2}^{(1)}\int Qu^2
 \le \mathcal I(Q)^{1/(\gamma+1)}L_{\gamma,2}^{(1)}
       \int(|\nabla u|^2+u^2)=\mathcal I(Q)^{1/(\gamma+1)} ,
\]
where the last equality uses the eigenvalue equation and the normalization of $u$. Thus both
terms on the left of \eqref{youngdef} are nonnegative. For $s,t\ge0$
the arithmetic-geometric mean inequality gives
\[
 \begin{aligned}
 (\gamma+1)st^\gamma
 &\le(1-\gamma)s^{\gamma+1}+2\gamma(st)^{(\gamma+1)/2}\\
 &=s^{\gamma+1}+\gamma t^{\gamma+1}
 -\gamma\big(s^{(\gamma+1)/2}-t^{(\gamma+1)/2}\big)^2.
 \end{aligned}
\]
We take $s=Y$, $t=Q$ and integrate to obtain \eqref{youngdef}.

If $\mathcal I(Y)\le5$, then $\|u\|_\infty\le C$ for small $\gamma$.
Indeed, we apply Cauchy--Schwarz and H\"older's inequality to
$u=(-\Delta+1)^{-1}(Yu)$, using $\int Yu^2\le C\gamma$,
$\|G_1\|_{2+2/\gamma}\le C/\gamma$ and $\|Y\|_{\gamma+1}\le C\gamma$.

\subsection{An improvement for the exterior}
For a finite list of centers $x_i\in\R^2$, inverse lengths $t_i>0$
and $1\le K\le L_i\le T$, we put
\[
 U_i:=B(x_i,K/t_i),\quad V_i:=B(x_i,L_i/t_i),\quad
 V_i^+:=B(x_i,(L_i+1)/t_i),\qquad \Omega:=\bigcup_i V_i .
\]
The disks may overlap arbitrarily. We ask how much of the integral
of $R^{\gamma+1}$ on $\Omega$ can be accounted for by wells below $R$
if $R$ vanishes on the inner disks.

\begin{proposition}[Improved estimate on the exterior]\label{exteriorlemma}
For each $b>0$ there are constants $c,C,\gamma_0>0$ such that
the following holds for $0<\gamma\le\gamma_0$ and $0<\nu\le1/4$.
Let $1\le K\le L_i\le T\le\gamma^{-1/2}$ and let
$0\le R\in L^{\gamma+1}(\R^2)$ satisfy, for every $i$,
\[
 R=0\quad\text{on }U_i,\qquad
 \mathcal I(R\ind_{V_i^+})\le\gamma^3 t_i^{2\gamma}.
\]
Then
\begin{equation}\label{exteriorgain}
 \mathcal I(R)-\mathcal W_0(R)\ge
 \frac{c\gamma}{(1+T)^C}\HH,\qquad
 \HH:=\mathcal I(R\ind_\Omega).
\end{equation}
\end{proposition}

\begin{proof}
\step{Reduction to one well}
It suffices to show that for every well $Y\le R$ we have
\[
 \mathcal I(Y\ind_\Omega)\le
 \frac{C(1+T)^C}{\gamma}\big(\mathcal I(Y)-k_1(Y)^{2\gamma}\big).
\]
Indeed, applying this bound to each well in a collection for
$\mathcal W_0(R)$ gives
\[
 \begin{aligned}
 \HH&\le\mathcal I(R)-\sum_j\mathcal I(Y_j)+\sum_j\mathcal I(Y_j\ind_\Omega)\\
 &\le\frac{C(1+T)^C}{\gamma}
 \left(\mathcal I(R)-\sum_j k_1(Y_j)^{2\gamma}\right).
 \end{aligned}
\]
Taking the supremum of $\sum_j k_1(Y_j)^{2\gamma}$ gives \eqref{exteriorgain}.

We dilate $Y$ and $R$ by $t:=k_1(Y)$ and replace $(x_i,t_i)$ by
$(t x_i,t_i/t)$. This preserves the hypotheses and allows us to
assume that $k_1(Y)=1$. We take $u,Q$ as in \eqref{youngdef}.

\step{Comparison of the ground state on the two disks}
On $U_i$ we have $Y=0$, so \eqref{youngdef} already controls the
integral of $Q^{\gamma+1}$ there. We will compare $Q$ on
$V_i\cap\supp Y$ with its values on $U_i$. Since $Q=u^{2/\gamma}$,
we seek to prove $u(x)/u(y)\le1+C\gamma\log(1+2T)$ for
$x\in V_i\cap\supp Y$ and $y\in U_i$.

We fix such $x$ and $y$. By the hypothesis on $V_i^+$ and \eqref{BS},
\[
 \|Y\ind_{V_i^+}\|_{\gamma+1}
 \le C\gamma\big(\gamma^3t_i^{2\gamma}\big)^{1/(\gamma+1)}
 \le C\gamma^4 t_i^{2\gamma/(\gamma+1)} .
\]
In particular, H\"older's inequality gives
$\int_{V_i^+}Y\le C\gamma^4(1+T)^{2\gamma/(\gamma+1)}\le C\gamma^4$.
Since $\int Y\ge3\pi\gamma$, the disk $V_i^+$ cannot contain
$\supp Y$. This implies $1/t_i\le2e^{-b/\gamma}$, since $\supp Y$
has diameter at most $2e^{-b/\gamma}$ and meets $V_i$.
Thus $|y-v|\le(4T+2)e^{-b/\gamma}$ for $v\in\supp Y$ and
$G_1(y-v)\ge c/\gamma$. Since $\|u\|_\infty\le C$ and
$\int Yu\ge\int Yu^2/\|u\|_\infty\ge c\gamma$, we obtain
$u(y)\ge c$ from $u=G_1*(Yu)$.

By the derivative bound in Section~\ref{sec:interaction},
\[
 2\pi\big(G_1(x-v)-G_1(y-v)\big)
 \le\logp\frac{|y-v|}{|x-v|}
 \le\log(1+2T)+\logp\frac1{t_i|x-v|}.
\]
As a function of $v$, the last term vanishes outside $V_i^+$ and has
$L^{1+1/\gamma}$ norm at most $C\gamma^{-1}t_i^{-2\gamma/(\gamma+1)}$
by the computation in Lemma~\ref{prelim}. We integrate the kernel
difference against $Yu$. Using $\int Y\le C\gamma$, $\|u\|_\infty\le C$
and the preceding bound on $\|Y\ind_{V_i^+}\|_{\gamma+1}$,
we obtain
\[
 u(x)-u(y)\le C\gamma\log(1+2T)+C\gamma^3 .
\]
Since $u(y)\ge c$, we have $u(x)/u(y)\le1+C\gamma\log(1+2T)$.

\step{Allowing for overlaps}
We put $f:=Q^{(\gamma+1)/2}\ind_{\{Y=0\}}$ and denote by $M$ the
uncentered Hardy--Littlewood maximal operator. For $x\in V_i\cap\supp Y$
we raise the preceding bound to the power $(\gamma+1)/\gamma$ and
average over $y\in U_i$. Since $Y=0$ on $U_i$, this gives
\[
 Q(x)^{(\gamma+1)/2}\le\frac{C(1+T)^C}{|U_i|}\int_{U_i}f
 \le C'(1+T)^{C+2}Mf(x),
\]
where we used $U_i\subset V_i$ and $|V_i|/|U_i|=(L_i/K)^2\le T^2$.
This bound holds on $\Omega\cap\supp Y$ independently of the overlaps.
Thus the $L^2$ maximal inequality and \eqref{youngdef} give
\[
 \mathcal I(Q\ind_{\Omega\cap\supp Y})
 \le C(1+T)^C \mathcal I(Q\ind_{\{Y=0\}})
 \le \frac{C(1+T)^C}{\gamma}\big(\mathcal I(Y)-1\big).
\]
Now \eqref{youngdef} and the triangle inequality in $L^2$ give the
desired bound on $\mathcal I(Y\ind_\Omega)$.
\end{proof}


\clearpage
\part{The spectral comparison}\label{part:spectral}

Our goal in this part is to prove Propositions~\ref{spectral}
and~\ref{pure}, which we state in Section~\ref{sec:comparison}
after introducing the necessary notation.

In Part~\ref{part:variation} we were concerned with finding
wells. Here we start with a given collection of wells and
investigate how their interaction affects the eigenvalue sum.

To explain what we are aiming for, let us first consider the
case where $V$ is the sum of finitely many well-separated wells.
If the distances between the wells are very large, we expect
the eigenvalue sum of $V$ to be very close to the sum of the
individual eigenvalue moments. What matters for our purposes
is which of these two quantities is larger and by how much.

In Section~\ref{sec:interaction} we have already studied
this problem in a toy model based on the interaction matrix.
We have seen there that, under a suitable separation condition,
the interaction decreases the eigenvalue sum.

In Proposition~\ref{pure} we show that the same phenomenon
occurs for the wells themselves, provided that $\gamma$ is
sufficiently small and the wells are sufficiently far apart.
Moreover, we give a lower bound on the decrease in the
eigenvalue sum in terms of the lengths of the wells and
the distances between them.

In our application in Part~\ref{part:combine}, however, we
will also encounter the situation where the wells account
for only part of $V$. We then need to take into account both
the contribution of the remainder and its interaction with
the wells. This is the purpose of Proposition~\ref{spectral}.

\step{Outline of the argument}
We have already seen in Section~\ref{sec:matrix} how to
approximate the eigenvalue counting function with the help
of the interaction matrix. The difficulty we face here is
that the wells can be arbitrarily far apart. Consequently,
the interaction can be much smaller than the error in our
approximation. We therefore need to describe the contribution
of each individual well exactly and to estimate the errors
in terms of the interactions themselves.

In Section~\ref{sec:comparison} we state the two propositions.
We also explain how we slightly enlarge the remainder, which
we call the exterior, and estimate the cost of this enlargement.

In Section~\ref{sec:onewell} we divide the negative half-line
into intervals and study the contributions of the individual
wells to the eigenvalue counting function on each interval.
Of particular importance are those wells whose eigenvalue
lies in or near the interval under consideration. We call
these wells active.

In Section~\ref{sec:reduction} we use the Birman--Schwinger
principle to reduce the study of the eigenvalue counting
function on a given interval to that of a quadratic form
involving only the active wells and the exterior. Each active
well contributes just one scalar variable to this form.

In Section~\ref{sec:trace} we rewrite this quadratic form
in such a way that we can treat the interaction between
the active wells and the exterior in much the same way as
the interaction among the active wells themselves.

In Section~\ref{sec:offsum} we return to the interaction
matrix of Section~\ref{sec:interaction}. We show how accurately
its off-diagonal entries and their derivatives describe the
interaction between active wells and estimate the errors
that arise when we sum over all pairs of wells.

Finally, in Section~\ref{sec:sum} we integrate the eigenvalue
counting function to obtain the eigenvalue sum. It is at
this stage that we determine the sign and the size of the
interaction and complete the proof of both propositions.


\section{Spectral comparison for prescribed wells}\label{sec:comparison}

\subsection{Hypotheses for the spectral comparison}
We fix the spacing $0<d\le10^{-3}$ of the intervals in $\log k$ used
in Section~\ref{sec:onewell}. The constants in the comparison may
depend on $d$. For a constant $M\ge2$ we consider the range
\begin{equation}\label{spectralrange}
 M\log(1/\gamma)\le K,\qquad MK\le T\le\gamma^{-1/2},\qquad
 MK\le L_i\le T\quad\text{for every }i .
\end{equation}
We fix a bounded function $V\ge0$ of compact support and a finite list
of pairs $(x_i,t_i)$ with $x_i\in\R^2$ and $t_i>0$.
For radii as in \eqref{spectralrange} we use the disks $U_i,V_i,V_i^+$
and the union $\Omega$ of Section~\ref{sec:deficits}. In particular
$U_i=B(x_i,K/t_i)$ and $V_i=B(x_i,L_i/t_i)$.
We put
\[
 H_i(y):=e^{-1/\gamma}t_i^2e^{-10^5t_i|y-x_i|},\qquad
 W:=V\ind_{\{V>\max_i H_i\}} .
\]
For the empty list we take $W:=V$. Otherwise we assign $(V-W)(y)$ to
an index $i$ for which $H_i(y)$ is maximal, breaking ties measurably.
The assigned parts $\sigma_i$ satisfy $\sigma_i\le H_i$.
We restrict $W$ to the sets of a measurable partition of $\R^2$, obtaining
functions $C_i$ and $D_i$ for each index $i$, and one remaining function $R$.
The $C_i$ are the cores, the $D_i$ are the other parts within the disks
$2U_i=B(x_i,2K/t_i)$ and $R$ is the exterior. We put
\[
 \begin{gathered}
 Y_i:=C_i+\sigma_i,\qquad p_i:=k_1(Y_i),\qquad
 d_i:=\mathcal I(Y_i)-p_i^{2\gamma},\\
 P_{\rm in}:=\sum_i\mathcal I(D_i),\qquad D_*:=\sum_i d_i+P_{\rm in}.
 \end{gathered}
\]
We call $t_i$ the prescribed inverse length and $p_i$ the actual
inverse length of $Y_i$. By the one-particle inequality $d_i\ge0$.
Since the $Y_i$, the $D_i$ and $R$ are restrictions of $V$ to the
sets of a measurable partition, we have
\begin{equation}\label{identity}
 \mathcal I(V)=\sum_i p_i^{2\gamma}+\mathcal I(R)+D_* .
\end{equation}

We impose the following hypotheses with constants independent of $\gamma$.

\begin{enumerate}
\item The core $C_i$ satisfies the mass bound and the weighted
Poincar\'e inequality in \eqref{well}, both with constant $\nu$.
Moreover,
\[
 \begin{gathered}
 \mathcal I(C_i)\le3t_i^{2\gamma},\qquad
 \supp C_i\subseteq\overline{B}(x_i,e^{-\beta/\gamma}/t_i),\\
 \mathcal I\big(C_i\ind_{\{|y-x_i|\ge e^{-3\beta/\gamma}/t_i\}}\big)
 \le\beta^2 t_i^{2\gamma}.
 \end{gathered}
\]
Here $0<\beta<1$ is fixed. We assume
$|\log(p_i/t_i)|\le e^{-K}$. If $t_j\ge t_i$ and $j\ne i$, the
distance from $x_j$ to both $x_i$ and $\supp C_i$ is at least $K/t_j$.

\item For each $j$ we have $\supp D_j\subseteq\overline{2U_j}$ and
$\mathcal I(D_j)\le e^{-K}t_j^{2\gamma}$. On each $U_i$ we require $R=0$
and $D_j=0$ for every $j$ with $t_j<t_i$. On $B(x_i,e^{-2\beta/\gamma}/t_i)$
we require $D_j=0$ whenever $t_j\le\gamma^{-5}t_i$.

\item For each $i$ we assume $\mathcal I(R\ind_{V_i^+})\le t_i^{2\gamma}$.
\end{enumerate}

We put
\[
 \HH:=\mathcal I(R\ind_\Omega),\qquad
 \B:=e^{-20}\sum_{i:L_i<T}t_i^{2\gamma} e^{-2L_i}.
\]
Thus $\HH$ measures the contribution of the exterior on the union of
the disks $V_i$. The sum in $\B$ accounts for those disks whose radii
have been reduced from $T/t_i$ to $L_i/t_i$.

\step{The case of a sum of wells}
For $V=\sum_i C_i$ with $C_i$ wells as in \eqref{well}, we dispense
with the profiles and set $W:=V$, $Y_i:=C_i$, $t_i:=p_i:=k_1(C_i)$
and $\sigma_i:=D_i:=R:=0$. Here $V$ need only be in $L^{\gamma+1}$.
We take $x_i\in\supp C_i$ and for distinct indices $i,j$ require
\begin{equation}\label{puredistance}
 \max(p_i,p_j)\dist(\supp C_i,\supp C_j)
 \ge M\log(1/\gamma)+8\gamma|\log(p_i/p_j)|.
\end{equation}

\subsection{The two kinds of interaction}
We measure the distance between two centers in units of the
longer of the two lengths. For $i\ne j$ we put
\[
 v_{ij}:=\min(p_i,p_j)|x_i-x_j|,\qquad s_{ij}:=|\log(p_i/p_j)|.
\]
We write $L(v):=e^{-v}/\sqrt{1+v}$. For a constant $A>0$ we define
\begin{equation}\label{simplegain}
 \begin{aligned}
 G_*:={}&\sum_{i<j:s_{ij}\le d}
 \frac{\min(p_i,p_j)^{2\gamma} e^{-2v_{ij}}}{1+(1+v_{ij})s_{ij}} 
 +\gamma^{A+1}\sum_i p_i^{2\gamma}\max_{\substack{j\ne i\\p_j\ge p_i}}
 \frac{e^{-2v_{ij}}}{1+(1+v_{ij})s_{ij}} .
 \end{aligned}
\end{equation}
An empty maximum is zero. In the first sum we retain the contribution
of every pair with $s_{ij}\le d$. In particular, when $p_i=p_j$,
the summand is $p_i^{2\gamma}e^{-2v_{ij}}$, as suggested by the
example at the end of Section~\ref{sec:interaction}.

For pairs with $s_{ij}>d$ we need less. For each $i$ it suffices to
retain the largest contribution from a $j$ with $p_j>p_i$ and to
allow for the factor $\gamma^{A+1}$. In the second sum we include
also the pairs with $s_{ij}\le d$ so that we can use the same bound
for all pairs in Section~\ref{sec:selection}.

\begin{proposition}[Spectral comparison]\label{spectral}
For each $0<d\le10^{-3}$, every sufficiently small $\beta>0$
and every sufficiently small $\nu>0$ depending on $d$ and $\beta$,
there are $M\ge2$ and $A,c,C,\gamma_0>0$ with the following property.
Let $0<\gamma\le\gamma_0$ and suppose that \eqref{spectralrange}
and assumptions (i)--(iii) hold. Then there is a function
$X\ge R$ in $L^{\gamma+1}(\R^2)$ such that
\begin{equation}\label{target}
 \begin{aligned}
 \mathcal S_\infty(V)\le{}&
 \sum_i p_i^{2\gamma}+\mathcal S_\infty(X)-2\D(X,R)+D_*/4\\
 &+e^{-cK}\HH+e^{-cT}\mathcal I(R)-c\gamma G_*+C\gamma\B .
 \end{aligned}
\end{equation}
\end{proposition}

The cost of passing from $R$ to $X$ is included in \eqref{target}.
Indeed, since $\D(X,R)=\mathcal I(X)-\mathcal I(R)$, subtracting
\eqref{target} from \eqref{identity} gives precisely the expression
$\big(\mathcal I(X)-\mathcal S_\infty(X)\big)+\D(X,R)$ that occurs
in Proposition~\ref{extend}. We prove the following result at the same time.

\begin{proposition}[Interaction of separated wells]\label{pure}
For fixed $b>0$ and $0<d\le10^{-3}$ we choose $0<\beta<b/4$ sufficiently small and
then $\nu$ as in Proposition~\ref{spectral}. Let $C_i$ be finitely
many wells as in \eqref{well} with $p_i:=k_1(C_i)$ and $x_i\in\supp C_i$.
If $0<\gamma\le\gamma_0$ and \eqref{puredistance} holds for every pair
of distinct indices, then, with the constants of Proposition~\ref{spectral},
\begin{equation}\label{purebound}
 \mathcal S_\infty\Big(\sum_i C_i\Big)\le\sum_i p_i^{2\gamma}-c\gamma G_* .
\end{equation}
Consequently $\mathcal S_\infty(\sum_i C_i)<\sum_i p_i^{2\gamma}$ if there
are at least two wells.
\end{proposition}
In the proof for a sum of wells we take $K:=M\log(1/\gamma)$
and $L_i:=T:=MK$. Then \eqref{spectralrange} holds for small $\gamma$.
Since $\beta<b/4$, the outer part of each core in (i) vanishes.
If $p_j\ge p_i$ and $j\ne i$, then $x_j\in\supp C_j$ and
\eqref{puredistance} give
\[
 \dist(x_j,\supp C_i)\ge (K+8\gamma|\log(p_i/p_j)|)/p_j .
\]
Thus we have the separation required in (i). We will use the
additional term $8\gamma|\log(p_i/p_j)|$ in Section~\ref{sec:offsum}.
All terms involving the exterior vanish. The strict inequality
follows from \eqref{purebound} since the second sum in
\eqref{simplegain} is positive whenever there are at least two wells.

\subsection{The enlargement of the exterior and its cost}
For the empty list we take $X:=R=V$, which gives \eqref{target}
immediately. For a nonempty list we construct $X$ as follows.
In this part we use $Z$ for a function added to the exterior. It is
unrelated to the approximate optimizer of Part~\ref{part:variation}.
For a large fixed constant $C_Z>0$ we put $m'_j:=\int D_j$ and
\[
 Z_j:=C_Z(K/L_j)^2m'_j\ind_{V_j}/|V_j|
       +\ind_{\{L_j<T\}}t_j^2e^{-2(1+d/4)L_j}\ind_{V_j},\qquad Z:=\sum_j Z_j .
\]
Thus we spread a fraction of the integral of $D_j$ over $V_j$ and
add a second term when $L_j<T$. For a small fixed $a_0>0$ we put
\[
 \tau:=e^{-a_0 T},\qquad \theta:=\tau+e^{-a_0 K}\ind_\Omega,\qquad
 \alpha^2:=1+\tau/10,\qquad X:=\frac{\alpha^2 R}{1-\theta}+4Z .
\]
In the application in Section~\ref{sec:selection}, the larger increase
in the coefficient of $R$ occurs precisely where we gain from
\eqref{exteriorgain} and \eqref{locate}.

\begin{lemma}[Cost of enlarging the exterior]\label{enlarge}
Under assumptions (i)--(iii) and \eqref{spectralrange}, for $M$
large enough depending on $d,C_Z$ and $\gamma$ small enough, we have
\begin{equation}\label{paidcost}
 \mathcal S_\infty(4Z)+2\D(X,R)\le
 P_{\rm in}/8+e^{-cK}\HH+e^{-cT}\mathcal I(R)+C\gamma\B .
\end{equation}
\end{lemma}
\begin{proof}
We put
\[
 q_j:=\frac{|V_j|t_j^2}{\int C_j}e^{-2(1+d/4)L_j}\ind_{\{L_j<T\}},
 \qquad f_j:=C_Z(K/L_j)^2D_j+q_jC_j .
\]
As $\int C_j\ge c\gamma$ and $L_j\ge M^2\log(1/\gamma)$, for $dM^2/4\ge2$,
\[
 q_j\le C\gamma^{-1}L_j^2 e^{-2L_j-dL_j/2}\ind_{\{L_j<T\}}
 \le C_d\gamma e^{-2L_j}\ind_{\{L_j<T\}} .
\]
Each $f_j$ vanishes outside $V_j$ and $Z_j=\ind_{V_j}|V_j|^{-1}\int f_j$.
Thus for $g\ge0$ we have $\int Zg\le\int(\sum_j f_j)\mathcal M g$,
where $\mathcal M$ is the uncentered Hardy--Littlewood maximal operator.
By its uniform bound in $L^{1+1/\gamma}$ for $1+1/\gamma\ge2$, duality
and disjointness of the functions $C_j,D_j$, we obtain
\[
 \mathcal I(4Z)\le C\sum_j\mathcal I(f_j)
 \le CM^{-2}P_{\rm in}+C_d\gamma\B .
\]
Here we used $K/L_j\le1/M$ and $\mathcal I(C_j)\le3t_j^{2\gamma}$.

Since $\theta<1/2$ and $\tau^{-\gamma}\le e^{a_0\sqrt\gamma}\le2$,
convexity with weights $1-\tau,\tau$ gives
\[
 X^{\gamma+1}\le (1+C\tau+Ce^{-a_0 K}\ind_\Omega)R^{\gamma+1}
                +2(4Z)^{\gamma+1}.
\]
Thus $\D(X,R)\le Ce^{-a_0 T}\mathcal I(R)+Ce^{-a_0 K}\HH+2\mathcal I(4Z)$.
We use $\mathcal S_\infty(4Z)\le2\mathcal I(4Z)$ by \eqref{fullsum}
and choose $M$ so that $6C/M^2\le1/8$ in order to obtain \eqref{paidcost}.
\end{proof}


\section{Estimates for individual wells and the effect of other scales}\label{sec:onewell}
We integrate $N_V(k)$ on short intervals in $\log k$, with spacing
$0<d\le10^{-3}$ as in Section~\ref{sec:comparison}. On each interval
we keep one scalar variable for each well whose $\log p_i$ is close
to the interval. Wells with smaller inverse lengths contribute negative
quadratic forms. For each well with larger inverse length we allow one
eigenvalue in the count. Removing this dimension gives a negative term accounting
for the interaction of wells of very different scales.

\step{Uniformity in the parameters}
We briefly explain the order in which the constants are chosen.
Having fixed $d$, we choose first $\beta$ and then $\nu$ sufficiently
small. We next choose $C_Z$ sufficiently large, depending only on
$d,\beta,\nu$, as explained in the proof of Lemma~\ref{reduced}.
Finally, we choose $A$ large, $a_0$ small and $M$ large, in this order.
All these choices are independent of $\gamma$.

We put $\delta:=\gamma^A$ for the normalization at the poles and the
gain from the fast wells. The integral bounds in (i) and (iii) of
Section~\ref{sec:comparison} are independent of $\delta$.
For each of the finitely many pairs $c,C>0$ needed below, including
the decay rates proportional to $d$ in Sections~\ref{sec:offsum}
and~\ref{sec:sum}, we take $A\ge2(C+2)$, $a_0\le c/4$ and
$M\ge4(C+A+2)/c$. We also take $M$ large enough for \eqref{paidcost}
and Lemmas~\ref{residual} and~\ref{reduced}.
Since $T\ge K\ge M\log(1/\gamma)$ by \eqref{spectralrange}, this gives
\begin{equation}\label{absorbfree}
 \begin{gathered}
 \gamma^{-C}\sqrt\delta\le\gamma^2,\qquad
 \gamma^{-C}\delta^{-1}e^{-cK}\le e^{-cK/2}\le\gamma^2,\\
 \gamma^{-C}e^{a_0t}e^{-ct}\le e^{-ct/2}\qquad(t=K,T).
 \end{gathered}
\end{equation}

\subsection{Coordinates on one spectral interval}
We fix $\ell\in d\mathbb Z$ and put $\kappa:=e^\ell$. In the coordinates
$y=\kappa x$ we use the same letters for the centers $\kappa x_i$,
the function $\kappa^{-2}V(y/\kappa)$ and its individual parts.
We keep $p_i,t_i$ in the original coordinates and put
\[
 a_i:=p_i/\kappa,\qquad z_i:=\log a_i,\qquad k:=e^z .
\]
Thus $a_i$ is the inverse length of the transformed well. Through
Section~\ref{sec:sum} we use these coordinates on each interval.
The counts $N_V(\kappa e^z)$, $N_X(\kappa e^z)$ and $N_{4Z}(\kappa e^z)$
and the quantities in Proposition~\ref{spectral} refer to the original coordinates.

We say that the $i$th well is
\[
\text{\emph{active} if } |z_i|\le2d,\qquad
\text{\emph{fast} if } z_i>2d,\qquad
\text{and \emph{slow} if } z_i<-2d.
\] 
For the comparison of quadratic forms we take
$z$ real with $|z|\le d$. To evaluate the columns of the interaction
matrices at the poles $z_i$ of the active wells, we use the larger
rectangle $|\re z|,|\im z|\le3d$ for the analytic estimates.

As in Section~\ref{sec:variation}, for real $k>0$ we write
$\|u\|_{(k)}^2:=\int(|\nabla u|^2+k^2|u|^2)$. We identify the measures
\[
 d\mu_i(y):=\frac{Y_i(y)}{\int Y_i}\,dy,\qquad
 d\mu_i^0(y):=\frac{C_i(y)}{\int C_i}\,dy
\]
with their densities. For a single well it is convenient to center
at $x_i$ and use the coordinate $s:=a_i(y-x_i)$. In this coordinate
the densities are
\[
 a_i^{-2}\mu_i(x_i+s/a_i),\qquad a_i^{-2}\mu_i^0(x_i+s/a_i).
\]
Both have bounded $L^{\gamma+1}$ norm. Indeed,
$\int C_i\asymp\gamma$, $a_i^{-2\gamma}\int C_i^{\gamma+1}\le C\gamma$
and $\gamma^{-\gamma/(\gamma+1)}$ is bounded. Here $s\asymp t$ means
$ct\le s\le Ct$. The part of the first
density coming from $\sigma_i$ is bounded by
$e^{-1/(2\gamma)}e^{-10^4|s|}$.

For $q=\gamma+1$ or $q=\gamma/2+1$ we use on unit squares and disks
\begin{equation}\label{sob}
 \|h\|_{2q/(q-1)}^2\le C\gamma^{-1}\|h\|_{H^1}^2 .
\end{equation}
To see this, we extend $h$ to $\R^2$ and apply Hausdorff--Young
and H\"older with $(1+|\xi|^2)^{-1/2}\in L^{2q}$.

Dividing the weighted Poincar\'e inequality for $C_i$ by
$\int C_i\asymp\gamma$ gives
\begin{equation}\label{corepoincare}
 \gamma\inf_{a\in\mathbb C}\int |u-a|^2\,d\mu_i^0
 =\gamma\int\left|u-\int u\,d\mu_i^0\right|^2d\mu_i^0
 \le C\nu\|\nabla u\|_2^2 .
\end{equation}

\subsection{Normalization at the pole}
We choose the normalization to leave a term
of order $-\sqrt\delta(z_i-z)^2$ in the form. It will absorb the
errors in Section~\ref{sec:reduction} when we evaluate the functions
$u_i$ defined below at their respective poles $z_i$.

For an active or slow well we substitute $f:=h\sqrt{Y_i}/\int Y_i$
in the Birman--Schwinger form of Section~\ref{sec:variation}.
Multiplying by $2\pi$ gives
\[
 2\pi\left(\langle h\mu_i,(-\Delta+k^2)^{-1}(h\mu_i)\rangle
 -\frac{\int|h|^2\,d\mu_i}{\int Y_i}\right).
\]
For real $k$ we use the quadratic form, and for analytic continuation
we extend the associated real bilinear form by complex linearity.

\begin{lemma}[Normalization at a single pole]\label{normalize}
At $k=a_i$ the preceding Birman--Schwinger form restricted to $\int h\,d\mu_i=0$ is bounded
above by $-(c/\gamma)\|h\|_{L^2(\mu_i)}^2$. For a slow well
the entire form is bounded above by $-cd$ times this norm squared
for real $|z|\le d$. For an active well there is an
analytic vector $\xi_i(z)$, positive at $z_i$, satisfying
\[
 \int\xi_i\,d\mu_i=1+O(\sqrt\delta),\qquad
 \|\xi_i\|_\infty+\delta^{-1/2}\|\partial_z\xi_i\|_\infty\le C .
\]
For real $|z|\le d$ the value of this form at $\xi_i(z)$ is at most
$(z_i-z)-\tfrac12\sqrt\delta(z_i-z)^2$ and its coupling to the
subspace $\int h\,d\mu_i=0$ has norm at most $e^{-c/\gamma}|z_i-z|$.
\end{lemma}
\begin{proof}
Using the coordinates $s=a_i(y-x_i)$, in which $\|u\|_{(a_i)}$ is the
$H^1$ norm, we obtain
\[
 \inf_a\int|u-a|^2\,d\mu_i
 \le\int\left|u-\int u\,d\mu_i^0\right|^2d\mu_i
 \le (C\nu/\gamma+e^{-c/\gamma})\|u\|_{(a_i)}^2 .
\]
Indeed, we use \eqref{corepoincare} on the core and \eqref{sob} and
the density bounds for the tail. Thus by \eqref{weightedprojection}
the positive operator $h\mapsto(\int Y_i)(-\Delta+a_i^2)^{-1}(h\mu_i)$
in $L^2(\mu_i)$ has form at most $\eta:=C\nu+Ce^{-c/\gamma}$
on unit vectors orthogonal to the constants. Since $\int Y_i\asymp\gamma$,
this proves the first assertion.

By the choice of $a_i$ the top eigenvalue is one. As in Lemma~\ref{pointlem}, the
operator dominates the projection onto its positive normalized eigenvector
$\phi$, so $1-|\int\phi\,d\mu_i|^2\le\eta$. Thus the null vector
$\zeta_i:=\phi/\int\phi\,d\mu_i$ of the form has bounded $L^2(\mu_i)$ norm.
The null equation gives $\|\zeta_i\|_\infty\le C$ by
Cauchy--Schwarz and $\|K_0(c|\cdot|)^2\|_{1+1/\gamma}\le C\gamma^{-2}$
in the coordinate $s=a_i(y-x_i)$.

Near the pole the derivative of the kernel $K_0(e^z|y-y'|)$ with
respect to $z$ is the constant $-1$ up to an operator of norm
$O(e^{-c/\gamma})$ in $L^2(\mu_i)$. Indeed, when both points lie
in the core, we use the expansion of $-tK_1(t)$ at zero. In the
remaining terms we use its boundedness and the exponentially
small integral of the tail. The same error bound holds for the
second derivative by analyticity on a fixed disk.
Thus if $-b_i$ is the diagonal derivative on $\zeta_i$ at the pole,
$b_i=1+O(e^{-c/\gamma})$ and for an active well
\[
 \xi_i(z):=\frac{\zeta_i}{\sqrt{b_i(1+\sqrt\delta (z_i-z))}}
\]
has diagonal
\[
 \frac{z_i-z+O(e^{-c/\gamma}(z_i-z)^2)}{1+\sqrt\delta (z_i-z)}
 \le z_i-z-\tfrac12\sqrt\delta(z_i-z)^2 .
\]
Here $e^{-c/\gamma}\le\gamma^2\delta$ by \eqref{absorbfree} and
$K\le\gamma^{-1/2}$. The constant part of the kernel derivative pairs to zero with every
$h$ with $\int h\,d\mu_i=0$, giving the claimed coupling.

For a slow well we write $h=\lambda\zeta_i+h_0$ with
$\lambda:=\int h\,d\mu_i$, so that $\int h_0\,d\mu_i=0$. At $z=z_i$
the form on $h$ equals that on $h_0$. Integrating the kernel derivative
up to $z_i+d/2$, we find that the form there is at most
\[
 -\frac c\gamma\|h_0\|_{L^2(\mu_i)}^2-\frac d2|\lambda|^2
       +Cde^{-c/\gamma}\|h\|_{L^2(\mu_i)}^2
 \le -c'd\|h\|_{L^2(\mu_i)}^2 ,
\]
since $\|\zeta_i\|_{L^2(\mu_i)}\le C$. As $z_i+d/2<-d$,
monotonicity extends this bound to $[-d,d]$.
\end{proof}

For active $i$ the formula for $\xi_i$ is analytic on a neighborhood
of the rectangle, since $|z_i-z|\le6d$ there and the denominator
stays away from zero. Also $\re(e^{2z})\ge e^{-6d}\cos(6d)>0$ on this
rectangle. Thus the resolvent and the active columns defined by
\[
 f_i:=\xi_i\mu_i,\qquad u_i(z):=(-\Delta+k^2)^{-1} f_i,\qquad
 u_i^*:=u_i(z_i),\qquad U:=\sum_{i\ {\rm active}}c_i u_i(z)
\]
are analytic there as well.

\begin{lemma}[Bounds on $u_i$ at an active well]\label{boundsui}
On a unit square at distance $D$ from $x_i$ we have
$\|u_i\|_{W^{1,2+\gamma}}\le C\gamma^{-C}L((\re k)D)$.
For $D\ge5$ we also have $|u_i|+|\nabla u_i|\le CL((\re k)D)$
on this square. At the pole,
\begin{equation}\label{polelower}
 u_i^*(y)\ge cL(a_i|y-x_i|).
\end{equation}
\end{lemma}
\begin{proof}
We use Lemma~\ref{normalize} and the bound
$\int e^{3|y'-x_i|}\,d\mu_i(y')\le C$, which follows from the
support condition on $C_i$ and the bound on $\sigma_i/\int Y_i$. For $D\ge5$ and $|y'-x_i|>D/2$ we also use the
pointwise bound on $\sigma_i/\int Y_i$. Young's inequality gives the Sobolev bound
since $\nabla K_0\in L^s$ for $1/s=1+1/(2+\gamma)-1/(\gamma+1)>1/2$.
At the pole $\xi_i(z_i)>0$ and $\int\xi_i(z_i)\,d\mu_i=1+O(\sqrt\delta)$.
The contribution of $\sigma_i/\int Y_i$ to this integral is at most
$Ce^{-c/\gamma}$ by the bound on $\xi_i$ and the decay of $\sigma_i$.
Integrating the positive kernel over the core gives \eqref{polelower}.
\end{proof}

\subsection{Estimates that can be summed over the fast wells}
In the proof of Lemma~\ref{reduced} we will impose the condition
$\int w\,d\mu_j^0=0$ for every fast well, at a cost of at most one
dimension per well. We now estimate such functions $w$. The core with index $j$ lies within $e^{-b'/\gamma}/a_j$
of $x_j$ for some fixed $b'>0$. The difficulty in summing
\eqref{corepoincare} is that disks of many different radii may contain
a given point. For integers $l\ge0$ we put
\[
 \Omega_l:=\bigcup_{j\ {\rm fast}}B(x_j,(l+2)/a_j)
      \ \cup\bigcup_{a_j>100K} B(x_j,4K/a_j),\qquad
 \omega:=\sum_{l\ge0}e^{-100l}\ind_{\Omega_l}.
\]
The disks in the second union contain $2U_j$ for the indicated indices.
They will be used to estimate the integral of $D_j|w|^2$ in
Lemma~\ref{residual}.

\begin{lemma}[Local $L^p$ bounds at the fast wells]\label{localfast}
For any collection of fast wells and any $L\ge1$ we put
$r_j:=L/a_j$ and $O:=\bigcup_j B(x_j,r_j)$. We take $w:=f+u_0$ with
$f\in H^1(\R^2)$ and $u_0$ locally bounded. We assume that $\int w\,d\mu_j^0=0$
for every index in the collection. With $b_j:=\osc_{B(x_j,r_j)}u_0$,
we have for $2\le p<\infty$
\[
 \sum_j\left(\frac1{\pi r_j^2}\int_{B(x_j,r_j)} (|w|-2b_j)_+^p\right)^{2/p}
 \le C\gamma^{-C}L^C p^C\int_O|\nabla f|^2 .
\]
\end{lemma}
\begin{proof}
We put $q_0:=2(\gamma+1)/(2\gamma+1)<2$ and let $F$ be the $q_0$-th root
of the Hardy--Littlewood maximal function of $\ind_O|\nabla f|^{q_0}$.
Then $\|F\|_2^2\le C\gamma^{-C}\int_O|\nabla f|^2$. For almost every
$x\in B(x_j,r_j)$,
\[
 \left|f(x)-\int f\,d\mu_j^0\right|\le C_0r_j F(x),\qquad C_0:=C\gamma^{-C}L^2 .
\]
Indeed, on $B:=B(x_j,r_j)$ the function
$\big|f-|B|^{-1}\int_B f\big|$ is bounded by the convolution of
$\ind_B|\nabla f|$ with $C\ind_{\{|y|<2r_j\}}/|y|$. At $x$ this
convolution is at most $Cr_jF(x)$ by summing over dyadic annuli.
To estimate $\int\big|f-|B|^{-1}\int_B f\big|\,d\mu_j^0$ we use $\|\mu_j^0\|_{\gamma+1}\le C a_j^{2\gamma/(\gamma+1)}$
and Young's inequality with both factors in $L^{q_0}$, since
$2/q_0=1+\gamma/(\gamma+1)$.

We put $h_j:=\big(\big|f-\int f\,d\mu_j^0\big|-b_j\big)_+$ and
$q:=2p/(p+1)$. Since $\int w\,d\mu_j^0=0$,
we have $(|w|-2b_j)_+\le h_j\le |w|$ on $B(x_j,r_j)$. Wherever $h_j>0$
on this disk, $|w|\le 2\big|f-\int f\,d\mu_j^0\big|\le 2C_0r_jF$. Thus for $\sigma=2$ or $2-q$,
\[
 \sum_{j:x\in B(x_j,r_j)}(h_j(x)/r_j)^\sigma
 \le \frac{CL^2}{1-2^{-\sigma}}(2C_0F(x))^\sigma .
\]
Indeed, we sum $(|w(x)|/r_j)^\sigma$ geometrically from the smallest
contributing radius, since by Lemma~\ref{packing} at most $CL^2$ disks
containing $x$ have radii in each dyadic interval.

On $B:=B(x_j,r_j)$ we apply the scaled Sobolev inequality from $W^{1,q}$
to $L^p$ to $h_j^{2/q}$. Since $pq/2\le p$, this gives
\[
 \left(\frac1{|B|}\int_B h_j^p\right)^{2/p}\le
 Cp^C\left(\frac1{|B|}\int_B h_j^2+\int_B (h_j/r_j)^{2-q}|\nabla f|^q\right).
\]
The constant grows at most polynomially by the same convolution estimate
with both factors in $L^q$, since $2/q=1+1/p$. Truncation and H\"older's
inequality justify the chain rule. We sum over $j$, using the preceding
two bounds and $2-q=2/(p+1)$. H\"older's inequality applied to
$F^{2-q}|\nabla f|^q$ and the bound on $\|F\|_2$ give the assertion.
\end{proof}

\begin{lemma}[Estimates on the cores and tails of the fast wells]\label{summable}
Let $u,v\in H^1(\R^2)$ and $w:=u-v$ with $\int w\,d\mu_j^0=0$ at every
fast well. Suppose that
\[
 (-\Delta+k^2)u=s\quad\text{on}\quad
 E:=\bigcup_{j\ {\rm fast}}B(x_j,1/a_j),\qquad
 s\in L^2(E),\quad 1/2\le k\le2 .
\]
Then
\begin{equation}\label{fastcorebound}
 \sum_{j\ {\rm fast}}\int Y_j |w|^2
 \le C\nu\big(\|v\|_{H^1}^2+\|s\|_{L^2(E)}^2\big)
        +e^{-c/\gamma}\int\omega|\nabla u|^2 .
\end{equation}
\end{lemma}
\begin{proof}
For the tails we use Lemma~\ref{localfast} with $f=w$, $u_0=0$,
$p=2$ and $L=l+2$. On $l\le a_j|y-x_j|<l+1$ we have
$\sigma_j\le e^{-c/\gamma}a_j^2e^{-10^4l}$. Thus summing over $l$
gives a bound by $e^{-c/\gamma}\int\omega|\nabla w|^2$.

\step{Test functions for the cores}
We put $r_j:=1/a_j$, $B_j:=B(x_j,r_j)$ and
$b_j:=\|w\|_{L^2(\mu_j^0)}$. We would like to test the equation
for $u$ against $(-\Delta+k^2)^{-1}(w\mu_j^0)$ to estimate $b_j^2$.
Since we only know the equation on $E$, we first modify this test
function so that it vanishes outside $B_j$.

We choose a nonnegative radial
$\phi\in C_c^\infty(B(0,1/2))$ of integral one and put
\[
 \phi_j(x):=\frac{r_j^{-2}\phi(x/r_j)}{\int\phi(y)I_0(kr_j|y|)\,dy},\qquad
 g_j:=\phi_j*(w\mu_j^0),\qquad
 h_j:=(-\Delta+k^2)^{-1}(w\mu_j^0-g_j).
\]
Both $g_j$ and $h_j$ have compact support in $B_j$. Indeed, at
distance greater than $r_j/2$ from $\supp C_j$ the function
$(-\Delta+k^2)^{-1}(w\mu_j^0)$ agrees with its convolution with
$\phi_j$ by the circular integral formula in the proof of
Lemma~\ref{distant}. Here we use $\supp C_j\subset B(x_j,e^{-b'/\gamma}r_j)$.
Since $\int w\,d\mu_j^0=0$, we have $\int g_j=0$ and, by integration
of the equation for $h_j$, also $\int h_j=0$.

We claim that
\[
 \|g_j\|_\infty+r_j\|\nabla g_j\|_\infty\le Ce^{-b'/\gamma}r_j^{-2} b_j,
 \qquad \|h_j\|_{(k)}\le C\sqrt{\nu/\gamma}\,b_j .
\]
For the first bound we subtract $\phi_j(x-x_j)$ from $\phi_j(x-y)$
in the integral defining $g_j(x)$ and use $|y-x_j|\le e^{-b'/\gamma}r_j$.
For the second bound we use $\int w\,d\mu_j^0=0$ and \eqref{corepoincare}
to obtain
\[
 \|h_j\|_{(k)}^2
 =\int \overline w(h_j-\phi_j*h_j)\,d\mu_j^0
 \le C\sqrt{\nu/\gamma}\,b_j\|\nabla(h_j-\phi_j*h_j)\|_2 .
\]
Since $\|\phi_j\|_1\le1$, this proves the second bound.

\step{Summing the test functions}
Although the disks $B_j$ may overlap, we have
\[
 \|h\|_{(k)}^2\le C(\nu/\gamma)\sum_j b_j^2,\qquad h:=\sum_jh_j .
\]
If $i\ne j$, $r_j\le r_i$ and $B_i$ meets $B_j$, then $\supp C_i$
is disjoint from $B_j$ by (i) of Section~\ref{sec:comparison}.
Indeed, comparable disks are disjoint and otherwise $t_j>t_i$,
so $\dist(x_j,\supp C_i)\ge\kappa K/t_j\ge Kr_j/2$.
Thus only $g_i$ contributes when we test the equation for $h_i$
against $h_j$. Using $\int h_j=0$, Poincar\'e's inequality
$\|h_j\|_1\le Cr_j^2\|h_j\|_{(k)}$ and the gradient bound for $g_i$, we obtain
\[
 |\langle h_i,h_j\rangle_{(k)}|
 =\left|\int\overline{(g_i-g_i(x_j))}h_j\right|
 \le C(\nu/\gamma)(r_j/r_i)^3 b_i b_j .
\]
For a given $i$ there are at most $C2^{2n}$ disks meeting $B_i$ with
$2^{-n-1}<r_j/r_i\le2^{-n}$ and at most $C$ with
$2^n\le r_j/r_i<2^{n+1}$, by disjointness at comparable radii.
The claim follows from $2b_i b_j\le b_i^2+b_j^2$ and
$\sum_{n\ge0}2^{2n}2^{-3n}<\infty$.

\step{Testing the equation for $u$}
Since $h$ has compact support in $E$ and $w=u-v$, we have
\[
 \sum_j b_j^2=\sum_j\int\overline{g_j}w+\langle h,w\rangle_{(k)}
 =\sum_j\int\overline{g_j}w+\int_E\overline h s-\langle h,v\rangle_{(k)} .
\]
The last two terms are bounded in absolute value by
$(2\|s\|_{L^2(E)}+\|v\|_{(k)})\|h\|_{(k)}$. By the bound on $g_j$,
Cauchy--Schwarz and Lemma~\ref{localfast} with $L=1$, $p=2$, $f=w$
and $u_0=0$, we have
\[
 \begin{aligned}
 \sum_j\left|\int\overline{g_j}w\right|
 &\le Ce^{-b'/\gamma}\left(\sum_j b_j^2\right)^{1/2}
 \left(\sum_j\frac1{|B_j|}\int_{B_j}|w|^2\right)^{1/2}\\
 &\le e^{-c/\gamma}\left(\sum_j b_j^2\right)^{1/2}\|\nabla w\|_{L^2(E)} .
 \end{aligned}
\]
Dividing by $(\sum_j b_j^2)^{1/2}$ when this is nonzero and squaring,
we obtain the estimate for the cores using $\int C_j\le C\gamma$ and
$E\subset\Omega_0$. Since $\nu$ is fixed before $\gamma$, the terms in $e^{-c/\gamma}\|v\|_{H^1}^2$
are bounded by $\nu\|v\|_{H^1}^2$. This gives \eqref{fastcorebound}.
\end{proof}

\subsection{The gain from wells with shorter length scales}
We write $q:=\gamma\sum_{j\ {\rm fast}}\mu_j^0$ and, for real $k>0$, set
\[
 E_k(u):=\inf_{v\in H^1(\R^2)}
 \left(\|v\|_{(k)}^2+\int q|u-v|^2\right).
\]
For $u\in H^1(\R^2)$ the functional of $v$ is continuous, coercive and
strictly convex, so it has a unique minimizer. For each active index $i$ we write
$e_{i\ell}:=E_1(u_i^*)$ and put
\[
 e_i:=\inf_v\left(\|v\|_{(a_i)}^2+
 \gamma\sum_{j:p_j>e^{4d}p_i}\int|u_i^*-v|^2\,d\mu_j^0\right).
\]
The number $e_i$ is independent of the choice of interval on which the well with index $i$ is active. Indeed, returning to the
original coordinates changes $\|v\|_{(a_i)}^2$ into $\|v\|_{(p_i)}^2$ for
the corresponding function. The integrals are unchanged, since
$\kappa e^{z_i}=p_i$ and $u_i^*$ in the original coordinates is
the same function on every such interval.
\begin{lemma}[Comparison of $e_{i\ell}$ and $e_i$]\label{polecomparison}
For each active well with index $i$,
\begin{equation}\label{gain}
 e_{i\ell}\asymp e_i+\gamma\sum_{j\ {\rm fast}:s_{ij}\le4d}L(v_{ij})^2,\qquad
 e_i\ge c\,L(v_{ij})^2/(\gamma^{-1}+s_{ij})\quad(p_j>e^{4d}p_i).
\end{equation}
\end{lemma}
\begin{proof}
If $i$ is active, every $j$ with $p_j>e^{4d}p_i$ is fast and
$\|v\|_{(a_i)}\asymp\|v\|_{H^1}$. For the fast wells with $s_{ij}\le4d$,
$\gamma\sum_j\int|v|^2d\mu_j^0\le C\|v\|_{H^1}^2$ by \eqref{sob} on
disjoint unit disks. We apply the triangle inequality first to the minimizer
defining $e_{i\ell}$ and then to a minimizer defining $e_i$. Together with
the two-sided bounds for $u_i^*$ on these cores, this gives the first
comparison in \eqref{gain}.
For the second assertion we use
$\int|u_i^*-v|^2\,d\mu_j^0\ge\big|\int(u_i^*-v)\,d\mu_j^0\big|^2$.
Moreover, we have
\[
 \sup_{\|v\|_{(a_i)}=1}\left|\int v\,d\mu_j^0\right|^2
 =\iint G_{a_i}(y-y')\,d\mu_j^0(y)\,d\mu_j^0(y')
 \le C(\gamma^{-1}+s_{ij}) .
\]
Indeed, in the coordinates $s:=a_j(y-x_j)$ the Bessel kernel has
argument $(a_i/a_j)|s-s'|$. We use the bound on the density in these
coordinates and $\log(a_j/a_i)=s_{ij}$. Thus
$\big|\int u_i^*\,d\mu_j^0\big|\le C(\gamma^{-1}+s_{ij})^{1/2}e_i^{1/2}$, and \eqref{polelower}
gives the claim.
\end{proof}

\subsection{Evaluating each column at its own pole}
We record a consequence of Cauchy's formula that we also use in
Section~\ref{sec:trace}. Suppose that $E(z)$ is a linear map from the
space of active coefficients into a Hilbert space, depending analytically
on $z$ near the rectangle $|\re z|,|\im z|\le3d$. We form $E_*$ by
evaluating column $i$ at
$b_i\in[-2d,2d]$. For $|x|\le2d$ we have
\begin{equation}\label{columnformula}
 (E(x)-E_*)c=\frac1{2\pi\ii}
 \oint_{|\zeta|=5d/2}\frac{E(\zeta)}{\zeta-x}
 \diag\left(\frac{x-b_i}{\zeta-b_i}\right)c\dd\zeta .
\end{equation}
In particular the norm of the difference applied to $c$ is bounded by
$C_d\sup_{|\zeta|=5d/2}\|E(\zeta)\|\ \|\diag(x-b_i)c\|$.

For the active wells we put $D:=\diag(z_i-z)$, $U_*c:=\sum_i c_i u_i^*$ and
\[
 \mathcal U_*c:=\left(\sqrt\omega\,\nabla(U_*c),\,
     (c_i\ind_E L(a_i|\cdot-x_i|))_i\right),
\]
where $E$ is as in Lemma~\ref{summable}.
\begin{lemma}[Bounds at the poles]\label{schatten}
For $|z|\le2d$ we have
\begin{equation}\label{cubes}
 \|U_*\|\le C\gamma^{-C},\qquad
 \|U-U_*c\|_{H^1}\le C\gamma^{-C}\|Dc\|,\qquad
 \|(\mathcal U_*)_i\|^2\le C\gamma^{-C}e_{i\ell}.
\end{equation}
Here we use the $H^1$ norm for $U_*c$ and the direct sum of $L^2$
norms for column $i$ of $\mathcal U_*$.
\end{lemma}
\begin{proof}
On a unit square at distance $D'$ from $x_i$, Lemma~\ref{boundsui}
bounds the $H^1$ norm of $u_i$ by $C\gamma^{-C}e^{-D'/2}$ on the
rectangle. Thus the first two bounds follow by Schur summation over
squares and active centers and by \eqref{columnformula} with $b_i=z_i$.

To estimate column $i$ we choose $v$ minimizing $E_1(u_i^*)$.
Let $Q_0$ be a unit square at distance $D'$ from $x_i$ and $Q_0^+$
its enlargement by $4(l+2)$. At each point of $Q_0\cap\Omega_l$
we choose a disk in the definition of $\Omega_l$ containing that point.
For its index $j$, \eqref{polelower} and H\"older's inequality give
\[
 ce^{-4(l+2)}L(a_iD')\le\int u_i^*\,d\mu_j^0
 \le\left|\int(u_i^*-v)\,d\mu_j^0\right|
 +C(K+l)^2\big[\mathcal M(\ind_{Q_0^+}|v|^{1+1/\gamma})\big]^{\gamma/(\gamma+1)} .
\]
Indeed, the disk has radius at most $l+2$ and at most $4(K+l+2)/a_j$,
and $\|\mu_j^0\|_{\gamma+1}\le Ca_j^{2\gamma/(\gamma+1)}$.
We take $L^p$ norms on $Q_0\cap\Omega_l$ with $p=2(2+\gamma)/\gamma$.
Since $p/(1+1/\gamma)\ge3$, the maximal theorem and \eqref{sob} give
\[
 |Q_0\cap\Omega_l|^{2/p}L(a_iD')^2
 \le C\gamma^{-C}e^{20(l+2)}
 \left(\|v\|_{H^1(Q_0^+)}^2+\gamma\sum_j\int|u_i^*-v|^2\,d\mu_j^0\right),
\]
where we sum over the disks meeting $Q_0$. By H\"older's inequality
and Lemma~\ref{boundsui}, the left side controls the integral over
$Q_0\cap\Omega_l$ of $|\nabla u_i^*|^2+L(a_i|\cdot-x_i|)^2$ up to
a factor $C\gamma^{-C}$. Each term on the right occurs $O((l+2)^2)$
times upon summation over the squares. Summing also over $l$ with
the factors $e^{-100l}$ proves the last bound, since $E\subset\Omega_0$.
\end{proof}

\section{Reduction to the active wells and the exterior}\label{sec:reduction}
In the coordinates $y=\kappa x$ of Section~\ref{sec:onewell} the disks
$U_j,V_j$ have radii $\kappa K/t_j,\kappa L_j/t_j$. We write
$D_\kappa:=\sum_{a_j\le100K}D_j$ and recall $Z=\sum_j Z_j$.

\begin{lemma}[Summing the profiles]\label{profile}
For each fixed $\lambda>0$ and all sufficiently small $\gamma>0$
depending on $\lambda$, we have for any $B\ge0$ and any $x$ with
$V(x)>\max_i H_i(x)$ in the original coordinates
\begin{equation}\label{prof}
 \sum_{i:p_i|x-x_i|\ge B} p_i^{2\gamma} e^{-\lambda p_i|x-x_i|}
 \le C\gamma^{-1}e^{-\lambda B/4}V(x)^\gamma .
\end{equation}
Moreover, $\sum_j t_j^{2\gamma}m'_j\le C\gamma P_{\rm in}$.
\end{lemma}
\begin{proof}
For each integer $n\ge0$ we consider the indices $i$ with
$n\le p_i|x-x_i|<n+1$. Since $V(x)>H_i(x)$ and $1/2\le p_i/t_i\le2$,
we have $p_i\le C\sqrt{V(x)}\,e^{1/(2\gamma)+C(n+1)}$.
By (i) of Section~\ref{sec:comparison} we may apply \eqref{weights}
with inverse lengths $p_i$, this upper bound and $L=n+1$.
Thus the left side of \eqref{prof} is at most
\[
 C\gamma^{-1}V(x)^\gamma
 \sum_{n\ge\lfloor B\rfloor}(n+1)^2e^{-(\lambda-C\gamma)n}
 \le C_\lambda\gamma^{-1}V(x)^\gamma e^{-\lambda B/4}
\]
for small $\gamma$.

If $D_j>0$, then $V=D_j>H_j$, so $t_j^{2\gamma}\le CD_j^\gamma$
since $\gamma K\le\sqrt\gamma$. We integrate against $D_j$ and use the fact that
$1/L_{\gamma,2}^{(1)}=O(\gamma)$.
\end{proof}

\subsection{The negative directions at active and slow wells}
At an active well we decompose the test function in $L^2(\mu_j)$ as
$c_j\xi_j+h_j$ with $\int h_j\,d\mu_j=0$. At a slow well we let
$h_j\in L^2(\mu_j)$ be arbitrary. For $D_\kappa$ we take $f_D\in L^2(\R^2)$.
We write $f:=((h_j)_{j\ {\rm active}},(h_j)_{j\ {\rm slow}},f_D)$ with
the direct sum norm. Summing over active and slow wells, we put
\[
 V':=(-\Delta+k^2)^{-1}\left(\sum_j h_j\mu_j+\sqrt{D_\kappa}f_D\right),\qquad
 V'_0:=(-\Delta+k^2)^{-1}\left(\sum_j\frac{h_j C_j}{\int Y_j}\right).
\]
We specify three maps describing the couplings of the active scalars.
We denote by $Q$ the matrix indexed by the active wells with entries
$Q_{ij}:=2\pi\langle f_i,(-\Delta+k^2)^{-1} f_j\rangle$ for $i\ne j$ and $Q_{ii}:=0$.
Here the pairing is bilinear for analytic continuation. For each active
$j$, we let $(Nc)_j$ be the orthogonal projection of $2\pi\sum_{i\ne j}c_i u_i$
onto $\{h\in L^2(\mu_j):\int h\,d\mu_j=0\}$. For each slow well with index $j$, we let
$(Pc)_j$ be the function $2\pi U$ in $L^2(\mu_j)$.

\begin{lemma}[Negative subspaces and couplings]\label{negsub}
For real $|z|\le d$ we have
\[
 \begin{aligned}
 \|V'\|_{(k)}^2-\sum_{j\ {\rm active\ or\ slow}}
 \frac{\|h_j\|_{L^2(\mu_j)}^2}{\int Y_j}-\|f_D\|_2^2
 &\le -\frac c\gamma\sum_{\rm active}\|h_j\|_{L^2(\mu_j)}^2\\
 &\quad -cd\sum_{\rm slow}\|h_j\|_{L^2(\mu_j)}^2-c\|f_D\|_2^2,
 \end{aligned}
\]
and
\[
 \|V'\|_{H^1}^2\le C\gamma^{-C}\|f\|^2,\qquad
 \|V'-V'_0\|_{H^1}^2\le e^{-cK}\|f\|^2.
\]
On the rectangle $|\re z|,|\im z|\le3d$ the maps $Q,N,P$ are analytic
and $\|Q\|+\|N\|+\|P\|\le Ce^{-cK}$.
\end{lemma}

\begin{proof}
Between different active or slow cores the operator norm is
$O(e^{-cK})$. Indeed, these supports are separated by $cK$ in the
present units. Thus $\sum_{j\ {\rm active\ or\ slow}}(\int_Q C_j)/(\int Y_j)\le C$
for each unit square $Q$, and the claim follows by the Schur bound.
The corresponding tail densities
sum pointwise to $O(e^{-c/\gamma})$ by dyadic packing for $a_j\le2$ and
summation of $a_j^2$. Thus terms containing these tails are exponentially
small by Cauchy--Schwarz for the positive kernel at $\re k$, using
$|K_0(kt)|\le K_0((\re k)t)$ and the one-well bounds. These
off-diagonal estimates hold throughout the rectangle since
$\re k\ge e^{-3d}\cos(3d)$.

Similarly $\mathcal I(D_\kappa\ind_Q)\le e^{-cK}$ for each unit square $Q$.
Indeed, there are $O((K+u)^2)$ indices $j$ with
$\supp D_j\cap Q\ne\varnothing$ in each range
$u/2<a_j\le u$, where $u:=100K\,2^{-n}$, $n\ge0$. The sum of
$u^{2\gamma}$ is $O(\gamma^{-1})$. Since in the present coordinates
\[
 \mathcal I(D_j)\le e^{-K}(t_j/\kappa)^{2\gamma}
 \le Ce^{-K}a_j^{2\gamma},
\]
the factor $e^{-K}$ absorbs the polynomial loss by \eqref{absorbfree}.
By \eqref{sob}, $\int D_\kappa|w|^2\le e^{-cK}\|w\|_{H^1}^2$.
For real $|z|\le d$ and active $j$ the bound of Lemma~\ref{normalize}
at $a_j$ for functions $h_j$ with $\int h_j\,d\mu_j=0$ persists at
$k$, since $|K_0(kr)-K_0(a_jr)|\le |z-z_j|\le3d$ for $r>0$.
Together with the estimate for slow wells this yields the first
inequality by Cauchy--Schwarz. For the bounds on $V'$ and $V'-V'_0$ we use
\[
 \|(-\Delta+k^2)^{-1}s\|_{H^1}^2\asymp\|(-\Delta+k^2)^{-1}s\|_{(k)}^2
 =\langle s,(-\Delta+k^2)^{-1}s\rangle,
\]
first with $s:=\sum_j h_j\mu_j+\sqrt{D_\kappa}f_D$, then with
$\mu_j$ replaced by $\sigma_j/\int Y_j$. The bounds on $Q,N,P$
follow from the off-diagonal estimates and the uniform bounds on $\xi_i$.
Analyticity follows from that of the active columns.
\end{proof}

\begin{lemma}[Coupling to the inner pieces]\label{innercost}
For the coupling of the active scalars to $D_\kappa$ we have
$\int D_\kappa|U|^2\le C\sum_{i\ {\rm active}}I_i|c_i|^2$, where,
with $t:=a_i|y-x_i|$,
\begin{equation}\label{inner}
 \begin{gathered} I_i:=\int D_\kappa(y)\left(\log^2(1/\gamma)e^{-t/4}+(1+\beta/\gamma)^2\ind_{t\le \gamma^{10}}\right)dy,
 \\ 2\gamma\sum_\ell\kappa^{2\gamma}\sum_{\rm active} I_i
 \le C(\gamma\log^2(1/\gamma)+\beta^2)P_{\rm in}.\end{gathered}
\end{equation}
\end{lemma}
\begin{proof}
For $t>\gamma^{10}$ we have $|u_i(y)|\le C\log(1/\gamma)e^{-t/2}$.
For $t\le\gamma^{10}$ each term $D_j$ in $D_\kappa$ with $D_j(y)>0$ satisfies
$t_j\ge t_i$ by assumption (ii) in Section~\ref{sec:comparison}.
Since $a_j\le100K$ and $a_i\asymp1$, we have
$t_j/t_i\le CK\le C\gamma^{-1/2}\le\gamma^{-5}$. Thus $D_j$ vanishes within radius
$\kappa e^{-2\beta/\gamma}/t_i$ of $x_i$ by (ii).
In $u_i(y)=\int G_k(y-y')f_i(y')\,dy'$ the part with
$|y'-x_i|\le\kappa e^{-3\beta/\gamma}/t_i$ therefore contributes at
most $C(1+\beta/\gamma)$ by the logarithmic bound. By (i) the rest of
$C_i$ has $L^{\gamma+1}$ norm at most $C\gamma\beta^{2/(\gamma+1)}$
in these coordinates, since $t_i/\kappa$ is bounded and
$1/L_{\gamma,2}^{(1)}\le C\gamma$. Its contribution is at most
$C\beta/\gamma$ by $\int Y_i\ge c\gamma$, $\|\xi_i\|_\infty\le C$
and $\|G_k\|_{1+1/\gamma}\le C/\gamma$. The assigned tail contributes
$O(e^{-c/\gamma})$ by its density bound. We apply Cauchy--Schwarz to
$U=\sum_i c_i u_i$ with weights $e^{-t/4}$.
To estimate the sum, we return to the original coordinates,
where $t=p_i|x-x_i|$ and $D_\kappa(y)\,dy$ becomes
$\sum_{a_j\le100K}D_j(x)\,dx$. On $\{D_j>0\}$ we have $W>0$,
so \eqref{prof} bounds the first contribution to the weighted sum by
$C\gamma\log^2(1/\gamma)P_{\rm in}$. For the second contribution
we fix $j$ and $x\in\{D_j>0\}$. There is at most one index $i$
with $p_i|x-x_i|\le\gamma^{10}$ that is active on some interval
on which $a_j\le100K$. Indeed, as we have seen above,
$\gamma^5t_j\le t_i\le t_j$, so two such centers would be at distance at most $C\gamma^5/t_j$ from each other,
contrary to (i). Each $i$ is active in at most five intervals.
Thus, by Lemma~\ref{profile}, the second contribution is at most
\[
 C\gamma(1+\beta/\gamma)^2\sum_j t_j^{2\gamma}m'_j
 \le C(\gamma+\beta)^2P_{\rm in}.
\]
This proves \eqref{inner}, with an absolute coefficient for $\beta^2$
by the uniform bound on $\xi_i$.
\end{proof}

\subsection{Estimates for the exterior}
For $f_R\in L^2(\R^2)$ we put $s_R:=\sqrt R f_R$ and
$u:=(-\Delta+k^2)^{-1}s_R$. We estimate the couplings to the exterior
together with the contributions of $D_j$ for $a_j>100K$. On the
supports of these $D_j$ we have good control of the oscillation of $u$,
but $u$ itself need not be small. This is where we use the conditions
imposed at the fast wells.

\begin{lemma}[Coupling to the exterior]\label{residual}
Given $\eta>0$, we choose $C_Z$ and then $M$ sufficiently large.
For real $k=e^z$ with $|z|\le d$ and $w\in H^1(\R^2)$ satisfying
$\int w\,d\mu_j^0=0$ whenever $a_j>100K$, we have
\begin{equation}\label{res}
 \begin{aligned}
 &\sum_{\rm slow}\int |u|^2\,d\mu_j
 +\sum_{\rm active}\inf_{a\in\mathbb C}\int |u-a|^2\,d\mu_j
 +\int D_\kappa|u|^2+\sum_{a_j>100K}\int D_j|w|^2\\
 &\quad\le\eta\left(\int\theta|f_R|^2+\int Z|u|^2+\tau\|u\|_{(k)}^2\right)
          +e^{-cK}\int\omega|\nabla(w-u)|^2 .
 \end{aligned}
\end{equation}
\end{lemma}
\begin{proof}
At the active wells we take $a=u(x_j)$. Since $R=0$ on the disjoint
unit disks about these centers, interior bounds for $u$ and its gradient
and the core radii give a total of at most $Ce^{-c/\gamma}\|u\|_{(k)}^2$
on the active cores. The same bound holds for all active and slow tails
by their density bound in the proof of Lemma~\ref{negsub}.

\step{Estimates on one disk}
We put
\[
 [u]_j^2:=\frac1{|V_j|}\int_{V_j}|u|^2,\qquad
 F_j:=\int_{V_j\cap\{R>0\}}\left(\frac{t_j^2}{\kappa^2 R}\right)^{\gamma/2}
          |f_R|^2 .
\]
On this set $R>H_j$ in the rescaled coordinates, so
$(t_j/\kappa)^\gamma\le C R^{\gamma/2}$ since $\gamma T\le\sqrt\gamma$.
Applying \eqref{weights} pointwise with inverse lengths $t_j/\kappa$,
$L=T$ and exponent $\gamma/2$ gives
\[
 \sum_j F_j\le CT^2\gamma^{-1}\int_\Omega |f_R|^2
       \le CT^2\gamma^{-1}e^{a_0 K}\int\theta |f_R|^2 .
\]
For a single $j$ we use $y=x_j+(\kappa/t_j)s$, replacing $R$ and $f_R$
by $(\kappa/t_j)^2R(y)$ and $(\kappa/t_j)f_R(y)$. Thus $V_j=B(0,L_j)$,
$F_j=\int_{V_j\cap\{R>0\}}R^{-\gamma/2}|f_R|^2$ and
$\mathcal I(R\ind_{V_j})\le1$ by (iii). With $q_j:=\kappa k/t_j$
we claim that in these coordinates
\[
 \begin{aligned}
 \sup_{B(0,1)}|u|^2
 &\le C\gamma^{-C}e^{-cK}F_j+Ce^{-2(1+d/2)L_j}[u]_j^2
       &&(j\ {\rm slow}),\\
 \sup_{B(0,2K)}|u|^2
 &\le C\gamma^{-C} F_j+Ce^{-cL_j/K}[u]_j^2 &&(a_j\le100K),\\
 (\osc_{B(0,5K)}u)^2
 &\le C\gamma^{-C}F_j+C(K/L_j)^2[u]_j^2 &&(a_j>100K).
 \end{aligned}
\]
To prove these estimates we separate the contribution of the source
on $V_j$ from that of the source outside $V_j$. We put
\[
 u_0:=(-\Delta+q_j^2)^{-1}(\ind_{V_j}\sqrt R f_R),\qquad h:=u-u_0 .
\]
By Cauchy--Schwarz,
\[
 \int_{V_j}|g|\sqrt R |f_R|
 \le F_j^{1/2}\left(\int_{V_j}|g|^2R^{1+\gamma/2}\right)^{1/2}
 \le C\gamma^{-C} F_j^{1/2}\|g\|_{L^{2(4+\gamma)/\gamma}(V_j)}
\]
since $(1+\gamma/2)(1+\gamma/4)\le1+\gamma$ and $L_j\le\gamma^{-1/2}$.
Taking differences of kernels and using $|tK_0'(t)|\le1$, we obtain
$\osc_{V_j}u_0\le C\gamma^{-C}F_j^{1/2}$ by the corresponding norm
of the logarithm. Moreover, \eqref{far} on $V_j$ and the estimate
with $g=1$ give
\[
 \sup_{B(0,L_j/4)}|\nabla h|
 \le C L_j^{-1}\big([u]_j+\gamma^{-C}F_j^{1/2}\big).
\]
Since $5K\le L_j/4$, this proves the third bound.
For $a_j\le100K$ we have $q_j\ge c/K$, so the kernel itself gives
$\sup_{V_j}|u_0|\le C\gamma^{-C}F_j^{1/2}$. For a slow well we gain
a factor $e^{-cK}$ on $B(0,1)$ since $q_j\ge1+3d/4$ and $R=0$ on $B(0,K)$.

It remains to estimate $h$ in the first two cases. Since
$(-\Delta+q_j^2)h=0$ on $V_j$, the circular integral formula in the
proof of Lemma~\ref{distant} gives
\[
 I_0(q_jr)^2 |h(s)|^2
 \le\frac1{2\pi r}\int_{\partial B(s,r)}|h|^2\,d\sigma
\]
whenever $\overline{B(s,r)}\subset V_j$. For $|s|\le2K$ and $M$ large,
we may integrate against $r\,dr$ from $(1-d/16)L_j$ to $(1-d/32)L_j$.
Using $I_0(t)\ge ce^t/\sqrt{1+t}$ as in Lemma~\ref{single}, we obtain
\[
 \sup_{|s|\le2K}|h(s)|^2\le C_d e^{-2(1-d/8)q_j L_j}[h]_j^2 .
\]
This gives the first two bounds since $[h]_j\le[u]_j+\sup_{V_j}|u_0|$
and $(1-d/8)(1+3d/4)>1+d/2$.

\step{Summation}
The first bound applies on the slow cores. For $a_j\le100K$
we use the second bound on $\supp D_j$ and multiply by $m'_j=\int D_j$.
For $a_j>100K$ we return to the interval coordinates and apply
Lemma~\ref{localfast} with $L=4K$, $p=2(\gamma+1)/\gamma$, $f=w-u$
and $u_0=u$. The disks $B_j=B(x_j,4K/a_j)$ contain $2U_j$ and
lie in $\Omega_0$. With $b_j:=\osc_{B_j}u$ we have
$|w|^2\le 2(|w|-2b_j)_+^2+8b_j^2$ on $B_j$.
By (ii), $|B_j|^{2/p}\|D_j\|_{\gamma+1}\le e^{-cK}$.
Thus H\"older's inequality and Lemma~\ref{localfast} give
\[
 \sum_{a_j>100K}\int D_j|w|^2
 \le e^{-cK}\int\omega|\nabla(w-u)|^2+
 8\sum_{a_j>100K} m'_j(\osc_{B_j}u)^2 .
\]
The third bound applies since $B_j$ lies in $B(0,5K)$ in the $s$
coordinates.

For both ranges of $a_j$ the terms in $[u]_j^2$ arising from $D_j$
cost at most
$C(K/L_j)^2m'_j[u]_j^2\le(C/C_Z)\int Z_j|u|^2$.
All the $F_j$ terms together cost at most $e^{-cK}\int\theta|f_R|^2$
by \eqref{absorbfree} and $m'_j\le Ce^{-2K/3}$, which follows from
H\"older's inequality on $2U_j$ and (ii).

For slow wells with $L_j<T$ the first bound costs in addition at most
$Ce^{-dL_j/2}\int Z_j|u|^2$ by the second term in $Z_j$.
For $L_j=T$ we have $\sum_{j\ {\rm slow}:L_j=T}[u]_j^2\le C\|u\|_2^2$
by \eqref{weights} with $\gamma$ replaced by one, $L=T$ and inverse lengths
$t_j/\kappa\le2$. Thus these wells cost in addition at most
$Ce^{-2T}\|u\|_2^2$. Choosing $C_Z$, then $M$ large proves \eqref{res}.
\end{proof}

\subsection{Removing one dimension per fast well}
With $q=\gamma\sum_{j\ {\rm fast}}\mu_j^0$ as in
Section~\ref{sec:onewell}, we put $G_{k,q}:=(-\Delta+k^2+q)^{-1}$. We define
the matrix $F$ on the active scalars by its quadratic form and the functions
$u_i^\delta$ by
\[
c^*Fc:=\eta_1\delta E_1(U_*c),\qquad
 u_i^\delta:=(1-\delta)u_i+\delta G_{k,q}f_i ,
\]
with a small fixed $\eta_1>0$. For real $z$ we put
\[
 M_0:=D+Q-2\pi F+C e^{-cK}\mathcal U_*^*\mathcal U_*+
 C N^*N+(C/d)P^*P+C\diag(I_i).
\]

\begin{lemma}[Reduction to the active scalars and the exterior]\label{reduced}
There is a constant $\eta_2>0$ such that, for real $|z|\le d$,
$N_V(\kappa e^z)$ is at most the number of fast wells plus the number
of positive eigenvalues of the self-adjoint operator whose quadratic
form in $(c,f_R)$ is
\begin{equation}\label{realform}
 \begin{aligned}
&c^* M_0 c-\eta_2\sqrt\delta\|Dc\|^2+2\pi\bigg(
  2\re\left\langle s_R,\sum c_i u_i^\delta\right\rangle
  +(\alpha^2-\delta)\|u\|_{(k)}^2\\
 &\hspace{30mm}+\delta\langle s_R,G_{k,q}s_R\rangle
  -\|\sqrt{1-\theta/2}f_R\|^2+\int Z|u|^2\bigg).
 \end{aligned}
\end{equation}
\end{lemma}
\begin{proof}
We take a positive subspace for $\int V|w|^2-\|w\|_{(k)}^2$ of dimension
$N_V(\kappa e^z)$ in the interval coordinates. We impose
$\int w\,d\mu_j^0=0$ for every fast well, losing at most one dimension
per well.

For each active or slow well we put $r_j:=(\int Y_j)w$ in $L^2(\mu_j)$.
At an active well we write $r_j=c_j\xi_j+h_j$ with $\int h_j\,d\mu_j=0$.
This determines $c_j$ since $\int\xi_j\,d\mu_j\ne0$. At a slow well we
put $h_j:=r_j$. With $f_D:=\sqrt{D_\kappa}w$ and $f_R:=\sqrt Rw$, we have
\[
 (-\Delta+k^2)(U+u+V')=\left(\sum_{j\ {\rm active\ or\ slow}}Y_j+D_\kappa+R\right)w .
\]
\step{The contribution of the fast wells}
We test this identity against $w$ and complete the square. With
$v:=U+u+V'-w$ we obtain
\[
 \begin{aligned}
 \int V|w|^2-\|w\|_{(k)}^2
 &=\|U+u+V'\|_{(k)}^2-\|v\|_{(k)}^2
   -\sum_{j\ {\rm active\ or\ slow}}\frac{\|r_j\|_{L^2(\mu_j)}^2}{\int Y_j}
   -\|f_D\|_2^2-\|f_R\|_2^2\\
 &\quad+\sum_{j\ {\rm fast}}\int Y_j |w|^2+\sum_{a_j>100K}\int D_j|w|^2 .
 \end{aligned}
\]
We now explain how the conditions imposed at the fast wells give
rise to the negative term $-\delta E_k(U+u)$. We add and subtract
$\delta E_k(U+u)$. To estimate the positive term we use
$v-V'=U+u-w$ as a trial function in the definition of $E_k$.
Since $q=\gamma\sum_{\rm fast}\mu_j^0$, we obtain
\[
 \delta E_k(U+u)\le 2\delta\|v\|_{(k)}^2+C\delta\gamma^{-C}\|f\|^2
       +C\delta\sum_{\rm fast}\int Y_j|w|^2
\]
by Lemma~\ref{negsub} and $\int C_j\asymp\gamma$.

To estimate the sum over fast wells, we apply Lemma~\ref{summable}
with
\[
 w=(U+u+V'_0)-(v-V'+V'_0).
\]
The reason for using $V'_0$ here is that $(-\Delta+k^2)V'_0=0$
on the union $E$ of the disks $B(x_j,1/a_j)$ about the fast centers.
In fact, the active and slow cores and $R$ vanish there by (i) and (ii)
of Section~\ref{sec:comparison}. If $j$ is fast, $i$ is active or slow
and $t_i>t_j$, then
$t_i/t_j\le e^{2e^{-K}}$ and the separation of the centers suffices.
Thus $s=(-\Delta+k^2)(U+u+V'_0)$ on $E$ comes only from the active tails.
By their density bound, Cauchy--Schwarz and $\sum_{i\ {\rm active}}e^{-|y-x_i|}\le C$,
\[
 |s(y)|^2\le Ce^{-1/\gamma}\sum_i|c_i|^2 L(a_i|y-x_i|)^2
 \qquad(y\in E).
\]
Thus $\|s\|_{L^2(E)}^2\le Ce^{-1/\gamma}\|\mathcal U_*c\|^2$.
For the gradient term in \eqref{fastcorebound} we use
\[
 \|\sqrt\omega\,\nabla U\|_2
 \le \|\mathcal U_*c\|+C\gamma^{-C}\|Dc\|
\]
by \eqref{cubes} and $\omega\le2$. Applying Lemma~\ref{negsub}
to $V'$ and $V'-V'_0$, we therefore obtain
\[
 \sum_{\rm fast}\int Y_j|w|^2
 \le C\nu\|v\|_{(k)}^2+e^{-cK}\|f\|^2+
 e^{-c/\gamma}\big(\|\mathcal U_*c\|^2+\|Dc\|^2+\|u\|_{(k)}^2\big).
\]
Since $w-u=U+V'-v$, the last term on the right side of \eqref{res}
is at most
$e^{-cK}\big(\|\mathcal U_*c\|^2+\|Dc\|^2+\|f\|^2+\|v\|_{(k)}^2\big)$.
It is important here that $u$ cancels. An error of order
$e^{-cK}\|u\|_{(k)}^2$ could be too large when $T$ is much larger than $K$,
since we have only $\tau\|u\|_{(k)}^2/10$ at our disposal.

Collecting the errors, we bound the coefficients of $\|v\|_{(k)}^2$
and $\|f\|^2$, respectively, by
\[
 2\delta+C\nu(1+C\delta)+Ce^{-cK}
 \qquad\text{and}\qquad C\delta\gamma^{-C}+Ce^{-cK}.
\]
For small $\nu$ and then small $\gamma$ the first is at most $1/2$,
so this error is absorbed by the negative square. By \eqref{absorbfree}
the second is smaller than $cd/2$, where $cd$ is the coefficient
for the slow wells in Lemma~\ref{negsub}. Thus at least half of each
negative term in that lemma remains.

\step{The remaining quadratic form}
For $h=(-\Delta+k^2)^{-1}s$ the minimizer defining $E_k(h)$ is
$h-G_{k,q}s$ by the Euler--Lagrange equation. Thus
\[
 \|h\|_{(k)}^2-\delta E_k(h)
 =\langle s,\big((1-\delta)(-\Delta+k^2)^{-1}+\delta G_{k,q}\big)s\rangle .
\]
Applying this identity with $s=\sum_i c_i f_i+s_R$ gives
\[
 \begin{aligned}
 \|U+u\|_{(k)}^2-\delta E_k(U+u)
 &=\|U\|_{(k)}^2-\delta E_k(U)
   +2\re\left\langle s_R,\sum_i c_i u_i^\delta\right\rangle\\
 &\quad +(1-\delta)\|u\|_{(k)}^2+\delta\langle s_R,G_{k,q}s_R\rangle .
 \end{aligned}
\]
We keep the mixed term in this form because the available
$(\alpha^2-1)\|u\|_{(k)}^2=\tau\|u\|_{(k)}^2/10$ need not cover a cost of
order $\delta\|u\|_{(k)}^2$.

We now replace $U$ by $U_*c$ in $E_k(U)$. Since $k\ge e^{-d}$ and $E_1(h)\le\|h\|_{H^1}^2$,
the triangle inequality for $E_1^{1/2}$ gives
\[
 E_k(U)\ge e^{-2d}E_1(U)\ge e^{-2d}\left(\tfrac12 E_1(U_*c)-\|U-U_*c\|_{H^1}^2\right).
\]
Thus, for $\eta_1\le e^{-2d}/2$, we obtain
$\delta E_k(U)\ge c^*Fc-C\gamma^{-C}\delta\|Dc\|^2$ by \eqref{cubes}.

\step{Eliminating $f$}
We multiply by $2\pi$. For each component of $f$ we divide the
remaining negative term between the couplings to the scalars and
to the exterior. For the couplings to the scalars
we complete the squares. The terms between distinct wells and the
terms involving $f_D$ cost at most
\[
 C\|Nc\|^2+(C/d)\|Pc\|^2+C\sum_i I_i|c_i|^2
\]
by the definitions of $N,P$ and Lemma~\ref{innercost}. Within each
active well the coupling of $c_i\xi_i$ to $h_i$ costs at most
$Ce^{-c/\gamma}|z_i-z|^2|c_i|^2$ by Lemma~\ref{normalize}.
Thus all errors in $\|Dc\|^2$ have coefficient at most
$C(\gamma^{-C}\delta+e^{-cK})\le C\gamma^2\sqrt\delta$ by \eqref{absorbfree}.
Hence Lemma~\ref{normalize} leaves $-\eta_2\sqrt\delta\|Dc\|^2$.

For the couplings to the exterior we complete the squares in the
same way, subtracting a constant from $u$ at each active well since
$\int h_j\,d\mu_j=0$ there. By Lemma~\ref{negsub} the cost is at most
\[
 C\left(\gamma\sum_{\rm active}\inf_a\int|u-a|^2\,d\mu_j
 +\frac1d\sum_{\rm slow}\int|u|^2\,d\mu_j+\int D_\kappa|u|^2\right).
\]
Together with $2\pi\sum_{a_j>100K}\int D_j|w|^2$ from the first step,
this is bounded by $C_d$ times the left side of \eqref{res}.
We choose $\eta$ so small that $C_d\eta\le1/100$ and then $C_Z$
large enough that $C/C_Z\le\eta/2$ in the proof of Lemma~\ref{residual}.
We have already estimated the last term on the right side of \eqref{res}.
Since $e^{-c/\gamma}=o(\tau)$ uniformly for $T\le\gamma^{-1/2}$,
the remaining exterior costs are covered by
$\tfrac12\int\theta |f_R|^2+\int Z|u|^2+(\alpha^2-1)\|u\|_{(k)}^2$,
leaving half the weight $\theta$ for Section~\ref{sec:trace}.
Thus $2\pi(\int V|w|^2-\|w\|_{(k)}^2)$ is bounded above by \eqref{realform}.
Consequently the linear map $w\mapsto(c,f_R)$ is injective on the
chosen positive subspace after imposing the conditions $\int w\,d\mu_j^0=0$ at the
fast wells, and \eqref{realform} is positive definite on its image.
The min--max principle proves the claim.
\end{proof}

For later use we note that \eqref{cubes} and $E_1(w)\le\|w\|_{H^1}^2$
give
\begin{equation}\label{fastF}
\|F\|\le C\gamma^{-C}\delta,\qquad F_{ii}=\eta_1\delta e_{i\ell}.
\end{equation}

\section{The exterior on a spectral interval}\label{sec:trace}
We now write a single quadratic form for the active wells and the
exterior. If we omit the coupling between them, the count for the
exterior can be estimated in terms of $N_X$ and $N_{4Z}$. We will
then treat the coupling to the exterior and the interaction between
active wells by the same expansion in Section~\ref{sec:sum}.

\subsection{A radial cutoff}
For each active well with index $i$ we put $v_i(y):=(t_i/\kappa)|y-x_i|$ in the coordinates
$y=\kappa x$. If $L_i<T$, we take $\chi_i$ to be a smooth function of $v_i$,
zero for $v_i\le L_i-1$ and one for $v_i\ge L_i$, with $0\le\chi_i\le1$
and uniformly bounded first two derivatives. We put $\chi_i:=0$ if $L_i=T$.

We put $\rho:=\sqrt{\re(k^2)}$. On a unit square at distance $D'\ge5$
from $x_i$, for $|\re z|,|\im z|\le3d$,
\[
 \|G_{k,q}f_i\|_\infty+\|\nabla G_{k,q}f_i\|_2\le C L(\rho D').
\]
Indeed, let $v:=G_{k,q}f_i$. Since $(-\Delta+k^2+q)v=f_i$,
Kato's inequality \cite[Lemma~A]{Kato} gives
\[
(-\Delta+\rho^2+q)|v|\le|f_i|
\]
in the sense of distributions. Since $q\ge0$, we obtain
$|v|\le(-\Delta+\rho^2)^{-1}|f_i|$, and the proof of
Lemma~\ref{boundsui} gives the first bound.
For the second bound we test the equation for $v$ against
$v$ times a squared cutoff and take real parts, using
again that $q\ge0$.

\begin{lemma}[Localization of the mixed term]\label{away}
In \eqref{realform} we obtain an upper bound by replacing
$u_i^\delta$ by $\chi_i u_i^\delta$ and $1-\theta/2$ by $1-\theta$,
and adding $c^*\Gamma_{\rm ext}c$. Here $\Gamma_{\rm ext}\ge0$ is diagonal, independent
of $z$ on each interval, and
\begin{equation}\label{awaycost}
 \sum_\ell\kappa^{2\gamma}\tr\Gamma_{\rm ext}
 \le e^{-cK}\HH+e^{-cT}\mathcal I(R).
\end{equation}
\end{lemma}
\begin{proof}
Every point of $\{R>0\}$ has distance at least $K/2$ from each active center.
There $|u_i^\delta(y)|\le Ce^{-3|y-x_i|/4}$, and
$\sum_i e^{-|y-x_i|/2}\le C$ by separation. By Cauchy--Schwarz,
using $\tfrac12\int\theta |f_R|^2$ to estimate the mixed term, we may take
\[
 (\Gamma_{\rm ext})_{ii}:=C\int_{\{\chi_i<1\}}
             e^{-|y-x_i|}\frac{R(y)}{\theta(y)}\,dy .
\]
In the original coordinates each $i$ occurs on at most five intervals,
with $\kappa\asymp p_i\asymp t_i$. Where $R>0$ and $\chi_i<1$ we have
$V=R>\max_j H_j$ and $t_i|x-x_i|\ge K$. If $t_i|x-x_i|<T$,
then $x\in V_i\subset\Omega$ and $\theta\ge e^{-a_0 K}$.
Thus by \eqref{prof} the left side of \eqref{awaycost} is bounded by
\[
 C\gamma^{-1}\left(e^{(a_0-c)K}\int_\Omega R^{\gamma+1}
                   +e^{(a_0-c)T}\int R^{\gamma+1}\right).
\]
This gives \eqref{awaycost} by \eqref{absorbfree}.
\end{proof}

\subsection{The coupling across the circle}
We put $H:=\diag(-\Delta,-\Delta+q,-\Delta)$ on three copies of $L^2(\R^2)$
and take
\[
 g:=\big(\sqrt{\alpha^2-\delta-1/4},\sqrt\delta,1/2\big)^t,\qquad
 b:=\big((1-\delta)/g_1,\sqrt\delta,0\big)^t .
\]
Thus $|g|=\alpha$ and $g^t(H+k^2)^{-1}b f_i=u_i^\delta$. We use
the third component to keep the term $\int Z|u|^2$ in \eqref{realform}
unchanged when we complete a square below.
For each active index $i$ we put $w_i:=\chi_i(H+k^2)^{-1}b f_i$
and denote by $\mathbf e_i$ the corresponding coordinate vector in the
space of active scalars. We put
\[
 B(z)\mathbf e_i:=\sqrt{2\pi}\,(H+k^2)w_i,\qquad
 \wt B(z)\mathbf e_i:=e^{(e^z-a_i)L_i/a_i} B(z)\mathbf e_i.
\]
We write $\|\cdot\|_{\mathfrak S_j}$ for the Schatten norm of order $j$.
The exponential in the definition of $\wt B(z)\mathbf e_i$ removes the
principal dependence on $z$ of the kernel on the circle $v_i(y)=L_i$.
This exponential equals one at the pole $z_i$.

\begin{lemma}[Estimates on the coupling]\label{summedcols}
On $|\re z|,|\im z|\le3d$ the map $B$ is analytic with $\|B\|\le Ce^{-cK}$.
Moreover,
\begin{equation}\label{oneside}
 \begin{aligned}
 &\sup_{|x|\le 2d}\sum_{m=0}^2\|\wt B^{(m)}(x)\mathbf e_i\|
       \le C\ind_{\{L_i<T\}}e^{-L_i},\\
 &\sum_\ell\kappa^{2\gamma}\sup_z\|B(z)\|_{\mathfrak S_3}^3
       \le e^{-cK}\B .
 \end{aligned}
\end{equation}
\end{lemma}
\begin{proof}
It suffices to consider the active wells for which $L_i<T$, since
$B(z)\mathbf e_i=0$ when $L_i=T$. Since $q$ commutes with $\chi_i$,
\[
 B(z)\mathbf e_i/\sqrt{2\pi}
 =\chi_i b f_i+[-\Delta,\chi_i](H+k^2)^{-1}b f_i .
\]
The first term contains only the contribution of the tail of $f_i$, which is exponentially small even after
multiplication by $e^{3|y-x_i|}$. In particular $B(z)\mathbf e_i$ is analytic
with values in $L^2$. The commutator is supported in $O(L_i)$ unit
squares at distance
$D'=L_i/a_i+O(1)$ from $x_i$, since $|\log(p_i/t_i)|\le e^{-K}$ and
$L_i e^{-K}\le T e^{-K}\le\gamma^{M-1/2}$.
On each square the first component of the commutator term has $L^2$ norm bounded by
$C L((\re k)D')$ by Lemma~\ref{boundsui}, and the second by
$C\sqrt\delta L(\rho D')$. Since $D'\asymp L_i$, we have
$L_i L((\re k)D')^2\le Ce^{-2(\re k)D'}$ and similarly for $\rho$.
For $|\im z|\le c/T$,
$(\re k-\rho)D'=O(1)$. Thus the first component of $\wt B(z)\mathbf e_i$ has
norm at most $Ce^{-L_i}$ on the whole rectangle and the second at
most $C\sqrt\delta e^{-L_i}$ on this strip. Cauchy's estimates on
disks of radii $c d$ and $c/T$, respectively, give the first bound
in \eqref{oneside}, since $\sqrt\delta T^2\le\gamma^{A/2-1}\le1$.

On the rectangle $|\re z|,|\im z|\le3d$ we have $\rho\ge .9a_i$. Even after multiplication
by $e^{2L_i/3}$ the norm of column $i$ on a unit square at distance $D'$
is at most $Ce^{-cK-cD'}$. Schur summation over squares and active
centers gives $\|B\diag(e^{2L_i/3})\|\le Ce^{-cK}$. Consequently
\[
 \|B\|_{\mathfrak S_3}^3\le Ce^{-cK}
 \sum_{i\ {\rm active}:L_i<T}e^{-2L_i}.
\]
Each well is active on at most five spectral intervals, with $\kappa\asymp t_i$.
The definition of $\B$ now gives the second bound in \eqref{oneside}.
\end{proof}

\subsection{The quadratic form for the active wells and the exterior}
We denote by $N_*,P_*$ the maps obtained by evaluating column $i$
of $N$ at $z_i$ and of $P$ at $\max(-d,\min(d,z_i))$. The latter choice
keeps a fixed gap from the slow wells. For $|x|\le d$ both points
are at distance at most $|x-z_i|$ from $x$. Thus \eqref{columnformula}
and Lemma~\ref{negsub} give
\begin{equation}\label{fixedcouplings}
 \|(N(x)-N_*)c\|+\|(P(x)-P_*)c\|\le Ce^{-cK}\|D(x)c\|.
\end{equation}
By \eqref{absorbfree}, the square of this error is absorbed by
$\eta_2\sqrt\delta\|Dc\|^2$ in \eqref{realform}. We therefore have
$M_0+\Gamma_{\rm ext}-\eta_2\sqrt\delta D^2\le D+Q-2\pi F+\Gamma$ with
\begin{equation}\label{fixedgamma}
 \Gamma:=\Gamma_{\rm ext}+Ce^{-cK}\mathcal U_*^*\mathcal U_*+
 C_d\big(N_*^*N_*+P_*^*P_*+\diag(I_i)\big).
\end{equation}

We put $\mathcal A:=H-(1-\theta)^{-1}Rgg^t-4Ze_3e_3^t$, where
$e_3:=(0,0,1)^t$, and set
\[
 \mathbb D:=D\oplus(-\mathcal A-e^{2z}),\qquad
 \mathbb Q:=\begin{pmatrix}Q&B(\bar z)^*\\ B(z)&0\end{pmatrix},\qquad
 \mathbb M:=\mathbb D+\mathbb Q+((\Gamma-2\pi F)\oplus0).
\]
For real $z$ we use these operators in the sense of quadratic forms
with exterior variable in $H^1(\R^2;\mathbb C^3)$. For a sum of wells
we have $B=0$ and $\mathcal A=H\ge0$, so we can omit the exterior.

\begin{lemma}[Including the exterior]\label{eliminate}
For real $|x|\le d$ we have
\begin{equation}\label{sch}
 \begin{aligned}
 N_V(\kappa e^x)\le{}&\#\{\text{fast}\}+\nn(D(x))+N_X(\kappa e^x)+N_{4Z}(\kappa e^x)\\
 &+\nn(\mathbb M(x))-\nn(\mathbb D(x)).
 \end{aligned}
\end{equation}
\end{lemma}
\begin{proof}
In Lemma~\ref{reduced} we set $z=x$ and apply Lemma~\ref{away}.
We put $v:=(H+k^2)^{-1}g s_R+\sum_iw_i c_i$.
Then $v_3=u/2$ and $g^tw_i=\chi_i u_i^\delta$. Since
$g^t(H+k^2)^{-1}g=(\alpha^2-\delta)(-\Delta+k^2)^{-1}+\delta G_{k,q}$,
the mixed term and the two resolvent terms in parentheses in
\eqref{realform}, after the cutoff, add up to
\[
 2\re\langle s_R,g^t v\rangle
 -\big\langle v-\textstyle\sum_iw_i c_i,(H+k^2)
       (v-\textstyle\sum_iw_i c_i)\big\rangle .
\]
We complete the square in $f_R$, using $s_R=\sqrt R f_R$, to obtain
\[
 2\re\langle s_R,g^t v\rangle-\|\sqrt{1-\theta} f_R\|^2
 \le\int\frac R{1-\theta}|g^t v|^2 .
\]
We expand the form of $-(H+k^2)$ and drop the nonpositive term quadratic in
$\sum_i w_i c_i$. Thus with $h:=\sqrt{2\pi}\,v$ the form
\eqref{realform} is bounded above by
\[
 c^*(D+Q-2\pi F+\Gamma)c+2\re\langle h,Bc\rangle
 -\langle h,(\mathcal A+k^2)h\rangle .
\]
This is the form of $\mathbb M$ on $(c,h)$. In particular, the map
$(c,f_R)\mapsto(c,h)$ is injective on every subspace on which
\eqref{realform} is positive definite.

Finally, dropping $q\ge0$ and using $4Ze_3e_3^t\le4Z I$ on the plane
spanned by $g,e_3$, we see that
\[
 \nn(\mathbb D)-\nn(D)=\nn(-\mathcal A-k^2)
 \le N_X(\kappa e^x)+N_{4Z}(\kappa e^x).
\]
Indeed, in a basis starting with $g/\alpha$ the two potentials are
$X=\alpha^2R/(1-\theta)+4Z$ and $4Z$, and the orthogonal complement
contributes nothing. Together with the preceding comparison of
positive subspaces this proves \eqref{sch}.
\end{proof}

\section{Sums of interactions between different wells}\label{sec:offsum}
We compare $D+Q$ with the interaction matrix \eqref{interactionmatrix}
of the active wells. The diagonal entries agree since
$z_i-z=\log(p_i/(\kappa e^z))$. We will need the comparison of the
off-diagonal entries and their derivatives to determine the sign of
the interaction in Section~\ref{sec:sum}. To sum the errors we put
\[
 G:=\sum_i p_i^{2\gamma} e_i+\sum_{i<j:s_{ij}\le4d}\min(p_i,p_j)^{2\gamma} L(v_{ij})^2 .
\]
In the case of a sum of wells we take $D':=0$ and in the general case we take
$D':=\sum_i d_i$.

\begin{lemma}[Coupling of two active wells and its derivative]\label{derivpair}
For distinct active wells $i$ and $j$, we denote by $D_{ij}$ the distance
between their centers in the coordinates $y=\kappa x$. On
$|\re z|,|\im z|\le3d$ the entry $Q_{ji}$ and the block of $N$ mapping
$c_i$ to the $j$th component of $Nc$ have norms at most $CL((\re k)D_{ij})$,
with a further factor $e^{-c/\gamma}$ for $N$.
On the real segment between $z_i$ and $z_j$ we also have
\[
 Q_{ij}=(1+O(\sqrt\delta))K_0(kD_{ij}),\qquad
 Q_{ij}'=-(1+O(\sqrt\delta))kD_{ij}K_1(kD_{ij}).
\]
\end{lemma}
\begin{proof}
For $l=i,j$ we have $\int f_l=1+O(\sqrt\delta)$,
$\int\partial_z f_l=O(\sqrt\delta)$ and
\[
 \int |y-x_l|e^{3|y-x_l|}
       \big(|f_l(y)|+|\partial_z f_l(y)|\big)\,dy\le e^{-c/\gamma}
\]
by Lemma~\ref{normalize} and the bounds on the cores and tails.
For displacements of length at most $D_{ij}/4$ we integrate the
derivatives along the corresponding line segments, using
$K_0'=-K_1$ and $(tK_1)'=-tK_0$. For larger displacements we use the pointwise tail
bound and integrability of $K_0^2$. At well $j$, the projection onto
$\{h\in L^2(\mu_j):\int h\,d\mu_j=0\}$ annihilates constants.
Subtracting the value at $x_j$ thus gives the extra factor for $N$.
\end{proof}

\begin{lemma}[Summable interaction errors]\label{interact}
For the maps in \eqref{fixedcouplings} and Lemma~\ref{negsub},
\begin{equation}\label{offsum}
 \sum_\ell\kappa^{2\gamma}
 \left(\sup_z\|Q(z)\|_{\mathfrak S_3}^3+
  \|N_*\|_{\mathfrak S_2}^2+\|P_*\|_{\mathfrak S_2}^2\right)
 \le e^{-cdK}(G+D').
\end{equation}
The supremum is over $|\re z|,|\im z|\le3d$.
\end{lemma}
\begin{proof}
\step{Two active wells}
By Lemma~\ref{derivpair} and $a_iD_{ij}\ge v_{ij}$, column $i$ of $N_*$
has squared norm at most $Ce^{-c/\gamma}\sum_{j\ne i} L(v_{ij})^2$,
summed over the other active wells. If there are at least two active
wells, let $r_i:=\min_{j\ne i}D_{ij}$ among them. Since
$|Q_{ji}|\le Ce^{-.98D_{ij}}$, Schur summation gives
$\|Q\diag(e^{3r_i/4})\|\le Ce^{-cK}$. As in Lemma~\ref{summedcols},
\[
 \|Q\|_{\mathfrak S_3}^3
 \le Ce^{-cK}\sum_i e^{-9r_i/4}
 \le Ce^{-cK}\sum_{i<j\ {\rm active}}L(v_{ij})^2 ,
\]
since $v_{ij}\le e^{2d}D_{ij}$ and $2e^{2d}<9/4$. Each pair occurs
at most five times, with $s_{ij}\le4d$ and $\kappa\asymp p_i\asymp p_j$.

\step{An active well and a slow well}
We fix a slow well $j$. With $x,x_i,x_j$ in the original coordinates,
we use
$y:=p_j(x-x_j)$, $Y(y):=p_j^{-2}Y_j(x_j+y/p_j)$, so $k_1(Y)=1$.
For each active well $i$ we put
\[
 r:=p_i/p_j>1,\quad s:=\log r,\quad \eta_i:=p_j(x_i-x_j),\quad
 v:=|\eta_i|=v_{ij},\quad t:=r|y-\eta_i|=p_i|x-x_i|.
\]
At the point $z$ used for column $i$ of $P_*$ we have
$\lambda:=e^z/a_i\ge e^{-d}$ and $r\lambda=e^z/a_j\ge e^d$.
The distance to the active center in the coordinates of the spectral
interval is $t/a_i$. Thus by Lemma~\ref{boundsui} and Sobolev embedding
near that center, $|u_i|\le C\gamma^{-C}e^{-\lambda t}$.
Since $\int Y\asymp\gamma$ and
$\kappa\asymp p_i$, the squared norm of the $j$th component of this
column, including the interval weight, is at most
\[
 C\gamma^{-C}p_j^{2\gamma}\int Y(y)r^{2\gamma}e^{-2\lambda t}\,dy .
\]
On the core of $j$ we have $t\ge K/2$ by (i) of
Section~\ref{sec:comparison}. Indeed, if $t_i<t_j$, then
$t_i/t_j\ge e^{-2e^{-K}}$ since $p_i>p_j$, and we use the separation
of the centers and the radius of the core. For a sum of wells we have
$t\ge K+8\gamma s$ by \eqref{puredistance} since $x_i\in\supp C_i$.

In the general case we first consider the part of the core with
$Y^\gamma>C_0$ for a large fixed $C_0$. Here $V(x)=p_j^2Y(y)>\max_l H_l(x)$,
so by \eqref{prof} and the fact that each $i$ is active at most five times,
\[
 \sum_{\ell:\,j\ {\rm slow}}\sum_{i\ {\rm active}}r^{2\gamma}e^{-2\lambda t}
 \le 5\sum_{i:p_i>p_j} r^{2\gamma}e^{-t}
 \le C\gamma^{-1}e^{-cK}Y^\gamma .
\]
Since $\mathcal I(Y)\le5$ by (i) and the tail bound, the ground state
$u$ in \eqref{youngdef} is uniformly bounded. Thus $Y>2u^{2/\gamma}$
here, so \eqref{youngdef} gives
$\mathcal I(Y\ind_{\{Y^\gamma>C_0\}})\le C\gamma^{-1}(\mathcal I(Y)-1)$.
As $p_j^{2\gamma}(\mathcal I(Y)-1)=d_j$, this costs at most
$Ce^{-cK}D'$ after summing over $j$.

For all remaining contributions we use
\[
 r^{2\gamma}e^{-2\lambda t}
 \le C e^{-2\gamma s}e^{-(2+d)|y-\eta_i|-cdt}
 \le C_d e^{-2\gamma s}L(v)^2e^{3|y|-cdt}.
\]
Indeed, $|y-\eta_i|=t/r$. For $r\le3$ we have $r^{4\gamma}\le C$
and $2\lambda-(2+d)/r\ge d/r\ge d/3$ since $r\lambda\ge e^d$.
For $r>3$ we use $r^{4\gamma}\le Ce^{t/2}$. For a sum of wells
the additional separation in \eqref{puredistance} gives
\[
 r^{4\gamma}=e^{4\gamma s}\le e^{(t-K)/2}.
\]
In the general case $V(x)=p_j^2Y(y)>H_i(x)$ wherever $C_j(x)>0$,
so $r^{2\gamma}\le Ce^{C\gamma t}Y(y)^\gamma$ with $Y(y)^\gamma\le C_0$
on the remaining part of the core. Where $\sigma_j(x)>0$ we have
$H_j(x)\ge H_i(x)$, so $r^{2\gamma}\le Ce^{C\gamma t}$.
Thus $r^{4\gamma}\le Ce^{t/2}$ for small $\gamma$.
The first inequality now follows from $2e^{-d}-1/2-(2+d)/3>d/3$.
The second follows from $v\le |y-\eta_i|+|y|$ and $(1+v)e^{-dv}\le C_d$.

On the core we have $|y|\le1$ and $t\ge K/2$, and on the tail
$Y(y)\le e^{-1/(2\gamma)}e^{-10^4|y|}$. For $s\le4d$ integration
therefore gives, including the interval weight, at most
$Ce^{-cdK}p_j^{2\gamma} L(v)^2$ per pair, which we sum using $G$.
For $s>4d$ the second bound in \eqref{gain} gives
$e^{-2\gamma s}L(v)^2\le C\gamma^{-1}e^{-\gamma s}e_j$.
At fixed $y$ the sum of $e^{-cdt/2}$ over $i$ in each dyadic class
of $r$ is bounded by $C_d$ by Lemma~\ref{packing}. The factor
$e^{-\gamma s}$ sums over these classes at a cost $O(\gamma^{-1})$.
The remaining factor $e^{-cdt/2}$ on the core and the density bound
on the tail thus give at most $Ce^{-c'dK}p_j^{2\gamma}e_j$
after integration and summation over the intervals, by
\eqref{absorbfree}. Summing over $j$ gives \eqref{offsum}.
\end{proof}

\section{Integration of the counting function}\label{sec:sum}
We can now prove Propositions~\ref{spectral} and~\ref{pure}. We choose $\chi_0$
to be smooth, nonnegative, supported in $(-.55,.55)$ and such that its
integer translates sum to one. We recall that $\ell\in d\mathbb Z$
and $\kappa=e^\ell$. On the interval centered at $\ell$ we write the
spectral parameter as $\kappa e^x$ and put $w(x):=e^{2\gamma x}\chi_0(x/d)$.
The counting formula of Section~\ref{sec:variation} gives
\[
 \mathcal S_\infty(V)=2\gamma\sum_{\ell\in d\mathbb Z}\kappa^{2\gamma}
 \int_{\R}w(x)N_V(\kappa e^x)\,dx .
\]
We first estimate the integral for a single $\ell$, leaving out the
factor $2\gamma\kappa^{2\gamma}$.

\subsection{The first two terms of the expansion}
The first line of \eqref{sch} gives the contributions of the $p_i$
and the two exterior operators. We now estimate the integral of the
difference of counts in the second line.
For a scalar function $h$ we write $h[a,b]:=(h(a)-h(b))/(a-b)$ with
$h[a,a]:=h'(a)$.

\begin{lemma}[Expansion of the integrated eigenvalue count]\label{expand}
The integral against $w(x)\,dx$ of
$n_+(\mathbb M(x))-n_+(\mathbb D(x))$ is bounded above by
\begin{equation}\label{tracefinal}
 \begin{aligned}
 &-2\pi\sum_i w(z_i)F_{ii}+\sum_{i<j}(wQ_{ij}^2)[z_i,z_j]
 +C_d\tr\Gamma+C_d\sum_{i\ {\rm active}:L_i<T}e^{-2L_i}\\
 &\quad +C_d\sup_z\left(
 \|\mathbb Q(z)\|_{\mathfrak S_3}^3+
  (\|\mathbb Q(z)\|+\|F\|)\tr F\right).
 \end{aligned}
\end{equation}
The sums here are over active wells and the supremum is over
$|\re z|,|\im z|\le3d$. Terms with vanishing weight
are omitted before evaluation at each endpoint.
\end{lemma}

\begin{proof}
We first restrict the exterior variable in both forms to a
finite-dimensional subspace of $H^1(\R^2;\mathbb C^3)$, equipped
with the $L^2$ inner product. We keep the same notation for the
resulting matrices. This restriction can only decrease the norms
of $\mathbb Q$ in \eqref{tracefinal} and leaves the other terms
on the right unchanged.

It suffices to prove the estimate for these matrices. Indeed, along
an increasing sequence of subspaces with dense union in $H^1$, both
counts increase to their original values by the variational principle.
Setting all active coefficients equal to zero leaves the same exterior
form in both cases. Thus on the support of $w$ both counts are bounded
by the number of active wells plus $\nn(-\mathcal A-e^{-2d})$ for the
full exterior operator. This number is finite by the proof of
Lemma~\ref{eliminate}, so we may pass to the limit under the integral.

\step{Expanding the logarithm}
We add $\mathbb Q$, $-2\pi F$ and $\Gamma$ successively to $\mathbb D$,
extending $F,\Gamma$ by zero. At each step we put $D_t:=D_0+tH'$,
$0\le t\le1$, where $D_0$ is the initial matrix and $H'$ is the
matrix being added. We have $\im D_t\le-y/2$ for $z=x+\ii y$,
$|x|\le d$, $0<y\le d$.
Indeed, $\im e^{2z}\ge y$ there, and $\|\im\mathbb Q(z)\|\le Ce^{-cK}y$
by Lemmas~\ref{negsub} and~\ref{summedcols}, reflection and Cauchy's estimate.
We extend $w$ by its Taylor polynomial in $\ii y$ through degree three,
times a smooth even cutoff in $y$ equal to one near zero and supported
in $|y|<d$. The resulting function $\wt w$ satisfies
$|\bar\partial\wt w|\le C_d |y|^3$, where
$\bar\partial:=(\partial_x+\ii\partial_y)/2$.

The change in the integrated count along each segment is
\[
 \frac1\pi\iint\bar\partial\wt w(z)\int_0^1
              \tr(D_t^{-1}H')\,dt\,dx\,dy .
\]
Indeed, for $y>0$ the eigenvalues of $D_t$ lie in the lower half-plane.
Taking their arguments in $(-\pi,0)$, we see that the inner integral
equals $\tr\log D_1-\tr\log D_0$. On approaching the real axis from
above, each negative eigenvalue contributes $-\pi$ to the imaginary
part of the corresponding trace and each positive one contributes zero.
Thus the imaginary part of the difference tends to
$\pi(\nn(D_1)-\nn(D_0))$ away from the isolated zeros of the two
determinants. Green's formula in the two half-planes gives the claim
since the boundary values are complex conjugates and the logarithmic
singularities are locally integrable.

Since $\|D_t^{-1}\|\le2/|y|$ and $\Gamma,F\ge0$, adding $\Gamma$ costs
at most $C_d\tr\Gamma$. When adding $-2\pi F$, we use the resolvent
identity to obtain
\[
 \big|\tr\big((D_t^{-1}-\mathbb D^{-1})F\big)\big|
 \le C |y|^{-2}(\|\mathbb Q\|+\|F\|)\tr F .
\]
The term with $\mathbb D^{-1}$ gives the first term of
\eqref{tracefinal} by Cauchy's formula in the form
\[
 \frac1\pi\iint \frac{\bar\partial\wt w(z)}{a-z}\,dx\,dy=w(a)
 \qquad(a\in\R).
\]
For the addition of $\mathbb Q$ we have $\tr(\mathbb D^{-1}\mathbb Q)=0$.
We apply the resolvent identity twice and use H\"older's inequality
for Schatten norms to obtain
\[
 \int_0^1\tr(D_t^{-1}\mathbb Q)\,dt
 =-\tfrac12\tr(\mathbb D^{-1}\mathbb Q\mathbb D^{-1}\mathbb Q)
 +O\big(|y|^{-3}\|\mathbb Q\|_{\mathfrak S_3}^3\big).
\]
The bound on $\bar\partial\wt w$ makes all these errors integrable.
Each pair occurs twice in the trace. For two active wells the
corresponding term is
\[
 -\frac{Q_{ij}^2}{(z_i-z)(z_j-z)}
 =\frac{Q_{ij}^2}{z_i-z_j}
       \left(\frac1{z_i-z}-\frac1{z_j-z}\right)
 \qquad(z_i\ne z_j).
\]
Since $Q_{ij}^2$ is analytic, Cauchy's formula gives
$(wQ_{ij}^2)[z_i,z_j]$, including the derivative when $z_i=z_j$.

\step{Pairs containing an exterior eigenvalue}
We fix an active index $i$ and put $a:=z_i$. Let $P_\lambda$ denote
the spectral projections of the matrix of $-\mathcal A$ on the chosen
subspace. The other pairs give the terms
\[
 -\frac{\mathbf e_i^* B(\bar z)^* P_\lambda B(z)\mathbf e_i}
 {(a-z)(\lambda-e^{2z})}.
\]
Suppose first that $\lambda=e^{2b}\ne e^{2a}$. The poles at $a$ and
$b$ give, respectively, the two terms
\[
 \frac{w(a)\|P_\lambda B(a)\mathbf e_i\|^2}{e^{2a}-\lambda}
 -\frac{w(b)\|P_\lambda B(b)\mathbf e_i\|^2}{2\lambda(a-b)} .
\]
Here the factor $2\lambda$ comes from differentiating $e^{2z}$ at
$b$. We omit a term if its pole lies outside the support of $w$.
For $\lambda\le0$ only the first term occurs.

To see the cancellation as $b\to a$, we write the sum as a divided
difference in the variable $t=e^{2x}$. We also separate the exponential
factor in $B(x)\mathbf e_i$ as in Section~\ref{sec:trace}. We put
\[
 f_\lambda(t):=w(x)\frac{e^{2a}-e^{2x}}{2e^{2x}(a-x)}
        \|P_\lambda\wt B(x)\mathbf e_i\|^2
\]
for $x$ in the support of $w$ and extend by zero. The quotient has
value one at $x=a$ by continuity. Since $e^a=a_i$, the contribution
of $\lambda$ is
\[
 \big(e^{-2(\sqrt t-a_i)L_i/a_i} f_\lambda(t)\big)[e^{2a},\lambda]
 \le f_\lambda[e^{2a},\lambda],
\]
where the product is zero for $t\le0$. Indeed, the exponential is
decreasing and equals one at $e^{2a}$. As $f_\lambda\ge0$, the
inequality follows on either side of $e^{2a}$. For $\lambda=e^{2a}$
we take the limit with the numerator of the integrand fixed. This
is justified by $|\bar\partial\wt w|\le C_d |y|^3$ since the product
of the two inverse denominators is bounded by $C|y|^{-2}$.

By the mean value theorem it remains to bound
\[
 \sum_\lambda\sup_t|f_\lambda'(t)|
 \le\int\sum_\lambda |f_\lambda''(t)|\,dt .
\]
The scalar factor multiplying the squared norm has two uniformly
bounded derivatives on this fixed interval. Thus by orthogonality
of the projections and Cauchy--Schwarz,
\[
 \sum_\lambda |f_\lambda''(t)|
 \le C_d\sum_{m=0}^2\|\wt B^{(m)}(x)\mathbf e_i\|^2
 \le C_d\ind_{\{L_i<T\}}e^{-2L_i}
\]
by \eqref{oneside}. Integrating and summing over $i$ gives
\eqref{tracefinal}.
\end{proof}

\subsection{Summing the intervals}
\begin{lemma}[Sign of the interaction]\label{pairgain}
The divided differences in \eqref{tracefinal} and the favorable
part of the linear term from \eqref{fastF} satisfy
\[
 \sum_\ell\kappa^{2\gamma}\left\{
 \sum_{i<j\ {\rm active}}(wQ_{ij}^2)[z_i,z_j]
-\eta_1\delta\sum_{i\ {\rm active}} w(z_i)e_{i\ell}\right\}
 \le -cG_*-c\gamma\delta G
\]
for any fixed $\eta_1>0$, with $c$ depending on $\eta_1$.
\end{lemma}
\begin{proof}
By \eqref{gain} and the partition of unity, the absolute value of
the negative linear term is bounded below by a constant times
\[
 \delta\sum_i p_i^{2\gamma}e_i
 +\gamma\delta\sum_\ell\kappa^{2\gamma}\sum_{i\ {\rm active}}w(z_i)
          \sum_{j\ {\rm fast}:s_{ij}\le4d} L(v_{ij})^2 .
\]
We use half the first term for the contribution of the $e_i$ to
$c\gamma\delta G$ and the other half for the maxima in
\eqref{simplegain} attained at $s_{ij}>4d$. Indeed,
$\delta e_i\ge c\gamma\delta L(v_{ij})^2/(1+s_{ij})$ for each such pair
by \eqref{gain}, and $(1+v)(1+s)\asymp_d1+(1+v)s$ for $s>d$.

Now let $p_i\le p_j$, $i\ne j$, and put $s:=s_{ij}$ and $v:=v_{ij}$.
For $s\le d$ both wells are active whenever either weight is nonzero.
Since the normalization in Section~\ref{sec:onewell} depends only on
$\kappa e^z$ in the original coordinates, summing over the partition
gives the divided difference of the exponentially weighted squared
coupling at $\log p_i$ and $\log p_j$. This holds also for the derivative
at $s=0$, since the derivatives of the partition sum to zero.
By Lemma~\ref{derivpair} the logarithmic derivative is at most $-cv$.
Thus the improvement is at least
\[
 cp_i^{2\gamma} L(v)^2\frac{1-e^{-cvs}}s
 \ge c' p_i^{2\gamma}\frac{e^{-2v}}{1+(1+v)s},
\]
with the limiting value at $s=0$, since $v\ge cK\ge1$.

For $d<s\le4d$ we first consider the intervals on which $w(z_i)>0$.
On each such interval the well $j$ is active or fast. In the first
case the term at $z_i$ is $-w(z_i)Q_{ij}(z_i)^2/s$, and in the second
we use the sum over fast wells above. Either way
we gain at least $c\gamma\delta w(z_i)L(v)^2$. After summation this
gives $c\gamma\delta p_i^{2\gamma}L(v)^2$. The adverse terms at $z_j$
sum to at most $C_d e^{-cdK}p_i^{2\gamma}L(v)^2$, since
$L(e^s v)\le e^{-dv}L(v)$ and $v\ge cK$. We absorb these by
\eqref{absorbfree}. This proves the claim since $\gamma\delta=\gamma^{A+1}$
and each pair enters the maxima at most twice.
\end{proof}

\begin{proof}[Proof of Propositions~\ref{spectral} and~\ref{pure}]
We integrate \eqref{sch} against $2\gamma\kappa^{2\gamma}w$ and sum over
the intervals. Each fast well contributes one to the count, each slow
well zero and each active well $\ind_{\{x<z_i\}}$ in $\nn(D)$.
Thus the first line gives
$\sum_i p_i^{2\gamma}+\mathcal S_\infty(X)+\mathcal S_\infty(4Z)$.
We estimate the second line by Lemma~\ref{expand}, first leaving out $2\gamma$.
By \eqref{fastF} and Lemma~\ref{pairgain}, the first two terms of
\eqref{tracefinal} give a gain of at least $cG_*+c\gamma\delta G$.

By \eqref{gain}, $\sum_\ell\kappa^{2\gamma}\sum_{i\ {\rm active}}e_{i\ell}\le CG$
since each well is active at most five times, with $\kappa\asymp t_i$.
As $\|\mathbb Q\|\le Ce^{-cK}$, the error involving $\tr F$ therefore
sums to at most $C\gamma^{-C}\delta(e^{-cK}+\gamma^{-C}\delta)G
\le C\gamma^2\delta G$ by \eqref{fastF} and \eqref{absorbfree}.
The remaining errors, including the cubic terms, sum to at most
\[
 e^{-cK}\HH+e^{-cT}\mathcal I(R)+Ce^{-cdK}(G+D')
 + C_d\B+C_d\sum_\ell\kappa^{2\gamma}\sum_{i\ {\rm active}}I_i
\]
by \eqref{awaycost}, \eqref{fixedgamma}, \eqref{cubes}, \eqref{offsum}
and \eqref{oneside}. Here we used the triangle inequality for the
Schatten norm of $\mathbb Q$ and $B(\bar z)=\overline{B(z)}$.
By \eqref{absorbfree}, the gain $c\gamma\delta G$ absorbs both errors
involving $G$. After restoring $2\gamma$, the last sum costs at most
$C_d(\gamma\log^2(1/\gamma)+\beta^2)P_{\rm in}$ by \eqref{inner}.

The constant $C_d$ in this bound is independent of $\beta$ and $\nu$.
Thus we can require $C_d\beta^2\le1/16$ in the choice of $\beta$
in Section~\ref{sec:onewell}. For small $\gamma$ the $I_i$ therefore
cost at most $P_{\rm in}/8$ and the remaining contribution involving
$D'$ is at most $C_d\gamma e^{-cdK}D'\le D'/8$.
We use \eqref{paidcost} to bound $\mathcal S_\infty(4Z)+2\D(X,R)$.
Including the resulting $P_{\rm in}/8$, these terms sum to at most
$D_*/4$ since $D_*=P_{\rm in}+D'$ in the general case. For a sum of
wells $P_{\rm in}=D'=0$. The remaining errors are at most
$e^{-cK}\HH+e^{-cT}\mathcal I(R)+C\gamma\B$ after adjusting $c,C$.
This proves \eqref{target} and, for a sum of wells, \eqref{purebound}.
\end{proof}


\clearpage
\part{Proof of the two key propositions}\label{part:combine}

Our aim in this part is to prove Propositions~\ref{locateprop}
and~\ref{extend}. This is achieved in Sections~\ref{sec:improve}
and~\ref{sec:selection}, respectively. As we have seen in
Section~\ref{sec:reductionmain}, these two propositions imply
Theorem~\ref{almostdecomp} and thereby complete the proof of
Theorem~\ref{main}.

In both proofs we combine the variational estimates from
Part~\ref{part:variation} with the spectral comparison from
Part~\ref{part:spectral}. The main ingredients in the proof of Proposition~\ref{locateprop}
are Propositions~\ref{locatel} and~\ref{almost} from
Part~\ref{part:variation} and Proposition~\ref{pure} from
Part~\ref{part:spectral}. In the proof of Proposition~\ref{extend}
we use Propositions~\ref{locatel} and~\ref{exteriorlemma} from
Part~\ref{part:variation} and Proposition~\ref{spectral} from
Part~\ref{part:spectral}. Apart from a few auxiliary results,
which we will refer to as the need arises, this part can be
read independently of the proofs of these five propositions.

We will prove the following stronger form of
Propositions~\ref{locateprop} and~\ref{extend}.
There are constants $b,\nu,\gamma_0,M_*,c_*>0$ with
$\nu\le1/4$ such that both propositions hold for every
$0<\gamma\le\gamma_0$ and every $J$ satisfying
\begin{equation}\tag{\thepart.1}\label{matchedranges}
	M_*\log(1/\gamma)\le J,\qquad \gamma J^{14}\le c_*,
	\qquad\text{with}\quad \rho:=e^{-1000J}.
\end{equation}
In particular, we may take $J:=M_*\log(1/\gamma)$ for all
sufficiently small $\gamma$.


\section{Location of isolated wells}
\label{sec:improve}

Our goal in this section is to prove Proposition~\ref{locateprop}. Here is a quick guide:
Propositions~\ref{locatel} and~\ref{almost} give us wells accounting for
almost all of $\mathcal I(R)$. Any two are well separated in units of
the shorter of their two lengths. We use Proposition~\ref{pure} to
obtain separation in units of the longer length as well, at the cost
of discarding wells with a small total contribution to $\mathcal I(R)$.

\subsection{Choice of parameters}\label{sec:parameters}
We fix $0<b\le b_0/2$ with $b_0$ from Proposition~\ref{locatel}.
In Proposition~\ref{spectral} we fix $0<d\le10^{-3}$, take
$0<\beta<b/4$ sufficiently small and choose $0<\nu\le1/8$ so that
the comparison holds with constant $2\nu$. With the resulting $M$
we put
\[
 a:=10^{-5},\qquad K:=\frac{aJ}{4M},\qquad T:=C_TJ .
\]
We choose $C_T>41$ so large that $e^{-cT}\le\rho^2$ in \eqref{target}.
We use \eqref{locate} with $b,\nu$ and with $2b,\nu/2$. Choosing
$0<c_*\le1$ with $3000c_*^{1/14}\le c$ for both constants in the
exponent, we have $e^{-c\gamma^{-1/14}}\le\rho^3$ in each case.

By increasing $M_*$ and decreasing $\gamma_0$ we ensure that the range
in \eqref{matchedranges} is nonempty, $K\ge M\log(1/\gamma)$ and
$T\le\gamma^{-1/2}$. Thus \eqref{spectralrange} holds whenever
$(a/2)J\le L_i\le T$. We also ensure that
$C\gamma^{-N}e^{-\lambda J}\le e^{-\lambda J/2}$ for the finitely
many fixed $C,N,\lambda>0$ needed below.


\subsection{Improving the separation of the wells}
\begin{proof}[Proof of Proposition~\ref{locateprop}]
\step{A first collection}
By \eqref{near} and \eqref{locate} with $2b,\nu/2$ and $s=20J$,
\[
 \tfrac34\D(X,R)+\gamma^3e^{-960J}
 \big(\mathcal I(R)-\mathcal W_{20J}(R)\big)
 <(\rho+\rho^3)\mathcal I(R).
\]
Thus $\mathcal I(R)>0$ and $\D(X,R)\le2\rho\mathcal I(R)$.
Since $\rho=e^{-1000J}$, we also have
\[
 \mathcal I(R)-\mathcal W_{20J}(R)
 \le2\gamma^{-3}e^{-40J}\mathcal I(R)\le e^{-2J}\mathcal I(R).
\]
We put $q:=e^{-J/2}$ and apply Proposition~\ref{almost} with
$\eps=q^2$. We obtain wells $Y_i$ satisfying \eqref{first} and
\eqref{pack}. We move each center $x_i$ into $\supp Y_i$.

\step{Applying the comparison for a sum of wells}
We put $W:=\sum_iY_i\le R$. By \eqref{first} and the one-particle
inequality we have
\[
 \mathcal I(X-W)\le\D(X,R)+\mathcal I(R)-\mathcal I(W)
 \le Cq^2\mathcal I(R).
\]
By \cite[(4.88)]{FLW}, the subadditivity of
$t\mapsto t^\gamma$ for $0<\gamma\le1$ and \eqref{fullsum},
we obtain
\[
 \mathcal S_\infty(X)
 \le (1-q)^\gamma\mathcal S_\infty(W/(1-q))
    +q^\gamma\mathcal S_\infty((X-W)/q)
 \le \mathcal S_\infty(W/(1-q))+Cq\mathcal I(R).
\]

We will apply Proposition~\ref{pure} to the functions $Y_i/(1-q)$.
By Lemma~\ref{loweststability} with $p_i:=k_1(Y_i/(1-q))$ we have
\[
 1\le(p_i/t_i)^{2\gamma/(\gamma+1)}\le1+Cq,\qquad
 0\le\log(p_i/t_i)\le Cq/\gamma .
\]
Thus $Y_i/(1-q)$ satisfies \eqref{well} with $b,\nu$.
Indeed, after moving the center the support radius is at most
$2e^{-2b/\gamma}/t_i\le e^{-b/\gamma}/p_i$, the mass and Poincar\'e
bounds hold since we started with $\nu/2$, and
$\mathcal I(Y_i/(1-q))\le(1+q^2)(1-q)^{-1-\gamma}t_i^{2\gamma}
\le2p_i^{2\gamma}$.

To check \eqref{puredistance}, the first bound in \eqref{pack}
suffices if $\gamma|\log(p_i/p_j)|\le2J$ since
$M\log(1/\gamma)+16J\le20J$. Otherwise $|\log(t_i/t_j)|\ge J/\gamma$,
so the ratio of the smaller to the larger of $t_i^{2\gamma},t_j^{2\gamma}$
is at most $e^{-2J}\le\gamma q^2$. The second bound in \eqref{pack}
then gives $\max(p_i,p_j)\dist(\supp Y_i,\supp Y_j)\ge20J e^{|\log(p_i/p_j)|}$,
which suffices as well.

By \eqref{purebound} and the one-particle inequality we now have
\[
 \mathcal S_\infty(X)\le \sum_i p_i^{2\gamma}-c\gamma G_*+Cq\mathcal I(R)
 \le (1+Cq)\mathcal I(R)-c\gamma G_* .
\]
On the other hand, $\mathcal S_\infty(X)>(1-\rho)\mathcal I(R)$
by \eqref{near}. Consequently $\gamma G_*\le Cq\mathcal I(R)$.

\step{Improving the separation}
We discard $Y_i$ if $t_j\ge t_i$ and $t_i|x_i-x_j|\le J/2000$
for some $j\ne i$. Since the centers lie in the respective supports,
the first bound in \eqref{pack} gives $t_j/t_i\ge40000$. The second
bound would contradict $t_i|x_i-x_j|\le J/2000$ if $t_j/t_i\ge e^{J/\gamma}$.
Thus $p_j>p_i$, $v_{ij}\le J/1000$ and $s_{ij}\le2J/\gamma$.
Since $(1+v_{ij})(1+s_{ij})\le C\gamma^{-2}$, the maximum in
\eqref{simplegain} gives a contribution to $\gamma G_*$ of at least
$c\gamma^{A+4}e^{-J/500}t_i^{2\gamma}$. Consequently the discarded
indices contribute at most $C\gamma^{-A-4}e^{J/500}q\mathcal I(R)
\le e^{-J/5}\mathcal I(R)$ to the sum in \eqref{first}.

The remaining centers satisfy the separation in \eqref{locatedmass}.
Thus the disks in \eqref{isolated} are disjoint. Summing over the
remaining indices we obtain
\[
 \sum_i\left(\mathcal I\big(R\ind_{B(x_i,4J/(10^5t_i))}\big)-t_i^{2\gamma}\right)
 \le\mathcal I(R)-\sum_i t_i^{2\gamma}\le2e^{-J/5}\mathcal I(R).
\]
Each summand is nonnegative since the disk contains $\supp Y_i$.
For the wells violating \eqref{isolated} the summand exceeds
$\epsilon_J t_i^{2\gamma}$. Thus discarding these wells decreases the
sum of $t_i^{2\gamma}$ by at most $2e^{-J/5}\mathcal I(R)/\epsilon_J$. Since $\epsilon_J=e^{-J/20}$,
this proves \eqref{locatedmass}.
\end{proof}


\section{Decomposition into pieces with one bound state}\label{sec:selection}

Our goal in this section is to prove Proposition~\ref{extend}. Here is a quick guide:
Starting with the empty collection, we add groups of isolated wells
until the remainder satisfies (ii). Only then do we construct the
functions $V^{(i)}$. To obtain (iii) we use Proposition~\ref{spectral}.
Two error terms in \eqref{target} will determine how we select the
wells. We use Lemma~\ref{selectionlemma} to control the error involving
$\B$ by the interaction among the wells in each group. To control the
error involving $\HH$ we need the final remainder to be small near
every selected well, so that we can apply Proposition~\ref{exteriorlemma}.
The gain from the interaction of the wells then gives the separation
and the comparison of eigenvalue moments in (iv).


\subsection{Selecting a subcollection}
We recall that $a=10^{-5}$. We consider a finite list of centers
$x_i\in\R^2$ and inverse lengths $t_i>0$. For every subset $F$ of
the index set we put
\begin{equation}\label{pairweight}
 G(F):=\sum_{\substack{i<j,\ i,j\in F\\
       aJ\le\min(t_i,t_j)\,|x_i-x_j|\\ \max(t_i,t_j)\,|x_i-x_j|\le 10T}}
 (t_i t_j)^\gamma e^{-(t_i+t_j)|x_i-x_j|} .
\end{equation}
Whenever $\max(t_i,t_j)|x_i-x_j|\ge2K$ for distinct indices,
each index occurs in at most $C$ pairs in \eqref{pairweight}.
Indeed, for fixed $i$ the corresponding $x_j$ lie within $10T/t_i$
of $x_i$ and have $t_j\le10Tt_i/(aJ)$. Their mutual distances
are therefore at least $2KaJ/(10Tt_i)$, and $K/J,T/J$ are fixed.

The set $E$ in the following lemma consists of indices that we have
to exclude. We wish to select a nonempty group $F$ so that the sum
in \eqref{cut} over pairs with just one index in $F$ is small
compared with the sum \eqref{pairweight} over pairs in $F$.

\begin{lemma}[Choice of a group]\label{selectionlemma}
Suppose that $\min(t_i,t_j)|x_i-x_j|\ge aJ$ whenever $i\ne j$.
Let $E$ be a set of indices such that
$\sum_{i\in E}t_i^{2\gamma}\le e^{-J/40}\sum_i t_i^{2\gamma}$.
If the list is nonempty, there is a nonempty set $F$ of indices
disjoint from $E$ such that
\begin{equation}\label{cut}
 \sum_{\substack{i\in F,\ j\notin F\\ t_i|x_i-x_j|\le5T}}
 t_i^{2\gamma}e^{-2t_i|x_i-x_j|}\le (C/J) \, G(F).
\end{equation}
\end{lemma}

\begin{proof}
If $E$ is empty, we take all indices. Otherwise we put
$d_S(x):=\min_{l\in S}|x-x_l|$ for any nonempty set $S$ of indices.
If $t_i|x_i-x_l|\le L$ with $L\ge aJ$, then $t_i\le Lt_l/(aJ)$.
Thus applying \eqref{weights} at $x_l$ with $u=Lt_l/(aJ)$ and summing
over $l\in S$, we get
\[
 \sum_{i:\,t_i d_S(x_i)\le L}t_i^{2\gamma}
 \le C\gamma^{-1}L^{2+2\gamma}\sum_{l\in S}t_l^{2\gamma}.
\]
We put $w_i:=t_i d_E(x_i)$, $F_u:=\{i:w_i\ge u\}$ and $W:=e^{J/400}$.
Taking $S=E$ and $L=W$, we see that
$\sum_{i\notin F_W}t_i^{2\gamma}\le e^{-J/80}\sum_i t_i^{2\gamma}$.

\step{A choice for which the sum in \eqref{cut} is empty}
If $G(F_W)\le e^{-21T}\sum_i t_i^{2\gamma}$, we add to the complement
of $F_W$ both indices of each pair contributing to $G(F_W)$ and call
the resulting set $S$. Each such pair contributes at least
$ce^{-20T}t_i^{2\gamma}$ for either index $i$ of the pair, since
$t_i/t_j$ is bounded above and below. Hence
\[
 \sum_{i\in S}t_i^{2\gamma}
 \le (e^{-J/80}+Ce^{20T}e^{-21T})\sum_i t_i^{2\gamma}.
\]
Thus $F:=\{i:t_i d_S(x_i)>10T\}$ is nonempty by our initial bound
with $L=10T$. Clearly $F$ is disjoint from $E$.

Let $i\in F$ and $t_i|x_i-x_j|\le5T$ with $j\ne i$. Then $j\notin S$,
so the pair does not contribute to $G(F_W)$ and $t_j|x_i-x_j|>10T$.
It follows that $t_j>2t_i$ and
\[
 t_jd_S(x_j)\ge t_j\big(d_S(x_i)-|x_i-x_j|\big)>10T .
\]
Thus $j\in F$ as well, so the sum in \eqref{cut} is empty.

\step{A common threshold}
We now assume $G(F_W)>e^{-21T}\sum_i t_i^{2\gamma}$.
We choose $0<R\le W$ maximizing $R^kG(F_R)$, where
$k:=20000T/J$ is fixed. A maximum exists since we include equality
in $F_u$. As $G(F_R)\le C\sum_i t_i^{2\gamma}$ by the bound on the
number of pairs, comparison with $W$ gives $CR^k\ge e^{29T}$.
In particular $R\ge20T^2$.

We average the left side of \eqref{cut} for $F_u$ over $[R/2,R]$.
For a pair contributing for some $u$ in this interval, let
$v:=t_i|x_i-x_j|$, $\lambda:=t_j/t_i$. Then $aJ\le v\le5T$ and
$\lambda\ge aJ/(5T)$. Since $w_i\ge u>w_j$ and $u\ge10T^2$,
the triangle inequality gives
\[
 w_i>w_j\ge\lambda(w_i-v)\ge\lambda(1-1/T)w_i.
\]
Thus $\lambda\le1+2/T$ and both indices belong to $F_{\alpha R}$
with $\alpha:=aJ/(40T)$. Since $\lambda v\le10T$, the pair occurs
in $G(F_{\alpha R})$.

Since
$|(w_j,w_i]\cap[R/2,R]|\le\min(w_i,R)(1-w_j/w_i)$, the fraction
of thresholds with $w_j<u\le w_i$ is at most $2(1-w_j/w_i)$.
Thus the ratio of the averaged contribution to the summand in
$G(F_{\alpha R})$ is at most
\[
 C\big((1-\lambda)_++1/T\big)\lambda^{-\gamma}e^{-(1-\lambda)v}
 \le C/J,
\]
where for $\lambda\le1$ we used $(1-\lambda)e^{-(1-\lambda)v}
\le C/v\le C/(aJ)$ and for $\lambda>1$ we used $(\lambda-1)v\le10$.
Only one ordering contributes. Thus the average is at most
$(C/J)G(F_{\alpha R})\le (C/J)\alpha^{-k}G(F_R)$.
Since $\alpha,k$ are fixed and $G(F_u)\ge G(F_R)>0$ throughout
this interval, some $u$ gives the assertion.
\end{proof}

\subsection{Construction of the decomposition}
\begin{proof}[Proof of Proposition~\ref{extend}, parts (i)--(iii)]
\step{Selecting the wells}
Starting with no wells, we successively select wells $F_i$ with centers
$x_i\in\supp F_i$ and $t_i:=k_1(F_i)$. At each stage, for the wells
already selected, we put
\[
 W:=V\ind_{\{V>\max_i H_i\}},\qquad
 P_i:=B(x_i,2K/t_i),\qquad P:=\bigcup_i P_i,\qquad R:=W\ind_{P^c},
\]
where $H_i$ is the profile from Section~\ref{sec:comparison}. Thus
$P_i=2U_i$. Initially $W=R=V$.

If $R$ satisfies (ii), we stop. Otherwise we choose
a finite collection of wells isolated in $R$ for which \eqref{filled}
fails and the disks in (ii) are disjoint. We call these wells the
candidates and denote them also by $F_i$, using new indices.
Their centers lie outside $P$ and satisfy
$\min(t_i,t_j)|x_i-x_j|\ge aJ$ for distinct candidates.
Since the candidates have disjoint supports, we have
\[
 R_{\rm out}:=R-\sum_{\rm candidates} F_i\ge0,\qquad
 \mathcal I(R_{\rm out})<4\epsilon_J\mathcal I(R)
\]
by superadditivity and the one-particle inequality.

To apply Proposition~\ref{exteriorlemma} later we need an upper bound
on $\mathcal I(R\ind_{V_i^+})$ for the final remainder $R$.
We therefore exclude candidates with
$\mathcal I(R_{\rm out}\ind_{B(x_i,5T/t_i)})>\gamma^3t_i^{2\gamma}$.
Applying Lemma~\ref{packing} to these candidates with
$d\mu=L_{\gamma,2}^{(1)} R_{\rm out}^{\gamma+1}\,dx$, $L=5T$ and
$h=\gamma^3$, we get, by the failure of \eqref{filled},
\[
 \sum_{\rm excluded}t_i^{2\gamma}
 \le C\gamma^{-4}T^2\epsilon_J\sum_{\rm candidates}t_i^{2\gamma}
 \le e^{-J/40}\sum_{\rm candidates}t_i^{2\gamma}.
\]
We apply Lemma~\ref{selectionlemma} to all candidates with these
exclusions. We append the resulting group to our list and set
\[
 L_i:=\min\{T,\min_{j\ {\rm unselected}}(t_i|x_i-x_j|-10)\}
 \ge(a/2)J
\]
for each member of the group. The inner minimum runs over the
candidates outside the group, with $\min\varnothing=\infty$.

The disks $P_i$ within a group are disjoint since $4K\le aJ$.
Each $F_i$ is supported in $P_i$ and vanishes on all earlier disks.
Thus $\sum_i F_i\le V$. Since each step adds at least one well,
the number of steps is at most
\[
 \frac{\int V}{4\pi\gamma(1-\nu)}<\infty
\]
by \eqref{well}. Hence the procedure terminates with (ii) satisfied.

\step{The final remainder}
We now use $W,P,R$ for the final list $I$. As we add wells, the
maximum of the profiles increases and $P$ grows. Thus $W$ and $R$
can only decrease. We claim that for every selected $i$ we have
\[
 \mathcal I(R\ind_{V_i^+})\le\gamma^3t_i^{2\gamma}.
\]
We return to the step at which we selected $i$. The final $R$ vanishes
on the supports of all the wells selected at this step. No unselected
candidate $F_j$ from this step has support meeting $V_i^+$, since
this would give
\[
 aJt_i/t_j\le t_i|x_i-x_j|\le L_i+1+e^{-b/\gamma}t_i/t_j,
\]
so $t_i/t_j\le CT/J$ and hence $t_i|x_i-x_j|<L_i+2$, contrary
to the choice of $L_i$. Consequently on $V_i^+$ the final $R$ is
bounded by $R_{\rm out}$ from this step. Since
$V_i^+\subset B(x_i,5T/t_i)$ and $i$ was not excluded, the claim follows.

Whenever $L_i<T$, a minimizing $j$ satisfies $t_i|x_i-x_j|=L_i+10\le5T$
and contributes exactly $e^{-20}t_i^{2\gamma}e^{-2L_i}$ to the left
side of \eqref{cut}. Summing over the groups and observing that $G(I)$
includes all the pairs counted within the individual groups, we get
\begin{equation}\label{wholecut}
 \B\le (C/J)G(I).
\end{equation}

\step{The pieces corresponding to the chosen wells}
We first put
\[
 K_i:=B(x_i,\tfrac12 e^{-\beta/\gamma}/t_i)
         \setminus\bigcup_{j:t_j>\gamma^{-5}t_i}P_j,
 \qquad C_i:=W\ind_{K_i}.
\]
For $i\ne j$ chosen in that order or in the same group,
$|x_i-x_j|\ge2K/t_i$. Hence $F_i$ vanishes off $K_i$, since it
vanishes on all earlier disks and any later disk $P_j$ with
$t_j>\gamma^{-5}t_i$ misses its support. Also, whenever $t_j\ge t_i$
and $j\ne i$, we have $\dist(x_j,K_i)\ge K/t_j$. Indeed, either $P_j$
was removed or the radius defining $K_i$ is at most
$\gamma^{-5}e^{-\beta/\gamma}/(2t_j)\le K/t_j$. In particular the
$K_i$ are disjoint.

We assign each point of $P\setminus\bigcup_iK_i$ to a covering disk
$P_j$ with largest $t_j$, breaking ties measurably, and denote the
corresponding restriction of $W$ by $D_j$. Thus on $U_i$ only $D_j$
with $t_j\ge t_i$ occur, and within distance $e^{-2\beta/\gamma}/t_i$
of $x_i$ only those with $t_j>\gamma^{-5}t_i$. With $Y_i=C_i+\sigma_i$
as in Section~\ref{sec:comparison}, the functions $V^{(i)}:=Y_i+D_i$
and $R$ partition $V$.

To compare these functions with the selected wells, let $A_l$ be the
part of $P_l$ outside the earlier disks. On $A_l$ the final $W$ is
bounded by the remainder at the selection of $F_l$. Thus by isolation,
$\mathcal I((W-F_l)_+\ind_{A_l})\le\epsilon_J t_l^{2\gamma}$.
If $A_l$ meets $K_i$, then $t_l\le\gamma^{-5}t_i$ by the definition
of $K_i$. If a point of $A_l$ is assigned to $D_i$, then $t_l\le t_i$.
In either case $t_l|x_l-x_i|\le2K(1+\gamma^{-5})$.
Since each $F_l$ vanishes off $K_l$, we obtain, using \eqref{weights},
\[
 \mathcal I((C_i-F_i)_+)+\mathcal I(D_i)
 \le\epsilon_J\sum_{\substack{l:\,t_l\le\gamma^{-5}t_i\\
             t_l|x_l-x_i|\le2K(1+\gamma^{-5})}}t_l^{2\gamma}
 \le C\gamma^{-C}\epsilon_J t_i^{2\gamma}.
\]
On $\supp F_i$ each profile $H_j$ added after the selection of $F_i$
or in its group, with $j\ne i$, satisfies
$H_j(y)\le Ce^{-1/\gamma}|y-x_j|^{-2}\le e^{-1/\gamma}t_i^2$.
Also $H_i\le e^{-1/\gamma}t_i^2$. Before this group was added, $W$
was at least $F_i$. Thus wherever $F_i>C_i$ we have
$F_i\le V\le e^{-1/\gamma}t_i^2$, since $V$ there must be bounded by
one of the profiles just considered. Using also $\sigma_i\le H_i$
and \eqref{matchedranges}, we obtain
\begin{equation}\label{piececost}
 \mathcal I(D_i)+\mathcal I(|C_i-F_i|)+\mathcal I(|Y_i-F_i|)
 \le e^{-J/40}t_i^{2\gamma}.
\end{equation}
This gives both integral bounds in (i) of Section~\ref{sec:comparison}
since $b>4\beta$. For $p_i:=k_1(Y_i)$, Lemma~\ref{loweststability} gives
$|\log(p_i/t_i)|\le C\gamma^{-1}e^{-J/(40(\gamma+1))}\le e^{-K}$.

\step{One bound state per piece}
In units in which $x_i=0$ and $t_i=1$, we put $Z:=|C_i-F_i|+D_i$.
By H\"older, \eqref{BS} and \eqref{piececost},
$\int Z\le\gamma e^{-cJ}$ since $Z$ is supported in $\overline B(0,2K)$.
This gives the mass bound for $C_i$ with constant $2\nu$.
We take $u\in H^1(\R^2)$ with $\|\nabla u\|_2=1$ and let
$v:=u-\int F_i u/\int F_i$, so $\int F_i|v|^2\le\nu$.
For $l\ge1$ let $b_l$ be the average of $v$ over $B_l:=B(0,l)$.
With $p:=2(\gamma+1)/\gamma$, we have
\[
 \|v-b_l\|_{L^p(B_l)}^2\le C\gamma^{-1}l^{4/p},\qquad
 |b_l|^2\le\frac{\int F_i|v-b_l|^2}{\int F_i}
 \le C\|v-b_l\|_{L^p(B_l)}^2.
\]
Indeed, we scale \eqref{sob} and use Poincar\'e's inequality for the
first estimate and $\|F_i\|_{\gamma+1}\le C\gamma\le C'\int F_i$
for the second. Thus $\|v\|_{L^p(B_l)}^2\le C\gamma^{-1}l^4$.
By H\"older's inequality on $B_{2K}$ for $Z$ and on integer annuli
for $\sigma_i$, we obtain
\[
 \int C_i|v|^2\le\int V^{(i)}|v|^2
 \le\nu+\int(Z+\sigma_i)|v|^2\le\nu+e^{-c'J}+e^{-c/\gamma}\le2\nu .
\]
This gives the required Poincar\'e inequality for $C_i$.
Since $v=u$ when $\int F_i u=0$ and $k_1(V^{(i)})\ge p_i>0$,
the min--max principle gives (i) of Proposition~\ref{extend}.

\step{The deficit}
Since $L_i\ge(a/2)J\ge MK$ and $\mathcal I(D_i)\le e^{-K}t_i^{2\gamma}$
by \eqref{piececost}, Proposition~\ref{spectral} gives an enlargement
$X\ge R$, also for the empty collection.

To absorb $C\gamma\B$ into half of $c\gamma G_*$ it suffices by
\eqref{wholecut} to show $G(I)\le C G_*$. We recall that
\[
 s_{ij}=|\log(p_i/p_j)|,\qquad v_{ij}=\min(p_i,p_j)|x_i-x_j|.
\]
For each pair in \eqref{pairweight} we order the indices so that $p_i\le p_j$.
Replacing $t_i,t_j$ by $p_i,p_j$ changes the exponent by at most
$CTe^{-K}\le1$. Since $s_{ij}$ is bounded and $e^{s_{ij}}\ge1+s_{ij}$,
\[
 (t_it_j)^\gamma e^{-(t_i+t_j)|x_i-x_j|}
 \le C p_i^{2\gamma}e^{-2v_{ij}} e^{-v_{ij}s_{ij}} .
\]
Since $v_{ij}\ge aJ/2$, the last factor is at most
$C/(1+(1+v_{ij})s_{ij})$, with an additional factor
$Ce^{-c_dJ}\le\gamma^{A+1}$ for $s_{ij}>d$. Each index occurs in
a bounded number of pairs, so \eqref{simplegain} gives the claim.

It remains to control $e^{-cK}\HH$. Here we use \eqref{locate}
with $b,\nu$ and $s=0$. Since $R$ vanishes on each $U_i$ and
$\mathcal I(R\ind_{V_i^+})\le\gamma^3t_i^{2\gamma}$, we can estimate
$\mathcal I(R)-\mathcal W_0(R)$ from below by \eqref{exteriorgain}.
We obtain
\[
 \big(\mathcal I(X)-\mathcal S_\infty(X)\big)+\D(X,R)
 \ge\frac{c'\gamma^4}{(1+T)^C}\HH-\rho^3\mathcal I(R)
 \ge 2e^{-cK}\HH-\rho^3\mathcal I(R)
\]
since $K,T$ are fixed multiples of $J$ and we may take $M_*$
in \eqref{matchedranges} large enough.

We subtract \eqref{target} from \eqref{identity}, use
$\mathcal I(R)=\mathcal I(X)-\D(X,R)$ and double the result.
Applying the preceding bound to one of the two copies of
$\big(\mathcal I(X)-\mathcal S_\infty(X)\big)+\D(X,R)$ and using
$\rho^3+2e^{-cT}\le\rho/2$, we obtain
\begin{equation}\label{retainedgain}
 \begin{aligned}
 2\big(\mathcal I(V)-\mathcal S_\infty(V)\big)
 &\ge\tfrac32 D_*+\big(\mathcal I(X)-\mathcal S_\infty(X)\big)+\D(X,R)\\
 &\quad-\tfrac\rho2\mathcal I(R)+c\gamma G_* .
 \end{aligned}
\end{equation}
Since $V^{(i)}\ge Y_i$, the sum of the individual deficits in
\eqref{deficit} is bounded above by $\sum_i(d_i+\mathcal I(D_i))=D_*$.
This proves \eqref{deficit}, with strict inequality if there are at
least two wells since $G_*>0$ in that case.
\end{proof}

\hypersetup{bookmarksdepth=2}
\subsection{Separation and comparison of the eigenvalue moments}
\hypersetup{bookmarksdepth=1}
\begin{proof}[Proof of Proposition~\ref{extend}, part (iv)]
By \eqref{retainedgain} the difference between the two sides of
\eqref{deficit} is at least $\tfrac12D_*+c\gamma G_*$.
If it is at most $4\eps\mathcal I(V)$, we therefore have, using
\eqref{identity},
\begin{equation}\label{decompbudget}
 D_*+G_*\le C_\gamma\eps\mathcal I(V),\qquad
 \sum_i p_i^{2\gamma}=\mathcal I(V-R)-D_* .
\end{equation}
We take $\eps_0(\gamma)$ small enough that the estimates below hold.

\step{Separating the centers}
We put $r:=\frac16\log(1/\eps)\ge16$. We discard $i$ if for some
$j\ne i$ with $p_j\ge p_i$ we have
\[
 v_{ij}\le r\qquad\text{or}\qquad
 v_{ij}\le3r\quad\text{and}\quad s_{ij}>2r/\gamma .
\]
We will use the second condition when we localize the ground states.
For each discarded $i$ we choose one such $j$. If $s_{ij}\le2r/\gamma$,
then $v_{ij}\le r$, so the maximum in \eqref{simplegain} is
at least $e^{-2r}/(1+(1+r)2r/\gamma)$. Otherwise we apply the
consequence of Lemma~\ref{packing} to the $p_i$ with $\eta=e^{-4r}$
and $L=3r$, since $(p_i/p_j)^{2\gamma}<e^{-4r}$ and
$\max(p_i,p_j)|x_i-x_j|\ge K$. We also discard $i$
if $d_i>\sqrt\eps\,p_i^{2\gamma}$. By \eqref{decompbudget} this gives
\[
 \sum_{\rm discarded}p_i^{2\gamma}
 \le C_\gamma(1+r)^2\Big(e^{2r}G_*+e^{-4r}\sum_j p_j^{2\gamma}\Big)
 +D_*/\sqrt\eps\le C_\gamma\sqrt\eps\,\mathcal I(V),
\]
since $\eps e^{2r}=e^{-4r}=\eps^{2/3}$.

\step{Truncating the tails}
We now use $U_i$ for the functions in part (iv). For each remaining
index~we~put
\[
 U_i:=Y_i\ind_{B(x_i,r/(4p_i))}.
\]
Since $Y_i$ is a restriction of $V^{(i)}$, so is $U_i$.
The disk contains $\supp C_i$ and $t_i\ge p_i/2$, so the bound
$\sigma_i\le H_i$ gives $\|Y_i-U_i\|_\infty\le e^{-6r}p_i^2$.
Since $U_i\le V^{(i)}$, part (i) gives at most one negative eigenvalue
of $-\Delta-U_i$. On the other hand, by the min--max principle,
$k_1(U_i)^2\ge p_i^2-\|Y_i-U_i\|_\infty\ge(1-\eps)p_i^2$. Since
$\mathcal I(U_i)\le p_i^{2\gamma}+d_i$, this gives \eqref{almostpiece}.
The distance between any two of the disks is at least half the distance
between their centers since $v_{ij}>r$. As $k_1(U_i)\ge p_i/2$,
the left side of \eqref{almostdist} is at least $r/4$, as required.

\step{Localization of the ground states}
To prove \eqref{commonmoments} we will find a common lower bound for
the two sequences of eigenvalue moments. We use the ground states of
$-\Delta-Y_i$ to construct disjoint trial functions for $-\Delta-(V-R)$.
To keep the error small we allow larger disks than in the definition
of $U_i$. Taking both $i$ and $j$ among the remaining indices, we put
\[
 b_i:=\min\left\{\frac{3r}{2},\
       \min_{j\ne i}\frac{p_i|x_i-x_j|}{1+\sqrt{p_i/p_j}}\right\},
 \qquad \min\varnothing:=\infty .
\]
Then $b_i\ge r/2$ since $v_{ij}>r$. The disks $B(x_i,b_i/p_i)$
are pairwise disjoint, since for each pair we divide $|x_i-x_j|$
in the ratio $p_i^{-1/2}:p_j^{-1/2}$.

Let $\psi_i$ be a normalized ground state of $-\Delta-Y_i$. In the
notation of Section~\ref{sec:onewell}, we choose $\ell\in d\mathbb Z$ nearest
to $\log p_i$. Then $i$ is active and $u_i^*$ is a ground state in
the rescaled coordinates by the proof of Lemma~\ref{normalize}.
Thus we may take $\psi_i(x)=\kappa u_i^*(\kappa x)/\|u_i^*\|_2$.
Since $\|u_i^*\|_2\ge c$ by \eqref{polelower}, Lemma~\ref{boundsui}
gives $|\psi_i(x)|\le Cp_iL(p_i|x-x_i|)$ for $p_i|x-x_i|\ge b_i-1\ge7$.
Integrating the square over this region gives at most $Ce^{-2b_i}$.
We take $\chi_i$ equal to one on $B(x_i,(b_i-1)/p_i)$, vanishing
outside $B(x_i,b_i/p_i)$ and satisfying $|\nabla\chi_i|\le Cp_i$.
Testing the eigenvalue equation with $\chi_i^2\psi_i$ and using
$V-R\ge Y_i$ gives
\[
 \frac{\int (|\nabla(\chi_i\psi_i)|^2-(V-R)|\chi_i\psi_i|^2)}
      {\|\chi_i\psi_i\|_2^2}
 \le -p_i^2+\frac{\int|\nabla\chi_i|^2|\psi_i|^2}{\|\chi_i\psi_i\|_2^2}
 \le -p_i^2(1-Ce^{-2b_i}).
\]
By the min--max principle on the span of these disjoint trial functions,
the sequence $k_j(V-R)^{2\gamma}$ therefore dominates the decreasing
rearrangement of
\[
 p_i^{2\gamma}\big(1-C_\gamma e^{-2b_i}\big)_+
\]
extended by zeros. The same is true of the ordered moments of the
$U_i$ since $k_1(U_i)^2\ge(1-\eps)p_i^2$ and $\eps=e^{-6r}\le e^{-2b_i}$.
Summing this common lower bound, we see that the left side of
\eqref{commonmoments} is at most
\[
 D_*+\sum_{\rm discarded}p_i^{2\gamma}
     +C_\gamma\sum_{\rm remaining}p_i^{2\gamma}e^{-2b_i}
\]
by \eqref{decompbudget}. It remains to estimate the last sum.

\step{Summing the localization errors}
The terms with $b_i=3r/2$ contribute at most
$e^{-3r}\mathcal I(V)=\sqrt\eps\,\mathcal I(V)$.
For every other $i$ we choose a minimizing $j$ in the definition of $b_i$.
We put $v:=v_{ij}$ and $s:=s_{ij}$. Then
\[
 4b_i\ge\frac{4v}{1+e^{-s/2}}=2v+2v\tanh(s/4).
\]
Thus $r<v\le3r$, so $s\le2r/\gamma$ by our second exclusion.
Using $\tanh(s/4)\ge c\min(s,1)$ and, for $s>1$, the bound
$s\le2v/\gamma$, we obtain
\[
 e^{-4b_i}\le C_\gamma\frac{e^{-2v}}{1+(1+v)s}.
\]
If $p_i\le p_j$, we use the maximum for $i$ in \eqref{simplegain}.
Otherwise $b_i\ge ve^{s/2}/2$, so $p_i\le9p_j$ and we use the
maximum for $j$. For fixed $j$ the latter indices $i$ have centers
within $3r/p_j$ of $x_j$ and separated by at least $r/(9p_j)$.
Thus each maximum is used a bounded number of times, giving
$\sum_{b_i<3r/2}p_i^{2\gamma}e^{-4b_i}\le C_\gamma G_*$.
By Cauchy--Schwarz and \eqref{decompbudget} we conclude that
\[
 \sum_{i:\,b_i<3r/2}p_i^{2\gamma}e^{-2b_i}
 \le C_\gamma\Big(G_*\sum_i p_i^{2\gamma}\Big)^{1/2}
 \le C_\gamma\sqrt\eps\,\mathcal I(V).
\]
This proves \eqref{commonmoments} and completes the proof of
Proposition~\ref{extend}.
\end{proof}


\pdfbookmark[0]{Acknowledgements}{acknowledgements}
\section*{Acknowledgements}

The authors acknowledge the use of AI tools and take full
responsibility for the contents of this paper. The project grew
out of an extended exchange with AI in which the authors contributed
several of the key ideas.

R.L.F.\ received partial support from the German Research Foundation
through grants \mbox{EXC-2111-390814868} and \mbox{TRR~352--Project-ID~470903074}.
P.I.\ was supported in part by US National Science Foundation grant
\mbox{DMS-2554183}, by a Humboldt Research Fellowship for Experienced
Researchers and the Simons Foundation
International grant \mbox{SFI-MPS-SFM-00010518}.

The main result was formalized in Lean on December~14, 2026.
The code is available at
\begin{center}
  \url{https://github.com/paatai/SharpPlanarLiebThirring}.
\end{center}

\clearpage
\phantomsection
\pdfbookmark[0]{References}{references}

\end{document}